\documentclass[aps,prd,floatfix,twocolumn]{revtex4-1}
\usepackage{amsmath}
\usepackage{amsfonts}
\usepackage{amssymb}
\usepackage{graphics,epsfig}
\usepackage{graphicx}
\usepackage[usenames]{color}

\usepackage{mathrsfs}

\usepackage{latexsym}
\usepackage[unicode]{hyperref}

\usepackage{booktabs} 
\usepackage{array}
\usepackage{paralist} 
\usepackage{verbatim}
\usepackage{subfig} 

\usepackage{fancyhdr} 
\newcommand{\nc}{\newcommand}
\nc{\G}{\Gamma}
\nc{\de}{\delta}
\nc{\na}{\nabla}
\nc{\nn}{\nonumber \\}
\nc{\f}{\frac}
\nc{\ep}{\epsilon}
\nc{\bs}{\boldsymbol}
\nc{\La}{\Lambda}
\nc{\lie}{\mc L}
\nc{\om}{\omega}
\nc{\Th}{\Theta}
\nc{\Si}{\Sigma}
\nc{\z}{\zeta}
\nc{\mc}{\mathcal}
\nc{\hde}{\hat \de}
\nc{\la}{\lambda}
\nc{\pa}{\partial} 
\nc{\cd}{\cdot}
\nc{\cds}{\ldots}
\nc{\ka}{\kappa}
\nc{\Heq}{\overset{H}{=}}
\nc{\Om}{\Omega}
\nc{\tht}{\theta}
\nc{\sq}{\sqrt}
\nc{\ve}{\varepsilon}
\nc{\Ups}{\Upsilon}
\nc{\mr}{\mathring}
\nc{\vp}{\varphi}
\nc{\g}{\gamma}
\nc{\ti}{\tilde}
\nc{\ups}{\upsilon}
\nc{\bt}{\beta}
\nc{\al}{\alpha}
\nc{\ith} {\bs i^{\bs \tht}}
\nc{\iK}{\bs i^K}

\begin{document}

\title{Use of the Kerr--Schild Form to Address Integrability of Charges in Kerr--anti-de Sitter}
\author{William~Ballik}
\email[]{ballik.william@queensu.ca}
\affiliation{Department of Physics, Engineering Physics and Astronomy, Queen's University, Kingston,
Ontario, Canada, K7L 3N6}
\date{\today}

\begin{abstract}

Gibbons, Perry and Pope (GPP) found that the first law of black hole thermodynamics for Kerr--anti-de Sitter (Kerr--AdS) black holes is satisfied in an asymptotically nonrotating frame, but not in an asymptotically rotating frame. Later authors, such as Hajian and Sheikh-Jabbari (HSJ), related the first law to Hamiltonian charges $H_\chi$ associated with Killing vectors $\chi$. HSJ then showed that the first law is satisfied for GPP's nonrotating frame because its associated time-translation Killing vector has an integrable $H_\chi$, whereas the Killing vector associated with GPP's rotating frame does not.

To investigate the integrability of Hamiltonian charges, I adapt the Iyer--Wald formalism and a method of Barnich and Comp\`ere to vacuum generalized Kerr--Schild spacetimes to define a conserved quantity $H^{\bs I}_\chi$ associated with a Killing vector $\chi$, given in Kerr--AdS by the integral of a $(D-2)$-form $\bs I_\chi^{EH}$ over an arbitrary closed codimension-2 surface enclosing the black hole singularity. The inverse Hodge dual of $\bs I^{EH}_\chi$ is equal, up to normalization and a factor of $\sqrt{-g}$, to the Katz--Bi\v{c}\'ak--Lynden-Bell and Abbott--Deser superpotentials, which can normally only be used to evaluate conserved charges asymptotically. $H^{\bs I}_\chi$ reproduces the conserved charges of GPP. The $H_\chi^{\bs I}$ definition also applies to Kerr/Myers--Perry and Kerr--de Sitter.

Under a variation $\de$ within the solution space associated with Kerr--AdS (for fixed $\La$), the charge $H_\chi$ associated with a Killing vector $\chi$ satisfies $\de H_\chi = \de H^{\bs I}_\chi - H^{\bs I}_{\hat \de \chi}$, where $\hat \de \chi^a$ is the variation in the components of $\chi^a$ in coordinates that keep the anti-de Sitter background fixed. Consequently, $H_\chi$ is integrable if and only if $H^{\bs I}_{\hat \de \chi}$ is equal to a total variation, say $\de K$, in which case $H_\chi = H_\chi^{\bs I} - K$. This integrability condition, related to existing ones (e.g.,~HSJ's), covers known cases: for the energy and angular momentum in GPP's nonrotating frame, $\hat \de \chi^a = 0$ and $H_\chi = H^{\bs I}_\chi$, but for the time-translation vector associated with GPP's asymptotically rotating frame, $\hat \de \chi^a \neq 0$ and $H^{\bs I}_{\hat \de \chi}$ is not equal to a total variation, so that $H_\chi$ is not integrable. This explains geometrically why, in the asymptotically nonrotating frame, the charges are integrable and so the first law holds: the relevant Killing vectors point in a fixed direction with respect to the anti-de Sitter background.

Other known integrable charges also follow from the $\de H_\chi$ identity: the vector associated with the so-called Alternative Thermodynamic Theory has $\hat \de \chi^a \neq 0$ but $H^{\bs I}_{\hat \de \chi} = 0$, so that $H_\chi = H^{\bs I}_\chi$; and, for $\chi = 2\pi \z / \ka$ with $\z$ the horizon null generator vector and $\ka$ the surface gravity, the (integrable, as shown by HSJ) charge $H_\chi$ has $H^{\bs I}_{\hat \de \chi}$ equal to the variation in the Euclidean action. I show that $H^{\bs I}_{\hat \de \chi} = 0$ corresponds to an $H_\chi$ satisfying both the first law and the Quantum Statistical Relation.  

\end{abstract}
\maketitle

\section{Introduction}

Gibbons, Perry and Pope \cite{GibbonsPerry} (hereafter GPP) analyzed the thermodynamics of Kerr--anti-de Sitter (Kerr--AdS) black holes, and argued that any reasonable definition of energy $\mc E$ associated with a black hole should satisfy the first law of black hole thermodynamics,
\begin{align}
    \de \mc E = \sum_i \Om_i \de \mc J_i + T \de S, \label{firstlaw0}
\end{align}
under a variation $\de$ between Kerr--AdS solutions. Here, $T = \f{\ka}{2\pi}$ is the temperature, where $\ka$ is the surface gravity, and $S = \frac{A}{4}$ is the entropy, where $A$ is the surface area of the event horizon. GPP integrated the first law to find a value of $\mc E$ which satisfies \eqref{firstlaw0}, and which has $\mc E = 0$ in pure anti-de Sitter space. They showed that the energy could be integrated from the right-hand side terms in an asymptotically nonrotating frame, but not in a particular asymptotically rotating frame. To be definite, I introduce the frames that were used by GPP, and then describe the first law and explanations for the importance of using an asymptotically nonrotating frame. 

\subsection{Geometry and Conventions} \label{geometryandconventions}

This paper uses geometric units $G = c = \hbar = k_B = 1$. 

This paper relies on the Kerr--Schild form of Kerr--anti-de Sitter. A generalized Kerr--Schild spacetime \cite{Taub81,Dereli} is a spacetime for which the metric $g_{ab}$ can be written in the form
\begin{align}
    g_{ab} = \bar g_{ab} + h_{ab}, \label{KSform}
\end{align}
where $\bar g_{ab}$ is the background metric and $h_{ab}$ is the Kerr--Schild correction. The correction is given by $h_{ab} = H k_a k_b$, where $H$ is a scalar function and $k_a$ is null, geodesic, and, in four dimensions, shear free. I also take $k_a$ to be affinely parametrized. I will usually drop the word ``generalized'' hereafter.

The full $D$-dimensional Kerr--(anti-)de Sitter metrics were first found, in generalized Kerr--Schild form, by Gibbons, L\"u, Page and Pope \cite{GibbonsLu,GibbonsLu2}. These are solutions to the vacuum Einstein equations, $G_{ab} + \La g_{ab} = 0$. My focus will be on Kerr--AdS, where $\La$ can be expressed in terms of a radius of curvature $l$ with 
\begin{align}
    l^2 &= -\frac{(D-1)(D-2)}{2 \La}. \label{l2}
\end{align}

Using $n = \lfloor D/2 \rfloor$ and $\ve = D - 2n$, the metric can be expressed in generalized Kerr--Schild form in terms of coordinates $(t, r, \mu_i, \phi_i)$, where $t$ is a time coordinate, $r$ is a spheroidal radius, $\mu_i$ are latitude coordinates and $\phi_i$ are azimuthal angles. The index $i$ runs from 1 to $n-1+\ve$ for $\phi_i$ and from 1 to $n$ for $\mu_i$. The $\mu_i$ satisfy the constraint
\begin{align}
    \sum_{i=1}^n \mu_i^2 = 1.
\end{align}
I will refer to these as Kerr--Schild (KS) coordinates. 

The metric is parametrized by mass parameter $m$ and rotational parameters $a_i$, where $1 \leq i \leq n-1+\ve$. (Use $a_n = 0$ and $\phi_n \equiv 0$ in even dimensions for notational convenience.) 

The Kerr--Schild background metric $\bar g_{ab}$ is anti-de Sitter (AdS), given in these coordinates by $d \bar s^2 = \bar g_{ab} dx^a dx^b$ with
\begin{align}
    d\bar s^2 &= - W (1 + r^2l^{-2}) dt^2 + F dr^2 \nn 
    &\qquad + \sum_{i = 1}^{n} \frac{r^2+a_i^2}{\Xi_i} (d\mu_i^2 + \mu_i^2 d\phi_i^2) \nn
    &\qquad - \frac{1}{W (r^2+l^2)} \left(\sum_{i = 1}^{n} \frac{(r^2+a_i^2)\mu_i d \mu_i}{\Xi_i}\right)^2.\label{dbarsspheroidal}
\end{align}
Here, 
\begin{align}
    \Xi_i &= 1 - \frac{a_i^2}{l^2} \qquad 
    W = \sum_{i = 1}^{n} \frac{\mu_i^2}{\Xi_i} \nn
    F &= \frac{r^2}{1 + r^2 l^{-2}} \sum_{i = 1}^{n} \frac{\mu_i^2}{r^2+a_i^2}. \label{GibbonsXiWF}
\end{align}
The Kerr--Schild null vector is given by
\begin{align}
    k_a dx^a &= W dt + F dr - \sum_{i = 1}^{n-1+\ve} \f{a_i \mu_i^2}{\Xi_i} d\phi_i \nn 
    k^a \pa_a &= - \f{1}{1+r^2l^{-2}} \f{\pa}{\pa t} + \f{\pa}{\pa r} - \sum_{i = 1}^{n-1+\ve} \f{a_i}{r^2+a_i^2} \f{\pa}{\pa \phi_i}, \label{kmu}
\end{align}
and the Kerr--Schild scalar $H$ is given by
\begin{align}
    H &= \f{2m}{U}, \qquad U = r^{1-\varepsilon} \sum_{i = 1}^{n} \frac{\mu_i^2}{r^2+a_i^2} \prod_{j = 1}^{n-1+\ve} (r^2+a_j^2). \label{Udefinition}
\end{align}
The full and background metrics depend explicitly on $a_i$; $\bar g_{ab}$ does not depend on $m$, and $m$ appears in the full metric only through $H$. 

Associated with $t$ and $\phi_i$ are Killing vectors which I define as
\begin{align}
    \xi &\equiv \f{\pa}{\pa t}, \qquad \eta_i \equiv \f{\pa}{\pa \phi_i}. 
\end{align}
These coordinates represent a \emph{nonrotating frame}, in that 
\begin{align}
    \lim_{r\to\infty} g_{t \phi_i} = \lim_{r\to\infty} g_{ab}\xi^a \eta_i^b = 0. \label{asymptoticallynonrotatingframecondition}
\end{align}
Throughout this paper, when I refer to a frame, I mean a set of coordinates. Each Kerr--AdS coordinate system I consider has time and azimuthal coordinates. If $T$ is the time coordinate and $\Phi_i$ are the azimuthal coordinates, then $\pa_T$ and $\pa_{\Phi_i}$ are the Killing vectors which I say are associated with this frame. In the frames I consider, $\eta_i = \pa_{\Phi_i}$, but $\pa_T$ differs from frame to frame. For the KS coordinates, $\xi = \pa_t$ is the associated time Killing vector.

The line element for anti-de Sitter in an $a_i$-independent, spherical--polar form can be written as
\begin{align}
    d\bar s^2 &= -\left(1 + \f{y^2}{l^2}\right) dt^2 + \frac{dy^2}{1 + y^2 l^{-2}} + y^2 \sum_{i = 1}^{n} ( d \hat \mu_i^2 + \hat \mu_i^2 d\phi_i^2), \label{dbarsspherical}
\end{align}
where $y$ is the areal radius and the $\hat \mu_i$ are spherical--polar latitude coordinates, subject to the constraint
\begin{align}
    \sum_{i = 1}^{n} \hat \mu_i^2 = 1.
\end{align}
The spherical--polar and spheroidal (KS) coordinates are related by the following transformation, which takes \eqref{dbarsspheroidal} into \eqref{dbarsspherical}:
\begin{align}
    y^2 \hat \mu_i^2 &= \frac{(r^2+a_i^2) \mu_i^2}{\Xi_i} \label{spheroidaltransformation}
\end{align}
for $1 \leq i \leq n$. The KS and spherical--polar systems share their time and azimuthal coordinates $t$ and $\phi_i$, so that $\xi, \eta_i$ correspond to the $\pa_t, \pa_{\phi_i}$ vectors in the spherical--polar form of AdS. 

Also define $V$ by
\begin{align}
    V &= \frac{U}{F} = \f{1}{r^{1+\varepsilon}} (1 + r^2l^{-2})\prod_{i = 1}^{n-1+\ve} (r^2+a_i^2), \label{GibbonsV}
\end{align}
a function of $r$ only. The KS coordinates are regular across the black hole event horizon $r = r_+$, located by the largest root of $V(r) = 2m$. The Killing vector tangent to the null generators of the horizon can be written as $\z$, normalized so that $\z^t = 1$, and is given by
\begin{align}
    \z &= \xi + \sum_{i=1}^{n-1+\ve} \Om_i \eta_i, \label{zetaxi}
\end{align}
where $\Om_i$ are the angular velocities,
\begin{align}
    \Om_i &= \frac{a_i (1+r_+^2l^{-2})}{r_+^2+a_i^2}.
\end{align}

Another common form used for Kerr--AdS is Boyer--Lindquist (BL) coordinates $(\tau,r,\mu_i, \vp_i)$, related to the Kerr--Schild coordinates according to
\begin{align}
    dt &= d \tau + \frac{2 m dr}{(1 + r^2l^{-2})(V - 2m)} \label{ttau} \\
    d \phi_i &= d \varphi_i + a_i l^{-2} d \tau + \frac{2 m a_i dr}{(r^2+a_i^2)(V - 2m)}. \label{tphii}
\end{align}
The line element for BL coordinates is included in Appendix~\ref{BLAppendix}. 
These coordinates represent a \emph{rotating frame}, in that 
\begin{align}
    \lim_{r\to\infty} g_{\tau\vp_i} = \lim_{r\to\infty} g_{ab} \bt^a \eta_i^b &\neq 0. \label{asymptoticallyrotatingframecondition}
\end{align}
I will define the Killing vector $\f{\pa}{\pa \tau}$ in these coordinates to be
\begin{align}
    \bt &\equiv \f{\pa}{\pa \tau},
\end{align}
which is related to the $\xi, \eta_i$ vectors according to
\begin{align}
    \bt &= \xi + \sum_{i=1}^{n-1+\ve} \f{a_i}{l^2} \eta_i.
\end{align}
The black hole angular velocities $\om_i$ associated with this frame are given by 
\begin{align}
    \omega_i &= \frac{a_i \Xi_i}{r_+^2+a_i^2},
\end{align}
so that 
\begin{align}
    \z &= \bt + \sum_{i=1}^{n-1+\ve} \om_i \eta_i.
\end{align}
I will maintain the names $\xi, \bt, \eta_i,\z$ throughout the paper. I will use $\chi$ for a generic Killing vector.

\subsection{Paper Overview}

GPP use the Ashtekar--Magnon--Das (AMD) method \cite{AshtekarMagnon,AshtekarDas} for the calculation of conserved quantities associated with a Killing vector. Let $Q_C[\chi]$ be the AMD conserved charge associated with Killing vector $\chi$, and define
\begin{align}
    \mc E \equiv Q_C[\xi],\qquad \mc F \equiv Q_C[\bt], \qquad \mc J_i \equiv Q_C[-\eta_i].
\end{align}
GPP find the value of the energy obtained by integrating the first law to be equal to $\mc E = Q_C[\xi]$. $\mc E$ can be interpreted as the energy associated with a nonrotating frame, $\mc F$ (called $E'$ by GPP) as the ``energy'' associated with the asymptotically rotating BL frame, and $\mc J_i$ as the angular momenta. The explicit values of these are 
\begin{align}
    \mc E &= Q_C[\xi] = \frac{m \mc A_{D-2}}{4\pi \prod_{j=1}^{n-1+\ve} \Xi_j}\left( \sum_{i = 1}^{n-1+\ve} \Xi_i^{-1} - \frac{\ve} {2}\right) \nn
    \mc F &= Q_C[\bt] = \f{(D-2) m \mc A_{D-2}}{8 \pi \prod_{j=1}^{n-1+\ve} \Xi_j} \nn
    \mc J_i &= Q_C[-\eta_i] = \f{m a_i \mc A_{D-2}}{4 \pi \Xi_i \prod_{j=1}^{n-1+\ve} \Xi_j}. \label{explicitcharges}
\end{align}
$\mc A_{D-2}$ is the volume of the $(D-2)$-sphere,
\begin{align}
    \mc A_{D-2} &= \frac{2 \pi^{(D-1)/2}}{\Gamma( (D-1)/2)},
\end{align}
where $\G$ is the Gamma function. 

The first law works with $\mc E$ but not $\mc F$ in the sense that \eqref{firstlaw0} holds, but the equivalent relation for $\mc F, \om_i$ does not:
\begin{align}
    \de \mc F \neq \sum_i \om_i \de \mc J_i + T \de S,\label{deltaFnotequal}
\end{align}
and further the right-hand side is not the total variation of some quantity (``not an exact differential''). GPP argue that this shows that it is important to use a nonrotating frame, and also point out, ``The importance of measuring the angular velocity relative to a nonrotating frame was emphasized by Caldarelli, Cognola and Klemm \cite{CaldarelliCognola}.'' 

Later authors \cite{HajianSheikh-Jabbari,Blagojevic:2020edq,Jing:2017jxw} connect the first law to \emph{integrability}.  Let $H_\chi$ be the Hamiltonian charge associated with a Killing vector $\chi$. (I use ``Hamiltonian'' and ``charge'' interchangeably for $H_\chi$ throughout this paper.) Then 
\begin{align}
    H_\xi = \mc E, \qquad H_{\eta_i} = - \mc J_i \label{Hchiintegrable}
\end{align}
are \emph{integrable}, and so are well-defined. The Hamiltonian $H_\bt$ associated with $\bt$ is \emph{not integrable}, in the sense defined in Section~\ref{IyerWald}, and so is not well-defined. The failure of the first law associated with $\mc F$ is a consequence of the non-integrability of $H_\bt$. This is essentially Blagojevi{\'c} and Cvetkovi{\'c}'s argument \cite{Blagojevic:2020edq}; they state, changing notation to match mine: ``Namely, although the expression $\mc F$ can be \emph{formally} calculated in the BL frame \dots\ the result does not have an acceptable physical interpretation, since energy is not a well-defined concept in the BL frame'' (emphasis in original), and point to their argument that the $\de H_\bt$ equation ``is not $\de$-integrable, and without that, the calculation of energy doesn't make [sense].'' Similarly, Chru\'sciel et al.~\cite{Chrusciel} discuss which Killing vector fields in Kerr--de Sitter have associated Hamiltonian flows, and thus for which $H_\chi$ can be defined.

The integrability condition for $H_\chi$ is known and given in Section~\ref{firstlaw} by \eqref{integrabilityincludingvariations}. In this paper I give a more intuitive, geometric argument for why the charges associated with $\xi$ and $\eta_i$ are integrable but the charge associated with $\bt$ is not. To do so, I use the Iyer--Wald formalism along with a method of Barnich and Comp\`ere \cite{BarnichCompere} (hereafter BC) to define a ``conserved charge'' $H_\chi^{\bs I}$ associated with a Killing vector $\chi$ in a generalized Kerr--Schild spacetime. The charge $H^{\bs I}_\chi$ is related to $H_\chi$, but as I shall show, they are not always the same. It is given by
\begin{align}
    H^{\bs I}_\chi &= \oint_S \bs I_\chi^{EH},
\end{align}
where $S$ is any closed codimension-2 integration surface enclosing the black hole singularity, and where $\bs I_\chi^{EH}$ is given by
\begin{align}
    \bs I_\chi^{EH} &= * \bs i^{EH}_\chi \nn 
    (\bs i^{EH}_\chi)^{ab} &= \f{1}{16\pi} \left(-\na^a \chi^b + \overline{\na^a \chi^b} + \chi^{[a} \bar \na_c h^{b]c}\right),
\end{align}
where $\na_a$ and $\bar \na_a$ are respectively the covariant derivatives associated with the full and background spacetimes, $\overline{\na^a \chi^b}$ is the term $\na^a \chi^b$ calculated entirely in the background spacetime, and $*$ is the Hodge dual, with convention given by \eqref{staromega}. The conventions for differential forms in this paper are given in Appendix~\ref{conventions}. 

Then, I show that, in circumstances where both $\de \chi^a = 0$ and $\de \bar g_{ab} = 0$, $H_\chi^{\bs I}$ corresponds to the (integrable) Hamiltonian $H_\chi$ associated with $\chi$, in the sense that $\de H^{\bs I}_\chi = \de H_\chi$. This is the case for $\mc E = H_\xi$ and $\mc J_i = - H_{\eta_i}$. The significance of the asymptotically nonrotating frame then is that its associated Killing vector $\xi^a$ is fixed with respect to the AdS background. There are caveats to this observation, which I discuss in Section~\ref{variationssummary}. 

There is precedent for the interpretation that the nonrotating frame's importance lies in the fact that the associated Killing vector is fixed with respect to the AdS background. Blagojevi{\'c} and Cvetkovi{\'c} \cite{Blagojevic:2020edq} observe that the AdS metric found by setting $m = 0$ in the Kerr--AdS metric is $a$-dependent in general. They link the integrability of charges in an asymptotically nonrotating frame to the fact that it shares the spherical--polar time and azimuthal coordinates used by Henneaux and Teitelboim \cite{HenneauxTeitelboim85}. Henneaux and Teitelboim's spherical--polar coordinates were chosen so that Kerr--AdS spacetimes satisfied certain boundary conditions (not satisfied by BL coordinates); the AdS background remains fixed in these spherical--polar coordinates. As I discuss in Section~\ref{BLCoordinates}, Papadimitriou and Skenderis \cite{Papadimitriou} and Awad and ElSayed \cite{Awad} consider a coordinate transformation to keep the AdS boundary metric fixed while performing parametric variations, in order to have a consistent first law. 

More generally, for a variation $\de$, if $\hat \de$ represents the part of the $\de$ variation which leaves the background metric $\bar g_{ab}$ unchanged (to be defined more precisely in Section~\ref{diffeomorphismsversion1}), then  
\begin{align}
     \boxed{\de H_\chi =  \de H^{\bs I}_\chi - H^{\bs I}_{\hat \de \chi},} \label{integrabilitycondition}
\end{align}
so that $H_\chi$ is integrable, for a given set of solutions considered, if and only if $H^{\bs I}_{\hat \de \chi}$ is a total variation of some quantity. If $H^{\bs I}_{\hat \de \chi} = \de K$, then $H_\chi$ can be written as $H_\chi = H_\chi^{\bs I} - K$, up to an integration constant. 

If the $a_i$ vary, there are no coordinates for which $\de \bt^a$ and $\de \bar g_{ab}$ are both zero, as I show in Section~\ref{variationssummary}. This means that $\hat \de \bt^a \neq 0$. The form of $H^{\bs I}_{\hat \de \bt}$ is calculated in Section~\ref{variationsforkerradsinspecificcoordinatesystems}, and is given by
\begin{align}
    H^{\bs I}_{\hat \de \bt} &= -\sum_i \f{\de a_i}{l^2} \mc J_i \qquad\textrm{(not a total variation)}.\label{HIdebtnotvariation}
\end{align}
(The statement that this form of $H^{\bs I}_{\hat \de \bt}$ cannot be written as the total variation of some quantity is also shown in Section~\ref{variationsforkerradsinspecificcoordinatesystems}.) That this is not a total variation implies the statement
\begin{align}
    H_\bt\textrm{ is not integrable},\label{Hbetanotintegrable}
\end{align}
so that $\bt$ cannot be used to form a first law. 

I also show that $H^{\bs I}_{\hat \de \chi}$ is a total variation for other values of $\chi$ for which $H_\chi$ has been identified as integrable in the literature, such as for $\bt/\sqrt{\Xi}$ from \cite{Gao,Campos24,Campos25,Campos26} and $2 \pi \z / \kappa$ from \cite{HajianSheikh-Jabbari}. Because $H_{\bt/\sqrt{\Xi}}$ is integrable, the first law is satisfied with $H_{\bt/\sqrt{\Xi}}$ as the energy and with rescaled temperature and angular velocities, demonstrating that an asymptotically nonrotating frame is not necessary to form a first law. 

The paper is organized as follows. Section~\ref{IyerWald} reviews the Iyer--Wald formalism, the method of BC and the parametric variations of Hajian and Sheikh-Jabbari \cite{HajianSheikh-Jabbari} (hereafter HSJ). In Section~\ref{KerrSchild}, I adapt the BC method to Kerr--Schild spacetimes to define $H_\chi^{\bs I}$, and state some of its important properties. In Section~\ref{diffeomorphismsversion1}, I show how diffeomorphisms/infinitesimal coordinate transformations can be used to supply expressions for $\de H_\chi, \de H_\chi^{\bs I}$, leading to the integrability expression \eqref{integrabilitycondition}. In Section~\ref{chargesinKerrAdS}, I state the charges $H_\chi^{\bs I}$ for Kerr--AdS. In Section~\ref{variationsforkerradsinspecificcoordinatesystems}, I examine the charges associated with $\xi, \eta_i$ and $\bt$ in different coordinate systems for Kerr--AdS, showing that the integrability condition holds irrespective of choice of coordinate system. In Section~\ref{horizonvariationlaw}, I close a gap in Comp\`ere's argument for the first law \cite{Compere} by showing that the horizon need not remain at fixed coordinates, and in Section~\ref{firstlawsummary} I summarize the first-law results in this paper. I address other integrable charges, such as $H_{2 \pi \z/\ka}$ and $H_{\bt/\sqrt{\Xi}}$, relate conditions on general $\chi$ to the first law and to the Quantum Statistical Relation, and give conditions for $H^{\bs I}_{\hat \de \chi} = 0$ and $H^{\bs I}_{\hat \de \chi} = \de K$ in Section~\ref{otherintegrable}. Section~\ref{conclusion} concludes. 

This paper is based in part on my Ph.D.~thesis, a modified version of which appears as \cite{arxivthesis}. The $H^{\bs I}_\chi$ construction appears there. New material in this work, relative to that version, includes the main integrability condition \eqref{integrabilitycondition}, the explicit expression \eqref{kchiEHliewg3} for $\bs k^{EH}_\chi (\lie_w g_{ab},g_{ab})$, the $C[\chi]$ construction in Section~\ref{variationssummary}, and most of Section~\ref{otherintegrable}.

\section{Iyer--Wald Formalism and the Barnich and Comp\`ere Method} \label{IyerWald}

The Iyer--Wald or covariant phase space formalism (see, e.g.,~\cite{WaldZoupas,GaoWald,IyerWald94,Wald90,IyerWald95,Wald93}) has been used by many authors to discuss conserved quantities in spacetime, including in the Kerr--AdS geometry (see, e.g.,~\cite{Hollands,AshtekarPawlowski,HajianSheikh-Jabbari}). The general description follows \cite{IyerWald94}, specified to Einstein--Hilbert gravity; the notation $\bs K^K_\chi$ follows BC, and the notation for $\bs k^{EH}_\chi(\de g_{ab},g_{ab})$ follows BC and HSJ. 

In this paper I focus exclusively on Einstein--Hilbert gravity. In this case, the Lagrangian 
\begin{align}
    L^{EH} &= \f{R-2\La}{16\pi},
\end{align}
with $\La$ fixed, depends only on the metric $g_{ab}$ and its derivatives. Consider a series of (vacuum) solutions to this theory, each associated with a metric $g_{ab}$. We can define the solution space as the space of spacetimes which extremize the action associated with $L^{EH}$; when describing the solution space for Kerr--AdS, I also require the solutions to be Kerr--AdS (with fixed $\La$), rather than generic vacuum spacetimes. When comparing ``nearby solutions''---those with metrics $g_{ab}$ and $g_{ab} + \de g_{ab}$, where $\de$ represents an infinitesimal variation---the Hamiltonian $H_\chi$ associated with a Killing vector $\chi^a$, \emph{if it exists}, satisfies (see, e.g.,~\cite{WaldZoupas,BarnichCompere,HajianSheikh-Jabbari})
\begin{align}
    \de H_\chi &= \oint_S \bs k^{EH}_\chi(\de g_{ab},g_{ab}), \label{deHchi1}
\end{align}
where
\begin{align}
    \bs k^{EH}_\chi(\de g_{ab},g_{ab}) &= - \de \bs K^K_\chi + \bs K^K_{\de \chi} - \chi \cdot \bs \Th^{EH}(\de g_{ab},g_{ab}). \label{kEHchidef}
\end{align}
$\bs K^K_\chi$ is the Komar $(D-2)$-form
\begin{align}
    (\bs K^K_\chi)_{c_1 \ldots c_{D-2}} &\equiv +\f{1}{16\pi} \na^a \chi^b \bs \ep_{a b c_1 \ldots c_{D-2}} \nn 
    &= \left(\f{1}{32\pi} * d \chi^\flat\right)_{c_1 \ldots c_{D-2}}, \label{KKchidef}
\end{align}
which is also the negative of the Noether charge form $\bs Q_\chi^{EH}$. $\bs \Th^{EH}(\de g_{ab},g_{ab})$ is the symplectic potential form, which can be written as
\begin{align}
    \bs \Th^{EH}(\de g_{ab},g_{ab}) &= \f{1}{16\pi} v^{EH}(\de g_{ab},g_{ab}) \cdot \bs \ep \nn 
    v_a^{EH}(\de g_{de},g_{de}) &= \na^b \de g_{ab} - g^{bc} \na_a \de g_{bc}. \label{Thetaandv}
\end{align}

The $\bs K^K_{\de \chi}$ term is found by substituting $\de \chi^a$ for $\chi^a$ in \eqref{KKchidef}. This is included for situations where the vector $\chi^a$ has contravariant components which vary along with the spacetime variation, so that $\chi^a \to \chi^a + \de \chi^a$ under $g_{ab} \to g_{ab} + \de g_{ab}$ \cite{BarnichCompere}. If $\de \chi^a \neq 0$, let $(\chi^{(0)})^a$ be the value of $\chi^a$ in the unvaried spacetime, with $\de (\chi^{(0)})^a = 0$, so that in the spacetime associated with metric $g_{ab} + \de g_{ab}$, $\chi^a = (\chi^{(0)})^a + \de \chi^a$. To linear order in the variation, $\chi \cdot \bs \Th^{EH}(\de g_{ab}, g_{ab}) = \chi^{(0)} \cdot \bs \Th^{EH}(\de g_{ab},g_{ab})$, and, again to linear order in the variation, by linearity of $\bs K^K_{\chi}$ with respect to $\chi$,
\begin{align}
    \de \bs K^K_\chi &= \de \bs K^K_{\chi^{(0)}} + \bs K^K_{\de \chi}.
\end{align}
This implies that
\begin{align}
    {\bs k^{EH}_\chi(\de g_{ab},g_{ab}) = \bs k^{EH}_{\chi^{(0)}}(\de g_{ab},g_{ab}),}  \label{kEHchikEHchi0}
\end{align}
so that $\bs k^{EH}_\chi(\de g_{ab},g_{ab})$ gives the same value as if the vector $\chi$ were replaced with the vector with unvarying contravariant components, equal to $\chi^a$ in the unvaried spacetime. This will be useful later on when I discuss cases where $\de \chi^a \neq 0$. 

I extend the definition of $\bs k^{EH}_\chi$ to allow for finite arguments, by writing, following \cite{BarnichCompere,HajianSheikh-Jabbari} (adapting for this paper's normalization conventions)
\begin{align}
    &(\bs k^{EH}_\chi(q_{ab},g_{ab}))_{a_1 \ldots a_{D-2}} \nn 
    &= \frac{1}{16\pi} \bs \ep_{a_1 \ldots a_{D-2} m n} \left[ \chi^{[n} \na^{m]} q^{pq} g_{pq} - \chi^{[n} \na_p q^{m]p} \right. \nn 
    &\qquad \left.  + \chi_p \na^{[n} q^{m]p} + \f12 q^{pq} g_{pq} \na^{[n} \chi^{m]} - q^{p[n} \na_p \chi^{m]}\right],
\end{align}
which reduces to \eqref{kEHchidef} when $q_{ab} = \de g_{ab}$. Similarly, I use $\bs \Th^{EH}(q_{ab},g_{ab}) = \frac{1}{16\pi} v^{EH}(q_{ab}, g_{ab})\cdot \bs \ep$ with $v^{EH}(q_{ab},g_{ab}) = \na^b q_{ab} - g^{bc} \na_a q_{bc}$ for finite $q_{ab}$. $\bs k^{EH}_\chi(q_{ab},g_{ab})$ and $\bs \Th^{EH}(q_{ab},g_{ab})$ are linear in $q_{ab}$. Note that due to the explicit dependence of $\bs k^{EH}_\chi$ and $\bs \Th^{EH}$ on the metric $g_{ab}$, if there are different spacetimes being considered, the metric in the second argument always determines which covariant derivative, Levi-Civita tensor, etc.~are used.

For solutions to Einstein--Hilbert gravity, i.e.,~vacuum, $d \bs k^{EH}_\chi(\de g_{ab},g_{ab}) = 0$. On a hypersurface $\Si$ with boundary $\pa \Si$, this implies $\oint_{\pa \Si} \bs k^{EH}_\chi(\de g_{ab},g_{ab}) = \int_\Si d \bs k^{EH}_\chi(\de g_{ab},g_{ab}) = 0$. Decomposing $\pa \Si$ into an interior boundary $S_1$ and an exterior one $S_2$, this implies (choosing the ``outward-pointing'' orientation for both) $\oint_{S_1} \bs k^{EH}_\chi(\de g_{ab},g_{ab}) = \oint_{S_2} \bs k^{EH}_\chi(\de g_{ab},g_{ab})$. For black hole spacetimes, this means that $\oint_S \bs k^{EH}_\chi(\de g_{ab},g_{ab})$ is independent of choice of $S$, provided that $S$ encloses the black hole singularity (as pointed out in, e.g.,~\cite{HajianSheikh-Jabbari}).

$H_\chi$ exists and is \emph{integrable} over a solution space if, under two separate variations $\de_1, \de_2$ (where both $g_{ab} + \de_1 g_{ab}$ and $g_{ab} + \de_2 g_{ab}$ lie within the solution space) \cite{WaldZoupas},
\begin{align}
    \de_1 \de_2 H_\chi - \de_2 \de_1 H_\chi = 0. \label{de1de2Hcondition}
\end{align}
(In the literature, ``integrable'' is used to describe both charges which are the result of integration and solution-space one-forms which can be integrated; see, e.g.,~HSJ. I use ``integrable'' to describe the charges.) 
This statement implies the \emph{integrability conditions} which can be written as (see \cite{CompereMao,HajianSheikh-Jabbari})
\begin{align}
    0 &= \oint_S \left( \chi \cdot \bs \om^{EH}(\de_1 g_{ab}, \de_2 g_{ab},g_{ab}) \right. \nn 
    &\qquad \left. - \bs k^{EH}_{\de_1 \chi} (\de_2 g_{ab},g_{ab}) + \bs k^{EH}_{\de_2 \chi} (\de_1 g_{ab},g_{ab}) \right), \label{integrabilityincludingvariations}
\end{align}
where $\bs \om^{EH}(\de_1 g_{ab}, \de_2 g_{ab}, g_{ab})$ is the symplectic current $(D-1)$-form, 
\begin{align}
    &\bs \om^{EH}(\de_1 g_{ab},\de_2g_{ab},g_{ab})  \nn 
    &\equiv \de_1 \bs \Th^{EH}(\de_2 g_{ab},g_{ab}) - \de_2 \bs \Th^{EH}(\de_1 g_{ab},g_{ab}). \label{integrabilityomegaform}
\end{align}

If the integrability conditions do not hold, then I say that $H_\chi$ is not integrable, by which I mean that there exists no quantity $H_\chi$ whose variation is $\oint_S \bs k^{EH}_\chi (\de g_{ab},g_{ab})$ (equivalently, that $\oint_S \bs k^{EH}_\chi(\de g_{ab},g_{ab})$ is not a ``total $\de$-differential,'' i.e.,~not a total variation); for convenience, I will write $\de H_\chi$ as \eqref{deHchi1} even in cases where $H_\chi$ is not integrable. For Kerr--AdS, $H_\xi, H_{\eta_i}$ are integrable, but $H_\bt$ is not \cite{HajianSheikh-Jabbari}. 

Note that $\bs k_\chi^{EH}(\de g_{ab},g_{ab})$ is linear in the vector $\chi$ and satisfies $\bs k^{EH}_{f \chi} (\de g_{ab},g_{ab}) = f \bs k_{\chi}^{EH} (\de g_{ab},g_{ab})$. This means that
\begin{align}
    \de H_{f \chi} = f \de H_\chi.
\end{align}
In general, the integrability of $H_\chi$ does not imply the integrability of $H_{f \chi}$ for a given $f$, and vice versa. $\bs k^{EH}_\chi(\de g_{ab},g_{ab})$ is also linear in $\de g_{ab}$. 

\subsection{Path Through Solution Space}

Equation \eqref{deHchi1} gives the variation in $H_\chi$ but not the value of $H_\chi$ itself. For an integrable $H_\chi$, the value of $H_\chi$ can be found for a given spacetime with metric $g_{ab}$ by comparing the spacetime to a background reference spacetime with metric $\bar g_{ab}$. Here, both $g_{ab}$ and $\bar g_{ab}$ are in the solution space; they need not be of generalized Kerr--Schild form. Define a set of spacetimes with metric $g^{(s)}_{ab}$ with $s \in [0,1]$, all in the solution space, smoothly interpolating between $g^{(0)}_{ab} \equiv \bar g_{ab}$ and $g^{(1)}_{ab} = g_{ab}$. Then the $H_\chi$ associated with $g_{ab}$ as compared to a background $\bar g_{ab}$ can be written as (\cite{WaldZoupas, BarnichCompere, HajianSheikh-Jabbari} and others) 
\begin{align}
    H_\chi &= \int_0^1 ds \oint_S \bs k^{EH}_\chi \left( \f{d g_{ab}^{(s)}}{ds}, g_{ab}^{(s)}\right). \label{Hasintegral}
\end{align}

The integrability condition ensures that $H_\chi$ depends only on the endpoints $g^{(0)}_{ab}$ and $g^{(1)}_{ab}$ and not on the intermediate $g^{(s)}_{ab}$  values. 

Here, I follow the analysis of BC \cite{BarnichCompere}, who use this argument to define the conserved charge associated with $\chi$. They allow $\chi$ to have varying contravariant components, so that the components of $\chi$ associated with $g_{ab}^{(s)}$ are $(\chi^{(s)})^a$. Letting $\g$ be the path through solution space, BC give $H_\chi$ as (slightly modifying notation) 
\begin{align}
    &H_\chi = -\oint_S \bs K_\chi^K + \oint_S \overline{\bs K^K_{\chi}} + \oint_S \bs C_{\chi;\gamma} \label{BC3.9H} \\
    &\bs C_{\chi;\gamma} = \nn  
    &\int_0^1 ds \oint_S \left( \bs K^K_{\f{d}{ds} \chi^{(s)}}\left(g^{(s)}_{ab}\right) - \chi^{(s)} \cdot \bs \Th^{EH}\left( \f{d g^{(s)}_{ab}}{ds},g^{(s)}_{ab}\right)\right), \label{BC3.9v1}
\end{align}
where $\bs K^K_\chi$ is the Komar form associated with the full spacetime, $\overline{\bs K^K_\chi}$ the Komar form associated with the background spacetime, and $\bs K^K_{d \chi^{(s)}/ds}(g^{(s)}_{ab})$ is the Komar form associated with $d (\chi^{(s)})^a/ds$ and metric $g^{(s)}_{ab}$. The integration surface $S$ maintains the same coordinates in each spacetime. This formula can be used to calculate $H_\chi$ for any given path, but it will only give a path-independent result if $H_\chi$ is integrable. In Section~\ref{KerrSchild}, I adapt the BC method to spacetimes that admit a generalized Kerr--Schild decomposition. 

BC apply their conserved quantities to a Smarr relation for Kerr--AdS, which I will revisit in \cite{Paper2}. 

\subsection{Proof of First Law and Integrability of Charges} \label{firstlaw}

If $\mc E = H_\xi, \mc J_i = -H_{\eta_i}$, then there are various ways of showing that the first law of black hole mechanics,
\begin{align}
    \de \mc E = \sum_i \Om_i \de \mc J_i + \f{\ka \de A}{8\pi}, \label{firstlaw2}
\end{align}
is satisfied. (The identification $T = \ka/2\pi$ and $S = A/4$ relates \eqref{firstlaw2} back to \eqref{firstlaw0}.) One method, following \cite{Compere}, involves evaluating $\bs k^{EH}_\z (\de g_{ab},g_{ab})$, where $\z$ is the Killing vector tangent to the null generators of the horizon from \eqref{zetaxi}. Because $\bs k^{EH}_\z (\de g_{ab},g_{ab})$ can be integrated on an arbitrary closed surface $S$ enclosing the singularity, $S$ can be taken to be on the black hole horizon, as in \cite{Compere}. 

Let $H$ (not to be confused with the Hamiltonian or the Kerr--Schild scalar) be a closed $(D-2)$-surface on the horizon of the black hole, and let $H$ remain at the same coordinates when comparing two nearby black hole solutions. It does not lie on the bifurcation surface itself, unlike in, e.g.,~\cite{IyerWald94}. Then, 
\begin{align}
    \oint_H \bs k^{EH}_{ \z} (\de g_{ab},g_{ab}) &= \f{\ka \de A}{8\pi}, \label{ointHkEHzeta}
\end{align}
where $A$ is the area of the horizon and $\ka$ is the surface gravity, satisfying
\begin{align}
     \z^a \na_a  \z^b &= \ka  \z^b,
\end{align}
in the unvaried spacetime. The proof of \eqref{ointHkEHzeta} is in \cite{Compere}, based on the original derivation by Bardeen, Carter and Hawking \cite{BCH}.\footnote{The derivation does not require the black hole to be a solution to the Einstein--Hilbert vacuum equations; it happens that $\oint_H (-\de \bs K^K_\z + \bs K^K_{\de \z} - \z \cdot \bs \Th^{EH}(\de g_{ab},g_{ab})) = \ka \de A/8\pi$. Specifically, since $\oint_H (-\bs K^K_\z )= \f{\ka A}{8\pi}$, $\oint_H (-\de \bs K^K_\z) = \frac{\de (\ka A)}{8\pi}$. The other two terms supply $-\frac{A \de \ka}{8\pi}$, so that the sum is $\f{\ka \de A}{8\pi}$. In spacetimes which are not solutions to Einstein--Hilbert gravity, $\bs \Th^{EH}(\de g_{ab},g_{ab})$ is no longer the symplectic potential form for that theory, but is still given by $(\bs \Th^{EH}(\de g_{ab},g_{ab}))_{a_1 \ldots a_{D-1}} = \f{1}{16\pi} ( \na^b \de g_{ab} - g^{bc} \na_a \de g_{bc})g^{ad} \bs \ep_{d a_1 \ldots a_{D-1}}$.}  As I show in Section~\ref{horizonvariationlaw}, the condition that $H$ remain at the same coordinates in the initial and varied spacetimes can be relaxed. 

If $\z^a = \xi^a + \sum_i \Om_i \eta_i^a$, in the Einstein--Hilbert theory, by linearity of $\bs k^{EH}_\chi(\de g_{ab},g_{ab})$ with respect to $\chi$,
\begin{align}
    \f{\ka \de A}{8\pi} &= \oint_H \bs k^{EH}_{ \z}(\de g_{ab},g_{ab}) \nn 
    &= \oint_H \bs k^{EH}_\xi (\de g_{ab}, g_{ab}) + \sum_i \Om_i \oint_H \bs k^{EH}_{\eta_i} (\de g_{ab},g_{ab}) \nn 
    &= \de H_\xi + \sum_i \Om_i \de H_{\eta_i}.
\end{align}
Since $H_\xi$ and $H_{\eta_i}$ are integrable and equal to (respectively) $\mc E$ and $-\mc J_i$, the first law \eqref{firstlaw2} follows. If the decomposition $ \z^a = \bt^a + \sum_i \om_i \eta_i^a$ is used instead,
\begin{align}
    \f{\ka \de A}{8\pi} &= \de H_\bt + \sum_i \om_i \de H_{\eta_i},
\end{align}
or
\begin{align}
    \de H_\bt &= \f{\ka \de A}{8\pi} + \sum_i \om_i \de \mc J_i.
\end{align}
The issue here is that the right-hand side is not a total variation, as pointed out by GPP. Relatedly, the left-hand side, $\de H_\bt$, is not a total variation, because $H_\bt$ is not integrable. 

To evaluate $\oint_S \bs k^{EH}_\chi(\de g_{ab},g_{ab})$, for $\chi = \xi, \eta, \bt$ in four-dimensional Kerr--AdS, HSJ consider ``parametric variations of the metric,'' given in terms of parameters $m$ and $a$ by
\begin{align}
    \de g_{ab} &= \f{\pa g_{ab}}{\pa m} \de m + \f{\pa g_{ab}}{\pa a} \de a.
\end{align}
They use coordinates which are asymptotically nonrotating; I revisit HSJ's calculation (and coordinates) in Section~\ref{ABLCoordinates}. Given these, they find
\begin{align}
    \oint_S \bs k^{EH}_\xi (\de g_{ab},g_{ab}) &= \de \left( \f{m}{\Xi^2}\right) = \de \mc E \nn 
    \oint_S \bs k^{EH}_{\eta} (\de g_{ab},g_{ab}) &= -\de \left( \f{m a}{\Xi^2}\right) = - \de \mc J,
\end{align}
consistent with $H_\xi = \mc E, H_\eta = -\mc J$. By contrast, they point out that the charge associated with the Boyer--Lindquist $\pa_\tau$ (that is, $\bt$) is not integrable. Specifically, 
\begin{align}
    \de H_\bt = \oint_S \bs k^{EH}_\bt(\de g_{ab},g_{ab}) = \de \mc E - \f{a}{l^2} \de \mc J,
\end{align}
which is not a total variation. In what follows I consider parametric variations similar to those of HSJ. I let $s$ be a parameter in the solution space, with $s = 0$ corresponding to the unvaried spacetime, and then let $m = m^{(s)}, a = a^{(s)}$. I then define the variation $\de$ as $\de = \de s \f{\pa}{\pa s}$, evaluated at constant coordinates and at $s = 0$, so that
\begin{align}
    \de g_{ab} &= \de s \left.\left( \f{\pa g_{ab}}{\pa m} \f{d m^{(s)}}{ds} + \f{\pa g_{ab}}{\pa a} \f{d a^{(s)}}{ds}\right)\right|_{s=0}. \label{deltagab}
\end{align}

HSJ point out that the Hamiltonian associated with $2 \pi \z / \ka$ is integrable and equal to the black hole entropy $S = A/4$, similarly setting $\de H_{2\pi \z/\ka} = \oint_S \bs k^{EH}_{2\pi \z/\ka} (\de g_{ab},g_{ab})$.  Several authors \cite{Gao,Campos24,Campos25,Campos26} have also noted that (in four dimensions) $H_{\bt/\sqrt{\Xi}}$ is integrable, and can be used to construct a first law, referred to in \cite{Campos24,Campos25,Campos26} as the Alternative Thermodynamic Theory (ATT). In this case,
\begin{align}
    \oint_S \bs k^{EH}_{\bt/\sqrt{\Xi}}(\de g_{ab},g_{ab}) &= \de\left( \f{m}{\Xi^{3/2}}\right) = \de \left( \f{\mc F}{\sqrt{\Xi}}\right) = \de H_{\bt/\sqrt{\Xi}}.
\end{align}
That is, one can use $H_{\bt/\sqrt{\Xi}} = \mc F/\sqrt{\Xi}$, even though $H_\bt = \mc F$ cannot be used as an integrable charge. The vector $\z/\sqrt{\Xi} = \bt/\sqrt{\Xi} +(\om/\sqrt{\Xi}) \eta$ is also a Killing vector tangent to the null generators of the horizon, and is associated with surface gravity $\ka/\sqrt{\Xi}$. The first law then reads (with constant $\La$)
\begin{align}
    \de H_{\bt/\sqrt{\Xi}} &= \de \left(\frac{\mc F}{\sqrt{\Xi}}\right) = \f{\om}{\sqrt{\Xi}} \de \mc J + \f{\ka }{8\pi \sqrt{\Xi}} \de A. \label{ATTfirstlawnoLambdavar}
\end{align}
For Kerr--de Sitter, the Hamiltonian associated with $\z/\ka$ and the equivalent of the ATT appear in \cite{Chrusciel}. I return to $2\pi \z/\ka$ and the ATT in Section~\ref{otherintegrable}. 

To address integrability, I apply the BC method to Kerr--Schild spacetimes, Kerr--AdS in particular, yielding the integrability condition \eqref{integrabilitycondition}, which is equivalent to the statements \eqref{de1de2Hcondition} and \eqref{integrabilityincludingvariations}.

\section{Use of Kerr--Schild Decomposition} \label{KerrSchild}

In this section I apply the argument of BC to a specific path through the configuration space associated with a generalized Kerr--Schild spacetime. It yields a simple form for the conserved charge,
\begin{align}
    \boxed{H^{\bs I}_\chi = \oint_S \bs I^{EH}_\chi,} \label{HIchidef}
\end{align}
where $S$ is a closed $(D-2)$-surface. In vacuum black hole spacetimes, $S$ can be any such surface enclosing the black hole singularity. $\bs I^{EH}_\chi$ is
\begin{align}
    \boxed{\bs I^{EH}_\chi = -\bs K^K_\chi + \overline{\bs K^K_\chi} - \chi \cdot \bs \tht^{EH}, }\label{IEHchi}
\end{align}
where $\bs K^K_\chi$ and $\overline{\bs K^K_\chi}$ are the Komar forms associated with the full and (Kerr--Schild) background spacetimes, respectively, and $\bs \tht^{EH}$ is defined in terms of the Kerr--Schild correction. 

Under certain conditions, to be discussed in this and the following section, $H^{\bs I}_\chi = H_\chi$. This gives a convenient definition of conserved charge which produces the Hamiltonian associated with $\chi$. When applied to Kerr--AdS, $H^{\bs I}_\chi$ gives
\begin{align}
    H^{\bs I}_\xi = \mc E, \qquad H^{\bs I}_{\eta_i} = - \mc J_i, \qquad H^{\bs I}_\bt = \mc F,
\end{align}
as I show in Section~\ref{chargesinKerrAdS}.

This construction has many attractive properties, including that for vacuum black holes it can be calculated on an arbitrary surface $S$ enclosing the singularity, rather than only at infinity. I further show in Section~\ref{Einsteintensor} that the exterior derivative $d \bs I^{EH}_\chi$ is linear in the conserved current $T^a_b \chi^b$, and show in Section~\ref{connectiontootherdefinitions} that the inverse Hodge dual of $\bs I_\chi^{EH}$ is equal, up to normalization and a factor of $\sqrt{-g}$, to the Abbott--Deser and KBL superpotentials. 

In Section~\ref{varyingKS}, I show that under a variation $\hat \de$ which preserves the Kerr--Schild background spacetime and for which $\hat \de \chi^a = 0$, $H_\chi$ is integrable and is given by $H^{\bs I}_\chi$. Finally, generalizing to the case $\hat \de \chi^a \neq 0$, I show in Section~\ref{wherechivaries} that
\begin{align}
    \hat \de H_\chi^{\bs I} =  \hat \de H_\chi + H^{\bs I}_{\hat \de \chi}. \label{integrabilitywithhats} 
\end{align}
This shows that (for variations which keep the background metric fixed), $H_\chi$ is integrable if $H^{\bs I}_{\hat \de \chi}$ is a total variation, and is not integrable otherwise. 

\subsection{Exact Integration Using Kerr--Schild Form}

Consider a generalized Kerr--Schild spacetime (as defined at the start of Section~\ref{geometryandconventions}). As usual, the inverse metrics are related by
\begin{align}
    g^{ab} &= \bar g^{ab} - h^{ab}
\end{align}
where $h^{ab} = H k^a k^b$; $k_a$ can be raised and lowered using either $g_{ab}$ or $\bar g_{ab}$. The Kerr/Myers--Perry (with $\bar g_{ab}$ being the Minkowski space metric) and Kerr--(A)dS spacetimes (with $\bar g_{ab}$ being (A)dS) can be written in this form. 

Consider a particular background/full spacetime given by $g_{ab}^{(0)} = \bar g_{ab}, g_{ab}^{(1)} = g_{ab}$. Specify a path through the configuration space, given by 
\begin{align}
    g^{(s)}_{ab} = \bar g_{ab} + s h_{ab} = \bar g_{ab} + s H k_a k_b.
\end{align}
For the moment, I work off-shell, in that I do not require that $g_{ab}^{(s)}$ satisfy Einstein's equations. 

Since $k_a$ is null and geodesic with respect to $\bar g_{ab}$, $g^{(s)}_{ab}$ is also in Kerr--Schild form. This means that the usual properties associated with the Kerr--Schild form hold: $k_a$ is null and geodesic with respect to $g^{(s)}_{ab}$, $h_{ab}$ can be raised and lowered using $g^{(s)}_{ab}$, and $(g^{(s)})^{ab} = \bar g^{ab} - s h^{ab}$. 

Let $\chi^a$ be a vector with unvarying components ($(\chi^{(s)})^a = \chi^a$), which is a Killing vector with respect to each of the spacetimes $g^{(s)}_{ab}$ ($\lie_\chi g^{(s)}_{ab} = 0 \: \forall s \in [0,1]$), where $\lie_\chi$ is the Lie derivative operator with respect to the vector $\chi$. Following BC's construction, I define a differential form $\bs I_\chi^{EH}$ associated with $\chi$ by 
\begin{align}
    \bs I_\chi^{EH} \equiv \int_0^1 ds \: \bs k^{EH}_\chi \left( \f{d g_{ab}^{(s)}}{ds}, g_{ab}^{(s)}\right) .
\end{align}
This definition holds off-shell.

I define the integral of this form over a closed surface $S$ to be $H^{\bs I}_\chi$, \eqref{HIchidef}. Under certain circumstances, to be discussed in Sections~\ref{varyingKS} and \ref{wherechivaries}, $H_\chi^{\bs I}$ is equal to $H_\chi$ from \eqref{Hasintegral} and \eqref{BC3.9v1}, when $g^{(s)}_{ab}$ are solutions to Einstein--Hilbert gravity. The reason I include the $\bs I$ symbol on $H^{\bs I}_\chi$ is to distinguish it from $H_\chi$, because $H^{\bs I}_\chi$ is not always equal to $H_\chi$. Off-shell, $H_\chi^{\bs I}$ will in general be $S$-dependent. By contrast, as I show in Section~\ref{Einsteintensor}, on-shell for a (vacuum) black hole in Einstein gravity, such as Kerr--AdS, $d \bs I^{EH}_\chi = 0$ and $H_\chi^{\bs I}$ is independent of the choice of integration surface $S$ enclosing the singularity.

As argued by BC, the integral over the $-\de \bs K^K_\chi$ term gives
\begin{align}
    \int_0^1 ds \left(\left.-\f{d}{ds} \bs K^K_\chi\right|_{g^{(s)}_{ab}}\right) &= -\left.\bs K^K_\chi\right|_{g_{ab}} +\left. \bs K^K_\chi\right|_{\bar g_{ab}}.
\end{align}
Let $\bs K^K_\chi$ be the value of the Komar form for the full spacetime $g_{ab}$ and $\overline{\bs K^K_\chi}$ be the value of the Komar form for the background spacetime.

For the integral over the symplectic potential part, expressed as $\bs C_{\chi;\g}$ (with $\de \chi^a = 0$) in \eqref{BC3.9v1}, 
\begin{align}
    &-\int_0^1 ds \: \chi \cdot \bs \Th^{EH}\left( \f{d g^{(s)}_{ab}}{ds},g^{(s)}_{ab}\right) \nn 
    &= -\f{1}{16\pi} \int_0^1 ds \: \chi \cdot \left( v^{EH}\left( \f{dg^{(s)}_{ab}}{ds},g^{(s)}_{ab}\right) \cdot \bs \ep^{(s)}\right).
\end{align}
$\bs \ep^{(s)}$ is the volume form associated with $g^{(s)}_{ab}$. A property of Kerr--Schild spacetimes is that the metric determinants, and thus the $\bs \ep$, associated with the full and background spacetimes are identical; that means that $g^{(s)}_{ab} = \bar g_{ab} + s h_{ab}$ has $\bs \ep^{(s)} = \bs \ep = \overline{\bs \ep}$. 

For the $v^{EH}$ term,  note first
\begin{align}
    \f{d g_{ab}^{(s)}}{ds} = h_{ab}. \label{dgabsds}
\end{align}
Then,
\begin{align}
    &v^{EH}_a\left( \f{d g^{(s)}_{de}}{ds}, g_{de}^{(s)}\right) \nn
    &= (\na^{(s)})^b \left( \f{d g^{(s)}_{ab}}{ds}\right) - (g^{(s)})^{bc} \na^{(s)}_a \left( \f{d g^{(s)}_{bc}}{ds}\right) \nn 
    &= (\na^{(s)})^b h_{ab} - (g^{(s)})^{bc} \na_a^{(s)} h_{bc},
\end{align}
where $\na^{(s)}_a$ is the covariant derivative compatible with $g^{(s)}_{ab}$ and $(\na^{(s)})^b = (g^{(s)})^{ab} \na^{(s)}_a$. 
The last term vanishes since $(g^{(s)})^{bc} h_{bc} = (\bar g^{bc} - H k^b k^c)h_{bc} = 0$.

For the remaining term, define $V^{EH}_a$ to be
\begin{align}
    V^{EH}_a &\equiv \bar \na^b h_{ab}.
\end{align}
In fact, $(\na^{(s)})^b h_{ab}$ is independent of $s$ and equal to $V^{EH}_a$. (In particular, setting $s = 1$ gives $\na^b h_{ab} = V^{EH}_a$.) To show this, expand: 
\begin{align}
    (\na^{(s)})^b h_{ab} &= (\na^{(s)})^b (H k_a k_b) \nn 
    &= k_a (\na^{(s)})^b (H k_b) + H k_b (\na^{(s)})^b k_a.
\end{align}
$k_b (\na^{(s)})^b k_a = 0$ since $k_a$ is geodesic with respect to $g^{(s)}_{ab}$. What remains is
\begin{align}
    (\na^{(s)})^b h_{ab} &= k_a (\na^{(s)})^b (H k_b) \nn 
    &= k_a \na^{(s)}_b (H k^b) \nn 
    &= k_a \f{1}{\sqrt{-g^{(s)}}}\pa_b (\sqrt{-g^{(s)}} H k^b).
\end{align}
Since $\sqrt{-g^{(s)}}$ is independent of $s$ and is equal to $\sqrt{-\bar g}$, the result is $s$-independent, and thus is necessarily also equal to $(\na^{(0)})^b h_{ab} = \bar \na^b h_{ab}$. Thus,
\begin{align}
    v^{EH}_a\left( \f{d g^{(s)}_{de}}{ds}, g_{de}^{(s)}\right) &= V^{EH}_a. \label{vEHa}
\end{align}
As a consequence of the Kerr--Schild form, then, $v_a^{EH}\left( \f{d g_{de}^{(s)}}{ds}, g_{de}^{(s)}\right)$ has constant components along the path through configuration space.

Defining $\bs \tht^{EH}$ to be
\begin{align}
    \bs \tht^{EH} \equiv \f{1}{16\pi} V^{EH} \cdot \bs \ep,
\end{align}
write $\bs \Th^{EH}\left( \f{d g^{(s)}_{ab}}{ds},g^{(s)}_{ab}\right) = \bs \tht^{EH}$, so that
\begin{align}
    -\int_0^1 ds \: \chi \cdot \bs \Th^{EH} \left( \f{d g_{ab}^{(s)}}{ds}, g_{ab}^{(s)}\right) &= - \int_0^1 ds \: \chi \cdot \bs \tht^{EH} \nn 
    &= - \chi \cdot \bs \tht^{EH},
\end{align}
since $\chi$ and $\bs \tht^{EH}$ are $s$-independent. This produces \eqref{IEHchi} and thus
\begin{align}
    H_\chi^{\bs I} &= \oint_S \left( - \bs K^K_\chi + \overline{\bs K^K_\chi} - \chi \cdot \bs \tht^{EH}\right).
\end{align}

Define the inverse Hodge dual of $\bs I^{EH}_\chi$ as  
\begin{align}
    \bs i^{EH}_\chi \equiv *^{-1} \bs I^{EH}_\chi.
\end{align}
Then,
\begin{align}
    (\bs i^{EH}_\chi)^{ab} &=\f{1}{16\pi} \left( -\na^a \chi^b + \overline{\na^a \chi^b} + \chi^{[a} \bar \na_c h^{b]c}\right). \label{ichiEHdef1}
\end{align}

The expressions for $\bs I^{EH}_\chi$ and $\bs i^{EH}_\chi$ appeared in my thesis \cite{Ballikthesis} and in the related arXiv posting, \cite{arxivthesis}. As pointed out by T.~de L.~Campos in private correspondence, \eqref{ichiEHdef1} corresponds to equations (28--29) in \cite{Jaraba} (up to the background Komar term), derived for the generalized Kerr--Schild framework through the Iyer--Wald formalism. 

As I show in Appendix~\ref{KomarDifferenceAppendix}, the Komar difference can be written exactly as
\begin{align}
    \na^a \chi^b - \overline{\na^a \chi^b} &= - h^{c[a} \bar \na_c \chi^{b]} + \chi^c \bar \na^{[a}h^{b]}_c,\label{komardifference}
\end{align}
giving
\begin{align}
    (\bs i^{EH}_\chi)^{ab} &= \f{1}{16\pi} \left( h^{c[a} \bar \na_c \chi^{b]} - \chi^c \bar \na^{[a}h^{b]}_c + \chi^{[a}  \bar \na_c h^{b] c}\right).\label{iEHchi2}
\end{align}
Equivalently,
\begin{align}
    (\bs i^{EH}_\chi)^{ab} &= \f{1}{16\pi} \left( h^{c[a}  \na_c \chi^{b]} - \chi^c  \na^{[a}h^{b]}_c + \chi^{[a}  \na_c h^{b] c}\right),\label{iEHchi2fullcov}    
\end{align}
showing that $\bs I^{EH}_\chi$ is exactly linear in $h_{ab}$. 

\subsection{Connection to Einstein Tensor} \label{Einsteintensor}

$\bs I^{EH}_\chi$ is related to the Einstein tensor, and so is related to a conserved current, in the following way.  If
\begin{align}
    \bar R_{ab} k^a k^b = 0 \label{barRabkakb}
\end{align}
holds, which is the case for Kerr--(A)dS and Kerr/Myers--Perry, then
\begin{align}
    {\bar \na_a (\bs i^{EH}_\chi)^{ab} = \na_a (\bs i^{EH}_\chi)^{ab} = \f{1}{16\pi} (G^b_a - \bar G^b_a) \chi^a,} \label{ixiGxi}
\end{align}
where $G^a_b$ and $\bar G^a_b$ are the Einstein tensors for the full and background spacetimes. The result is exact, and is a consequence of the exact equalities
\begin{align}
    &\bar \na_a (\na^a \chi^b - \overline{\na^a \chi^b}) = \na_a (\na^a \chi^b - \overline{\na^a \chi^b}) \nn 
    &= - (R^b_a - \bar R^b_a) \chi^a, \label{KomarDifferenceRicci}
\end{align}
and
\begin{align}
    \bar \na_a (\chi^{[a} (V^{EH})^{b]}) = \na_a (\chi^{[a} (V^{EH})^{b]}) = - \f12(R - \bar R)\chi^b, \label{chiVEH}
\end{align}
the proofs of which are in Appendix~\ref{EinsteinAppendix}.

For the rest of this subsection, fix the background spacetime to be Minkowski, de Sitter or anti-de Sitter space, with $\bar G^a_b = -\La \de^a_b$. Then $G^a_b - \bar G^a_b = 8\pi T^a_b$, where $T^a_b$ is the stress--energy tensor associated with the full spacetime. In these spaces, 
\begin{align}
    \bar\na_a (\bs i^{EH}_\chi)^{ab}=\na_a (\bs i^{EH}_\chi)^{ab} &= \f{1}{2} T^b_a \chi^a \nn 
    (d \bs I^{EH}_\chi)_{a_1 \ldots a_{D-1}} &= - T^b_a \chi^a \bs \ep_{b a_1 \ldots a_{D-1}}. \label{dIEHchi}
\end{align}
Since the current $T^a_b \chi^b$ is divergence-free ($ \na_a (T^a_b \chi^b) = 0$), $\sqrt{-g} \bs i_\chi^{EH}$ acts as a superpotential for that current. In vacuum, $T^a_b = 0$, so that
\begin{align}
    d \bs I^{EH}_\chi = 0. \label{dIEHchi=0}
\end{align}
Just as with $\bs k^{EH}_\chi(\de g_{ab},g_{ab})$, for vacuum black holes, $d \bs I^{EH}_\chi = 0$ implies that $\oint_S \bs I^{EH}_\chi$ gives the same result for all $S$ which enclose the singularity. Interestingly, in vacuum, \emph{both} terms
\begin{align}
    \oint_S \left( - \bs K^K_\chi + \overline{\bs K^K_\chi}\right), \qquad \oint_S \left( - \chi \cdot \bs \tht^{EH}\right)
\end{align}
are, individually, independent of choice of such $S$ (since $R^a_b - \bar R^a_b$ and $R - \bar R$ are zero). 

This connection to the Einstein tensor and to the conserved current $(G^b_a - \bar G^b_a) \chi^a$ provides further justification for interpreting $H^{\bs I}_\chi$ as a charge associated with $\chi$.

\subsection{Connection to Other Definitions} \label{connectiontootherdefinitions}

In this subsection I show that $\sqrt{-g} \bs i^{EH}_\chi$ exactly reproduces the superpotentials of Abbott and Deser (AD) \cite{AbbottDeser} and of Katz, Bi\v{c}\'ak and Lynden-Bell (KBL) \cite{KBL}, up to normalization factors. Both superpotentials are constructed from a background metric $\bar g_{ab}$ and a full metric $g_{ab} = \bar g_{ab} + h_{ab}$, and are linear in $h_{ab}$. The decomposition of the metric into full and background spacetime is not assumed by AD or KBL to be of Kerr--Schild form. The equality between $\sqrt{-g} \bs i^{EH}_\chi$ and the AD and KBL superpotentials is a consequence of the fact that for a Kerr--Schild decomposition, the terms quadratic and higher in $h_{ab}$ vanish identically, so that expressions which are normally approximate or only valid in the asymptotic region become exact. This means that, whereas the superpotentials are normally integrated at infinity to define a conserved charge, in the Kerr--Schild case they can be integrated exactly on an arbitrary closed surface enclosing the singularity, and produce $H^{\bs I}_\chi = \oint_S \bs I^{EH}_\chi$ as the charge.

\subsubsection{Abbott and Deser (AD) Superpotential}

AD \cite{AbbottDeser} investigate the stability of vacuum AdS (and de Sitter) spacetime under small fluctuations. They write the metric as $g_{ab} = \bar g_{ab} + h_{ab}$, where $\bar g_{ab}$ is the vacuum background spacetime and $h_{ab}$ is a correction term, not Kerr--Schild in general, which vanishes at infinity. For such a decomposition, they consider vacuum solutions and assign to each Killing vector $\bar \chi_a$ of the AdS background a conserved quantity (the ``Killing energy'') $E_{AD}[\bar\chi]$. They then show that $E_{AD}[\bar\chi]$ can be written in terms of a superpotential $\sqrt{-\bar g} \bs i_{\chi,AD}^{am}$, with
\begin{align}
    {\bs{i}}_{\chi,AD}^{am} &\equiv \f{1}{16\pi} \left(\bar \na_b K^{m a n b} \bar \chi_n - K^{mbna} \bar \na_b \bar \chi_n\right), \label{ichiADdef}
\end{align}
where 
\begin{align}
    K^{m a n b} &= \bar g^{b[m}H^{a]n} + \bar g^{n[a}H^{m]b} \nn 
    H^{m n} &= h^{m n} - \f{1}{2} \bar g^{m n} (h^{a b} \bar g_{a b}).
\end{align}
$E_{AD}[\bar\chi]$ is then expressed as
\begin{align}
    E_{AD}[\bar \chi] &= -\oint_S {\bs{i}}^{am}_{\chi,AD} d \bar S_{am}, \label{EADxi}
\end{align}
where $S$ is an integration surface. ($d \bar S_{am}$ is the directed $(D-2)$-surface element associated with $\bar g_{ab}$.) 

Deser et al.~\cite{DeserKanikTekin} show, using KS coordinates, that $E_{AD}[\bar \chi]$ reproduces the charges of GPP in arbitrary dimension; they evaluate at $r \to \infty$. In other coordinates, $E_{AD}[\bar \chi]$ can depend on the choice of integration surface. Letting $g_{ab}$ be the metric for four-dimensional Kerr--AdS in BL coordinates and $\bar g_{ab}$ the AdS metric found by setting $m = 0$ in $g_{ab}$, I verified in \emph{GRTensorIII} that the integral depends on $r$, only reproducing the GPP charges as $r \to \infty$, for $\bar \chi = \xi$ and $\eta$. 

BC note in \cite{BarnichCompere} that the AD superpotential matches their $\bs k_\chi^{EH}[\bar g;h]$ term. Since $\bs i^{EH}_\chi$ is based on integrating $\bs k_\chi^{EH}(\de g_{ab},g_{ab})$ in the case of a Kerr--Schild perturbation, it is not surprising that $\bs i^{EH}_\chi$ reproduces $\bs i_{\chi,AD}$. Indeed, for the Kerr--Schild perturbation,
\begin{align}
    \boxed{(\bs{i}^{EH}_\chi)^{a b} = {\bs{i}}_{\chi,AD}^{a b},} \label{ADequivalence}
\end{align}
exactly, as shown in Appendix~\ref{ADEquivalenceAppendix}. 

It follows that $E_{AD}[\bar \chi] = H^{\bs I}_\chi$ if $\chi^a = -\bar \chi^a$ (AD use $-\de^a_t$ for their time-translation Killing vector), and if the Kerr--Schild form is used. Since the AD superpotential reproduces conserved quantities associated with asymptotically flat or anti-de Sitter spacetimes, up to sign conventions, it follows that $H_\chi^{\bs I}$ does as well.

\subsubsection{Katz--Bi\v{c}\'ak--Lynden-Bell (KBL) Superpotential} \label{KBLconnection}

The KBL superpotential \cite{KBL,Katz85,PetrovKatz} $\sqrt{-g} \bs J^{ab}_{KBL}[\chi]$ is associated with a vector $\chi$, where $\chi$ is at least asymptotically a Killing vector, and a full ($g_{ab}$) and background  ($\bar g_{ab}$) spacetime. It is given by
\begin{align}
    &\sqrt{-g} \bs J_{KBL}^{ab}[\chi] \nn
    &\equiv \f{1}{8\pi} \left( \sqrt{-g} \na^{[a} \chi^{b]} - \overline{ \sqrt{-g} \na^{[a} \chi^{b]}} + \sqrt{-g} \chi^{[a} K_{KBL}^{b]}\right),\label{KBLdef}
\end{align}
with
\begin{align}
     K_{KBL}^a &\equiv g^{a b} \Delta^c_{bc} - g^{bc}\Delta^a_{bc}.
\end{align}
$\Delta^a_{bc}$ is the difference between the Christoffel symbols of the full and background metric,
\begin{align}
    \Delta^a_{bc} \equiv \G^a_{bc} - \overline{\G^a_{bc}}.
\end{align}
The superpotential can be used to define conserved quantities
\begin{align}
    \oint_S \sqrt{-g} \bs J^{ab}_{KBL}[\chi] d^{D-2} x
\end{align}
with $S$ at spatial or null infinity where the linearized regime holds. 

Taking linear terms in the metric variation, KBL find (eq.~(3.11) in \cite{KBL})
\begin{align}
    \bs J_{KBL}^{ab}[\chi] &=\f{1}{8\pi} (l^{c[a} \na_c \bar \chi^{b]} + \bar \chi^{[a} \na_c l^{b]c} - \na^{[a}l^{b]}_c \bar \chi^c), \label{KBL3.11a}
\end{align}
where 
\begin{align}
    l^{ab} = -\left(g^{ac}g^{bd} - \f12 g^{ab} g^{cd}\right) h_{cd}. \label{lab}
\end{align}

Deruelle and Katz \cite{DeruelleKatz05} show that for Kerr--AdS, the KBL superpotential reproduces the mass and angular momentum found by GPP,
\begin{align}
    \mc E &= -\oint_S \sqrt{-g} \bs J_{KBL}^{ab}[\xi] d^{D-2} x \nn 
    \mc J_i &= +\oint_S \sqrt{-g} \bs J_{KBL}^{ab}[\eta_i] d^{D-2}x. \label{KBLcharges}
\end{align}
They use the Kerr--Schild decomposition for the full and background spacetime and evaluate at infinity. 

The KBL superpotential has a divergence which is related to the stress--energy tensor \cite{KBL}: 
\begin{align}
    \pa_b (\sqrt{-g} \bs J_{KBL}^{ab}[\chi]) &= \sqrt{-g} \left( \tht^a_b \chi^b + \sigma^{a[bc]}\pa_{[b}\chi_{c]} + \z_{KBL}^a\right),
\end{align}
where $\z_{KBL}^a$ is a quantity which vanishes when $\chi$ is a Killing vector of the background spacetime and $\tht^a_b$ is given by
\begin{align}
    \sqrt{-g} \tht^a_b &= \f{1}{8\pi} \sqrt{-g} G^a_b - \f{1}{8\pi} \overline{\sqrt{-g} G^a_b}\nn 
    &\qquad + \f{1}{16\pi} \sqrt{-g} l^{cd} \bar R_{cd} \de^a_b + \sqrt{-g}t^a_b.
\end{align}
$\sigma^{abc}$ and $t^a_b$ are given in Appendix~\ref{DeltaAppendix1}. (\cite{KBL} have $\sqrt{-g} T^a_b - \overline{\sqrt{-g} T^a_b}$ instead of $\f{1}{8\pi} \sqrt{-g} G^a_b - \f{1}{8\pi} \overline{\sqrt{-g} G^a_b}$ in their eq.~(2.34), because they take $G^a_b = 8 \pi T^a_b, \bar G^a_b = 8\pi \bar T^a_b$, up to choice of units.)

If the perturbation is of Kerr--Schild form and if $\chi^a = \bar \chi^a$, then many of the terms vanish or simplify. The result is that both the definition of the KBL superpotential \eqref{KBLdef} and its linearized form \eqref{KBL3.11a} reduce to 
\begin{align}
    \boxed{\bs J^{ab}_{KBL}[\chi] = - 2 (\bs i^{EH}_\chi)^{ab}, }\label{KBLiEH}
\end{align}
exactly. Thus $-2\sqrt{-g} \bs i^{EH}_\chi$ is exactly equal to this form of the KBL superpotential in the Kerr--Schild case, so that the linearized expression holds throughout the spacetime. It follows that the equations \eqref{KBLcharges} hold everywhere, not just at infinity, if the Kerr--Schild decomposition is used. I also verified this, for Kerr--AdS, through direct computation. 

To prove \eqref{KBLiEH}, use the expression for $\Delta^a_{bc}$ in the Kerr--Schild case \cite{Taub81}, 
\begin{align} 
    \Delta^a_{bc} = \f12 (\bar \na_b h^a_c + \bar \na_c h^a_b - \bar \na^a h_{bc} + k^d \pa_d H k^a h_{bc}). \label{Deltaabc}
\end{align}
This implies
\begin{align}
    \Delta^c_{bc} = 0, \qquad \bar g^{bc} \Delta^a_{bc} = (V^{EH})^a, \qquad h^{bc} \Delta^a_{bc} = 0, \label{Deltaproperties}
\end{align}
so that
\begin{align}
    K^a_{KBL} = -g^{bc} \Delta^a_{bc} = -(\bar g^{bc} - h^{bc}) \Delta^a_{bc} = - (V^{EH})^a. \label{KSKaKBL}
\end{align}
From \eqref{KSKaKBL} and $\sqrt{-g} = \sqrt{-\bar g}$, it follows that
\begin{align}
    \bs J_{KBL}^{ab}[\chi] &= \f{1}{8\pi} \left(\na^a \chi^b - \overline{\na^a \chi^b} - \chi^{[a}V_{EH}^{b]}\right),
\end{align}
reproducing $-2(\bs{i}^{EH}_\chi)^{ab}$ from \eqref{ichiEHdef1}. For the linearized \eqref{KBL3.11a}, the equality \eqref{KBLiEH} is recovered from \eqref{iEHchi2} using $\chi^a = \bar \chi^a$ and \eqref{lab}. 

In the Kerr--Schild situation, both $\sigma^{a[bc]}$ and $t^a_b$ can be shown to vanish (see Appendix~\ref{DeltaAppendix1}). This along with $\sqrt{-g} = \sqrt{-\bar g}$ and the condition $\bar R_{cd} l^{cd} = - \bar R_{cd} h^{cd} = 0$ (which applies to the AdS case) implies
\begin{align}
    \pa_b (\sqrt{-g} \bs J^{ab}_{KBL}[\chi]) &= \f{\sqrt{-g} }{8\pi} (G^a_b -\bar G^a_b) \chi^b,
\end{align}
reproducing \eqref{ixiGxi}. 

\subsection{Varying Kerr--Schild Correction} \label{varyingKS}

$\bs I^{EH}_\chi$ was derived by integrating through the path in configuration space given by $g^{(s)}_{ab} = \bar g_{ab} + s h_{ab}$ for $s \in [0,1]$. Now consider a more general situation. Let there be a variation $\hat \de$ that sends the metric $g_{ab}$ to $g_{ab} + \hat \de g_{ab}$, with the following properties:
\begin{enumerate}
    \item $g_{ab}$ and the varied metric $g_{ab} + \hat \de g_{ab}$ can each be written in Kerr--Schild form;
    \item The Kerr--Schild background $\bar g_{ab}$ is \emph{unvarying}: $\hat \de \bar g_{ab} = 0$;
    \item The varied Kerr--Schild vector $k'_a = k_a + \hat \de k_a$ remains tangent to a null and affinely parametrized geodesic with respect to $\bar g_{ab}$; and 
    \item The Killing vector $\chi^a$ has unvarying contravariant components, $\hat \de \chi^a = 0$.
\end{enumerate}
That is, $\hat \de$ is a variation under which the Kerr--Schild form is maintained and the background metric and the contravariant components of $\chi^a$ are unchanged. In what follows, terms quadratic in $\hat \de$ can be neglected. 

Under these conditions, 
\begin{align}
    \boxed{\hat \de \bs I^{EH}_\chi = \bs k^{EH}_\chi (\hat \de g_{ab},g_{ab}),} \label{deIEHchi}
\end{align}
an exact result.

To show \eqref{deIEHchi}, write
\begin{align}
    g_{ab} + \hat \de g_{ab} = \bar g_{ab} + (h_{ab} + \hat \de h_{ab}),
\end{align}
so that $\hat \de g_{ab} = \hat \de h_{ab}$. Since both the unvaried and varied metrics are of Kerr--Schild form with the same background spacetime,
\begin{align}
    h_{ab} + \hat \de h_{ab} = H' k'_a k'_b
\end{align}
for some scalar $H'$. 

From \eqref{Thetaandv},
\begin{align}
    v^{EH}_a(\hat \de g_{de},g_{de}) &= \na^b \hat \de h_{ab} - g^{bc} \na_a \hat \de h_{bc}. \label{vEHdegde}
\end{align}
As I show in Appendix~\ref{AppendixVaryingKerrSchild}, it follows that
\begin{align}
    (v^{EH})^a (\hat \de g_{de},g_{de}) &= \hat \de (V^{EH})^a. \label{vEHVEH}
\end{align}
The reasoning is essentially that the Kerr--Schild form allows for $\hat \de h_{ab}$ to be raised using $g^{ab}$ and for $\na_b \hat \de h^{ab} = \hat \de \na_b h^{ab}$. 

Using $\bs \Th^{EH}(\hat \de g_{de},g_{de}) = \f{1}{16\pi} v^{EH}(\hat \de g_{de},g_{de}) \cdot \bs \ep$ and $\bs \tht^{EH} = \f{1}{16\pi} V^{EH} \cdot \overline{\bs \ep}$, along with $\bs \ep = \overline{\bs \ep}$, it follows that $\bs \Th^{EH}(\hat \de g_{ab}, g_{ab})$ for this variation can be written as an exact variation of $\bs \tht^{EH}$,
\begin{align}
    {\bs \Th^{EH}(\hat \de g_{ab},g_{ab}) = \hat \de \bs \tht^{EH}.}
\end{align}
This is the key result that implies \eqref{deIEHchi}. 

Applying $\hat \de$ to \eqref{IEHchi} gives
\begin{align}
    \hat \de \bs I^{EH}_\chi &= - \hat \de \bs K^K_\chi + \hat \de \overline{\bs K^K_\chi} - \hat \de (\chi \cdot \bs \tht^{EH}).
\end{align}
$\hat \de \overline{\bs K^K_\chi} = 0$ since $\overline{\bs K^K_\chi}$ is based entirely on the background spacetime. $\hat \de \chi^a = 0$ by assumption. Consequently,
\begin{align}
    \hat \de \bs I^{EH}_\chi &= - \hat \de \bs K^K_\chi - \chi \cdot \hat \de \bs \tht^{EH} \nn 
    &= - \hat \de \bs K^K_\chi - \chi \cdot \bs \Th^{EH}(\hat \de g_{ab},g_{ab}), \label{deltaIchiEH}
\end{align}
proving \eqref{deIEHchi}. Note that the equations of motion were not used in deriving \eqref{deIEHchi}, so that it holds off-shell as well. 

On-shell,
\begin{align}
    \hat \de H_\chi &= \oint_S \bs k^{EH}_\chi(\hat \de g_{ab},g_{ab}) \nn 
    &= \oint_S \hat \de \bs I_\chi^{EH} \nn 
    &= \hat \de H^{\bs I}_\chi, \label{hatdeHchihatdeHchiI}
\end{align}
so that under a variation satisfying the rules given at the start of this subsection, $H_\chi$ is integrable, and is given by $H_\chi^{\bs I}$, up to an integration constant that can be set to zero.

\subsection{The Case \texorpdfstring{$\hat \de \chi^a \neq 0$}{δ̂χ ≠ 0}} \label{wherechivaries}

The previous subsection held $\hat \de \chi^a=0$. In this subsection, I still require $\hat \de \bar g_{ab} = 0$, but allow $\hat \de \chi^a \neq 0$. For this type of variation, $H_\chi$ may be non-integrable. This is the case for $H_\bt$ in Kerr--AdS. 

Let $\chi^a$ be equal to $(\chi^{(0)})^a$ in the spacetime with metric $g_{ab}$ and be equal to $(\chi^{(0)})^a + \hat \de \chi^a$ in the spacetime with metric $g_{ab} + \hat \de g_{ab}$. (I fix $\hat \de (\chi^{(0)})^a = 0$.) Denoting by ${}|_g$ a quantity evaluated in the spacetime with metric $g$, $\hat \de \bs I^{EH}_\chi$ can be evaluated as
\begin{align}
     \hat \de \bs I^{EH}_\chi &= \left. \bs I_{\chi}^{EH}\right|_{g+\hat \de g} - \left. \bs I_{\chi}^{EH}\right|_{g}\nn 
     &= \left. \bs I^{EH}_{\chi^{(0)}+\hat \de \chi}\right|_{g+\hat \de g} - \left.\bs I^{EH}_{\chi^{(0)}}\right|_{g} \nn 
    &= \left. \bs I_{\chi^{(0)}}^{EH}\right|_{g+\hat \de g} + \left. \bs I_{\hat \de \chi}^{EH}\right|_{g} - \left. \bs I_{\chi^{(0)}}^{EH}\right|_{g}  \nn 
    &= \hat \de \bs I^{EH}_{\chi^{(0)}} + \bs I^{EH}_{\hat \de \chi},
\end{align}
dropping terms quadratic in the variation. Since $\hat \de (\chi^{(0)})^a = 0$, \eqref{deIEHchi} implies $\hat \de \bs I^{EH}_{\chi^{(0)}} = \bs k^{EH}_{\chi^{(0)}}(\hat \de g_{ab},g_{ab})$. This can be further simplified by using \eqref{kEHchikEHchi0}, so that
\begin{align}
    \hat \de \bs I^{EH}_\chi &= \bs k^{EH}_\chi (\hat \de g_{ab},g_{ab}) + \bs I^{EH}_{\hat \de \chi}. \label{hatdeIchi}
\end{align}
On-shell for a vacuum black hole spacetime, this can be integrated over a closed $(D-2)$-surface $S$ enclosing the singularity, giving 
\begin{align}
    \hat \de H_\chi^{\bs I} = \hat \de H_\chi + H^{\bs I}_{\hat \de \chi}, \label{deltahatHIchi}
\end{align}
using \eqref{deIEHchi} and \eqref{HIchidef}. Rearranging this gives \eqref{integrabilitywithhats}. This implies that even if $H_\chi$ is integrable, then $H_\chi \neq H_\chi^{\bs I}$ unless $H^{\bs I}_{\hat \de \chi} = 0$. 

The following section considers a more general variation in which the variation of the background metric need not vanish, but can be expressed in terms of an infinitesimal diffeomorphism.

\section{Diffeomorphisms and Infinitesimal Coordinate Transformations} \label{diffeomorphismsversion1}

Consider the space of metrics $g_{ab}$ which correspond to possible Kerr--AdS solutions of a given dimension with a given value of $\La$. Each $g_{ab}$ can be decomposed in Kerr--Schild form \eqref{KSform} where $\bar g_{ab}$ represents pure AdS and $h_{ab}$ is the Kerr--Schild correction.

When comparing ``nearby solutions'' for which the change in $g_{ab}$ is infinitesimal ($\de g_{ab}$), it is useful to decompose $\de g_{ab}$ into two variations: one variation which results from the change in $h_{ab}$ while keeping the background metric fixed, and a term which results from the change to $g_{ab}$ purely as a result of an infinitesimal change in coordinates. As in the previous section, let a variation which leaves the background metric fixed be given by $\hat \de$, so that
\begin{align}
    \hat \de \bar g_{ab} = 0, \qquad \hat \de g_{ab} = \hat \de h_{ab}.
\end{align}
As in, e.g.,~\cite{Poisson}, we can write the change in the components of a tensor $T$ resulting from an infinitesimal coordinate transformation $x^a \to x^a - \de s \, w^a$, where $w^a$ is finite and $\de s$ represents some infinitesimal parameter difference, as $T \to T + \de s \lie_w T$. In particular, the metric changes as
\begin{align}
    g_{ab} \to g_{ab} + \de s \lie_w g_{ab}.
\end{align}
(A more complete description is included as Appendix~\ref{diffeomorphismappendix}.) Combining these two variations gives
\begin{align}
    \de g_{ab} = \hat \de g_{ab} + \de s \lie_w g_{ab}. \label{degabdehatgabdesliewgab}
\end{align}
Physically, the infinitesimal diffeomorphism term $\de s \lie_w g_{ab}$ is the result of a ``pure gauge'' transformation which leaves the spacetime itself unchanged; $\hat \de g_{ab}$ describes the change in the metric keeping $\bar g_{ab}$ fixed. 

This decomposition is particularly useful because, for Kerr--AdS (and vacuum more generally),
\begin{align}
    \oint_S \bs k^{EH}_\chi (\lie_w g_{ab}, g_{ab}) = 0, \label{vanishingofintskehchiliewg}
\end{align}
so that the ``pure gauge'' contribution to $\de H_\chi$ vanishes, as follows from \cite{BarnichCompere2} (as discussed in Section~\ref{kEHchisection} below). In Section~\ref{diffeomoprhismstoiyerwald}, I apply the infinitesimal diffeomorphism represented by $\de s\,\lie_w$ to the Iyer--Wald formalism, and in Section~\ref{combinationofkerrschilddiffeomorphism} I consider the effect of combining the $\hat \de$ and $\de s \,\lie_w$ variations.

\subsection{Application of Infinitesimal Diffeomorphisms to Iyer--Wald Formalism} \label{diffeomoprhismstoiyerwald}

\subsubsection{\texorpdfstring{$\bs k^{EH}_\chi(\lie_w g_{ab},g_{ab})$}{k(L\_w g, g)}} \label{kEHchisection}

In this subsection, I calculate $\bs k^{EH}_\chi(\de s \lie_w g_{ab},g_{ab})$, and show that in vacuum, it does not contribute to $\de H_\chi$. Write
\begin{align}
    \bs k^{EH}_\chi (\de s \lie_w g_{ab},g_{ab}) = \de s \bs k^{EH}_\chi (\lie_w g_{ab},g_{ab}).
\end{align}
In vacuum, we are working on-shell. Lemma 2 and Appendix E of \cite{BarnichCompere2} imply, on-shell and applied to Einstein gravity, 
\begin{align}
    \bs k^{EH}_\chi (\lie_w g_{ab},g_{ab}) = - \bs k^{EH}_w (\lie_\chi g_{ab},g_{ab}) + d ( \cdot ),
\end{align}
where the last term is the exterior derivative of a differential form. Since $\chi$ is Killing, $\lie_\chi g_{ab} = 0$, so that $\bs k^{EH}_\chi(\lie_w g_{ab},g_{ab})$ is exact. This implies that $\oint_S \bs k^{EH}_\chi(\lie_w g_{ab},g_{ab}) = 0$, since the integral of an exact form over a closed surface vanishes, giving \eqref{vanishingofintskehchiliewg}. 

This result is worth exploring in some detail. As shown in Appendix~\ref{kchiliewsimp}, $\bs k^{EH}_\chi (\lie_w g_{ab},g_{ab})$ can be written, off-shell for Killing $\chi$, as
\begin{align}
    \bs k^{EH}_\chi (\lie_w g_{ab},g_{ab}) &= \bs A - \frac{1}{96 \pi} d * (w^\flat \wedge d \chi^\flat + \chi^\flat \wedge d w^\flat), \label{kchiEHliewg3}
\end{align}
where
\begin{align}
    \bs A_{a_1 \ldots a_{D-2}} \equiv - \f{1}{4\pi} \bs \ep_{b c a_1 \ldots a_{D-2}} R^b_e \chi^{(e} w^{c)}. \label{Adefinition}
\end{align}
In vacuum, $R^e_b \propto \de^e_b$. This implies $\bs A = 0$ by symmetry--antisymmetry: $\bs A_{a_1 \ldots a_{D-2}} \propto \bs \ep_{b c a_1 \ldots a_{D-2}} \chi^{(b}w^{c)} = 0$. The remaining terms are a total exterior derivative, recovering \eqref{vanishingofintskehchiliewg}. 

\subsubsection{\texorpdfstring{$\lie_w \bs I^{EH}_\chi$}{L\_w I}}

As established in Section~\ref{Einsteintensor}, $H_\chi^{\bs I} = \oint_S \bs I_\chi^{EH}$ is independent of choice of integration surface $S$ enclosing the singularity, and so is constant for a given vacuum black hole spacetime. Since $\de s \lie_w$ generates a pure gauge transformation, we consequently expect that, for $\de = \de s \lie_w$,
\begin{align}
    \de s \oint_S \lie_w \bs I^{EH}_\chi = 0,\label{deltaHchiliew}
\end{align}
which for a pure gauge variation gives $\de H_\chi^{\bs I} = 0$. This can be verified directly. By Cartan's formula,
\begin{align}
    \lie_w \bs I^{EH}_\chi &= w \cdot d \bs I^{EH}_\chi + d (w \cdot \bs I^{EH}_\chi).
\end{align}
In vacuum, $d \bs I^{EH}_\chi = 0$ from  \eqref{dIEHchi=0}, so that $\lie_w \bs I^{EH}_\chi$ is exact, and  \eqref{deltaHchiliew} follows, showing that ``pure gauge'' transformations have no effect on $H_\chi^{\bs I}$ for Killing $\chi$ in vacuum (including Kerr--AdS).

\subsection{Combination of Kerr--Schild and Diffeomorphism Variations} \label{combinationofkerrschilddiffeomorphism}

Now use the decomposition 
\begin{align}
    \de = \hat \de + \de s \lie_w\label{debreakdown}
\end{align}
in Kerr--AdS, where the effects of both $\hat \de g_{ab}$ and $\de s \lie_w g_{ab}$ are considered. 

Consider first the case where $\chi^a$ has unvarying components, both with respect to the variation that leaves the background metric unchanged and with respect to the diffeomorphism:
\begin{align}
    \de \chi^a = \hat \de \chi^a = \de s \lie_w \chi^a = 0.
\end{align}

In this case, we can show
\begin{align}
    {\de H_\chi = \de H_\chi^{\bs I},} \label{deHchiboxed}
\end{align}
so that $H_\chi$ is integrable and is given by $H_\chi^{\bs I}$. 

The argument is as follows. $\de H^{\bs I}_\chi$ can be expanded as
\begin{align}
    \de H_\chi^{\bs I} &= \oint_S \de \bs I^{EH}_\chi \nn 
    &= \oint_S \hat \de \bs I^{EH}_\chi + \oint_S \de s \lie_w \bs I^{EH}_\chi. \label{deHIchi1}
\end{align}
The second term vanishes by \eqref{deltaHchiliew}. The first term is given by \eqref{deIEHchi}, so that
\begin{align}
    \de H_\chi^{\bs I} &= \oint_S \bs k^{EH}_\chi(\hat \de g_{ab},g_{ab}).
\end{align}
Using $\hat \de g_{ab} = \de g_{ab} - \de s \lie_w g_{ab}$, 
\begin{align}
    \de H_\chi^{\bs I} &= \oint_S \bs k^{EH}_\chi (\de g_{ab},g_{ab}) - \de s \oint_S \bs k^{EH}_\chi (\lie_w g_{ab},g_{ab}) \nn 
    &= \oint_S \bs k^{EH}_\chi(\de g_{ab},g_{ab}), \label{kEHchisimplification}
\end{align}
using \eqref{vanishingofintskehchiliewg} on the last line. Integrating the right-hand side reproduces \eqref{deHchiboxed}.

Now generalize by allowing $\de \chi^a, \hat \de \chi^a$ and $\de s \lie_w \chi^a$ to be either zero or nonzero, satisfying
\begin{align}
    \de \chi^a = \hat \de \chi^a + \de s \lie_w \chi^a. \label{dechiexpansion}
\end{align}
The argument proceeds analogously to the $\de \chi^a = \hat \de \chi^a = \de s \lie_w \chi^a = 0$ case. Begin again by expanding $\de H_\chi^{\bs I}$, recovering \eqref{deHIchi1}. Once again, $\oint_S \de s \lie_w \bs I^{EH}_\chi = 0$. Since $\hat \de \chi^a \neq 0$ in general, $\oint_S \hat \de \bs I^{EH}_\chi$ is given by \eqref{hatdeIchi}, so that
\begin{align}
    \de H^{\bs I}_\chi &= \oint_S \bs k^{EH}_\chi(\hat \de g_{ab},g_{ab}) + H^{\bs I}_{\hat \de \chi} \nn 
    &=  \de H_\chi + H^{\bs I}_{\hat \de \chi},
\end{align}
using the same simplifications for $\oint_S \bs k^{EH}_\chi(\hat \de g_{ab},g_{ab})$ as in \eqref{kEHchisimplification}. This recovers \eqref{integrabilitycondition}, the main integrability condition in this paper. 

Equation \eqref{integrabilitycondition} implies that $\de H_\chi$ is the total variation of some quantity if and only if $H^{\bs I}_{\hat \de \chi}$ is itself equal to some total variation. That is, integrability of $H_\chi$ is controlled entirely by $H^{\bs I}_{\hat \de \chi}$. If $H^{\bs I}_{\hat \de \chi} = \de K$ for some $K$, then $\de H_\chi = \de(H_\chi^{\bs I} - K)$ so that, up to some ``integration constant,'' $H_\chi = H_\chi^{\bs I} - K$; conversely, if $H_\chi$ is integrable, then $H^{\bs I}_{\hat \de \chi} = \de H^{\bs I}_\chi - \de H_\chi = \de (H^{\bs I}_\chi - H_\chi)$ and so is the total variation of $H^{\bs I}_\chi - H_\chi$. 

For these Kerr--Schild spacetimes, the condition that $H_\chi$ is integrable if and only if $H^{\bs I}_{\hat \de \chi}$ is a total variation is equivalent to \eqref{de1de2Hcondition} (and thus \eqref{integrabilityincludingvariations}); the Kerr--Schild form allows the term which ``decides integrability'' to be written out explicitly. In particular, the condition is closely related to the integrability requirement appearing in Appendix B of HSJ \cite{HajianSheikh-Jabbari}. There, HSJ observe that \eqref{integrabilityincludingvariations} implies that (adjusting notation), if $\chi$ is a Killing vector which is a linear combination of \emph{parameter-independent} (i.e.,~constant contravariant-component) Killing vectors for which the associated charges are integrable, then $H_\chi$ is integrable if and only if 
\begin{align}
    \de_2 H_{\de_1 \chi} - \de_1 H_{\de_2 \chi} = 0. \label{HSJB2}
\end{align}
Now consider coordinates where $\hat \de \chi^a = \de \chi^a$ for all Killing vectors; coordinates for which the background metric is fixed are an obvious case, but there could be others. (See Section~\ref{variationsforkerradsinspecificcoordinatesystems} for how this applies to Kerr--AdS.) In this case, Killing vectors with unvarying components automatically have integrable associated charges, and general Killing vectors are linear combinations of these. Thus \eqref{HSJB2} applies. Using \eqref{integrabilitycondition} and $\de = \hat \de$,
\begin{align}
    \de_2 H_{\de_1 \chi} &= \de_2 H^{\bs I}_{\de_1 \chi} - H^{\bs I}_{\de_2 \de_1 \chi},
\end{align}
so that the expression in \eqref{HSJB2} can be written
\begin{align}
    &\de_2 H_{\de_1 \chi} - \de_1 H_{\de_2 \chi} \nn
    &= \left( \de_2 H^{\bs I}_{\de_1 \chi} - H^{\bs I}_{\de_2 \de_1 \chi}\right) - \left(\de_1 H^{\bs I}_{\de_2 \chi} - H^{\bs I}_{\de_1 \de_2 \chi}\right) \nn 
    &= \de_2 H^{\bs I}_{\de_1 \chi} - \de_1 H^{\bs I}_{\de_2 \chi},
\end{align}
from $\de_1 \de_2 \chi^a = \de_2 \de_1 \chi^a$. This expression vanishes exactly when (at least locally in the solution space) $H^{\bs I}_{\de \chi} = H^{\bs I}_{\hat \de \chi}$ can be written as a total variation, which is my criterion for integrability when $\de_1 \chi^a = \hat \de_1 \chi^a$.  Thus the criterion that $H^{\bs I}_{\hat \de \chi}$ is a total variation is a direct consequence of \eqref{HSJB2}, as applied to coordinate systems for which $\de = \hat \de$, along with the Kerr--Schild condition and the fact that charges associated with Killing vectors with $\hat \de \chi^a = 0$ are integrable.

When can $H^{\bs I}_{\hat \de \chi}$ be written as a total variation? The first, and simplest, case is where $\hat \de \chi^a = 0$; then $H^{\bs I}_{\hat \de \chi} = 0$ trivially and $H_\chi = H^{\bs I}_\chi$. The second case is where $\hat \de \chi^a \neq 0$, but $H^{\bs I}_{\hat \de \chi} = 0$, again giving $H_\chi = H_\chi^{\bs I}$. The third case is where neither $\hat \de \chi^a$ nor $H^{\bs I}_{\hat \de \chi}$ vanishes, but $H^{\bs I}_{\hat \de \chi} = \de K$ for some quantity $K$, in which case $H_\chi = H_\chi^{\bs I} - K$. For Kerr--AdS, $\xi$ and $\eta_i$ are covered by the first case, since, as I show in Section~\ref{variationsforkerradsinspecificcoordinatesystems}, $\hat \de \xi^a = \hat \de \eta_i^a = 0$. The latter two cases are considered in Section~\ref{otherintegrable}. The conditions \eqref{HIdebtnotvariation} and \eqref{Hbetanotintegrable} for $\bt$ are discussed in Section~\ref{variationsforkerradsinspecificcoordinatesystems}.

Finally, it is worth writing $\bs k^{EH}_\chi(\de g_{ab},g_{ab})$ explicitly. It is given by
\begin{align}
    &\bs k^{EH}_\chi (\de g_{ab},g_{ab}) \nn
    &= \bs k^{EH}_\chi (\hat \de g_{ab},g_{ab}) + \de s \bs k^{EH}_\chi(\lie_w g_{ab},g_{ab}) \nn 
    &= \hat \de \bs I^{EH}_\chi - \bs I^{EH}_{\hat \de \chi} + \de s \bs k^{EH}_\chi (\lie_w g_{ab},g_{ab}) \nn 
    &= \de \bs I_\chi^{EH} - \de s \lie_w \bs I_\chi^{EH} - \bs I_{\de \chi}^{EH} + \de s \bs I_{\lie_w \chi}^{EH} \nn 
    &\qquad + \de s \bs k^{EH}_\chi(\lie_w g_{ab},g_{ab}),\label{kEHchiexpansion}
\end{align}
where $\bs k^{EH}_\chi(\lie_w g_{ab},g_{ab})$ is given by \eqref{kchiEHliewg3}. When integrating over a closed surface $S$ (enclosing the singularity for a black hole spacetime), this gives \eqref{integrabilitycondition}, noting that $\oint_S \bs k^{EH}_\chi(\lie_w g_{ab},g_{ab}) = \oint_S \lie_w \bs I^{EH}_\chi = 0$.

\section{Charges \texorpdfstring{$H_\chi^{\bs I}$}{H\^{}I\_χ} in Kerr--AdS} \label{chargesinKerrAdS}

Before turning to variations in Kerr--AdS, it is important to verify that the charges $H_\chi^{\bs I}$ reproduce the standard Kerr--AdS quantities. I calculate $H_\chi^{\bs I} = \oint_S \bs I^{EH}_\chi$ using the Kerr--Schild coordinates of Section~\ref{geometryandconventions}, choosing $S$ to be a surface of constant $t, r$ for arbitrary $r$. The computation appears in \cite{arxivthesis}, Section 6.5, along with the calculation of $\oint_S \bs I^{EH}_\chi$ for an off-shell form of Kerr--AdS found by sending $m \to \mu(r)$. For Kerr--AdS, the $H_\chi^{\bs I}$ values are independent of $r$ and reproduce the charges \eqref{explicitcharges} from GPP, so that
\begin{align}
    H^{\bs I}_\xi = \mc E, \qquad H^{\bs I}_\bt = \mc F, \qquad H^{\bs I}_{\eta_i} = -\mc J_i,
\end{align}
with $H^{\bs I}_\eta = -\mc J$ for $D =4$. That $H_\chi^{\bs I}$ reproduces the charges from GPP is not surprising, since, as discussed in Section~\ref{KBLconnection}, $\bs I^{EH}_\chi$ matches one form of the KBL superpotential exactly, and the KBL superpotential at large radius was shown to reproduce $\mc E$ and $\mc J_i$ in \cite{DeruelleKatz05}. Additionally, the definition of $H^{\bs I}_\chi$ is based on the method of BC, who reproduce $\mc E$ and $\mc J_i$ in \cite{BarnichCompere}. For $H_{\eta_i}^{\bs I}$, as shown in Appendix~\ref{etaivanishing}, both the background Komar integral and the $-\oint_S \eta_i \cdot \bs \tht^{EH}$ term vanish, so that $H_{\eta_i}^{\bs I}$ is just given by the Komar integral for the full spacetime. This means that it reproduces (up to a sign) the Komar angular momentum. 

While the focus of this paper is on Kerr--AdS, the same charge construction applies to Kerr--dS and Kerr/Myers--Perry black holes; the charges are given by taking the Kerr--AdS charges and sending $l \to i L$ (for de Sitter radius $L$) and $l \to \infty$ (for Kerr/Myers--Perry). For Kerr--dS, $H^{\bs I}_\xi$ and $H^{\bs I}_{\eta_i}$ reproduce (respectively) the $M$ and $-J_i$ of \cite{DolanKastor}, and for Myers--Perry, $H^{\bs I}_\xi$ and $H^{\bs I}_{\eta_i}$ reproduce (respectively) the $M$ and $-J^{y^i x^i}$ of \cite{MyersPerry}. 

\section{Variations in Kerr--AdS in Different Coordinate Systems} \label{variationsforkerradsinspecificcoordinatesystems}

In this section, I argue that the integrability of $\mc E = H_\xi$ and $\mc J_i = - H_{\eta_i}$ is a consequence of the fact that, relative to coordinates in which the AdS background is fixed, $\xi^a$ and $\eta_i^a$ do not vary, that is, $\xi^a$ and $\eta_i^a$ point in fixed directions with respect to the AdS background. By contrast, as I show in Section~\ref{variationssummary}, there are no coordinates for which both $\bar g_{ab}$ and $\bt^a$ have fixed components, under a variation in the $a_i$ parameters, so that $\bt$ points in different directions relative to the AdS background for different values of $a_i$. 

Additionally, I show in this section that $H_{\hat \de \bt}^{\bs I}$ is given by \eqref{HIdebtnotvariation}. The argument that this form of $H^{\bs I}_{\hat \de \bt}$ is not a total variation is as follows. If this were the total variation of some quantity $K$, for arbitrary variations in $m, a_i$, then this would imply
\begin{align}
    H^{\bs I}_{\hat \de \bt} &= \de K \nn 
    &=\f{\pa K}{\pa m} \de m + \sum_i \f{\pa K}{\pa a_i} \de a_i,
\end{align}
where the partial derivatives are taken with the other parameters unvarying, so that, using \eqref{HIdebtnotvariation}, $\pa K/\pa m = 0, \pa K/\pa a_i = - \mc J_i/l^2$. By equality of second partial derivatives, it follows that $\f{\pa}{\pa a_i} \f{\pa K}{\pa m} = \f{\pa}{\pa m} \f{\pa K}{\pa a_i}$ for each $a_i$, or $0 = -\f{1}{l^2} \f{\pa \mc J_i}{\pa m}$. Since $\mc J_i$ is linear in $m$ (and nonvanishing) from \eqref{explicitcharges}, the last equality does not hold, so that there is no $K$ for which $H^{\bs I}_{\hat \de \bt} = \de K$ for arbitrary variations in $m, a_i$. Thus equation \eqref{HIdebtnotvariation}, together with \eqref{integrabilitycondition}, implies the statement \eqref{Hbetanotintegrable}, that $H_\bt$ is not integrable. 

As I discuss in Section~\ref{variationssummary}, these statements about $\xi$ and $\bt$ are related to, but not identical to, the statements that $\xi$ and $\bt$ are associated with asymptotically nonrotating and rotating frames respectively. 

To make the integrability conditions explicit, in Sections~\ref{sphericalpolar} through \ref{BLCoordinates}, I vary the metric in specific coordinate systems, finding $\de g_{ab} = \frac{\pa g^{(s)}_{ab}}{\pa s} \de s$, evaluated at $s = 0$. This is equivalent to HSJ's parametric variation procedure in \cite{HajianSheikh-Jabbari}, where $\de m, \de a$ are expressed as $\frac{d m^{(s)}}{ds} \de s$ and $\frac{d a^{(s)}}{ds} \de s$, respectively. The contribution to $\de$ from the change in coordinates, relative to coordinates where the background is fixed, can be written as $\de s \lie_w$, where $w^a$ is a vector which encodes the information about the change of coordinates, as I describe in more detail in the following subsections. As a consequence,
\begin{align}
    \de \bar g_{ab} = \de s \lie_w \bar g_{ab}. \label{debargab}
\end{align}
The variation $\hat \de$ defined by
\begin{align}
    \hat \de \equiv \de - \de s \lie_w, \label{hatdedefinition}
\end{align}
is interpreted as the part of the variation which leaves the background metric fixed: $\hat \de \bar g_{ab} = 0$. The form $\bs k^{EH}_\chi(\de g_{ab},g_{ab})$ is given by \eqref{kEHchiexpansion} in each coordinate system. 

Table~\ref{coordtable} summarizes the four coordinate systems I consider here. (The focus in the table is on four dimensions; at the end of each subsection I generalize to higher dimensions.) These coordinate systems represent a ladder, gradually introducing complications. In the spherical--polar coordinates, the background metric is fixed and $w = 0$. In the asymptotically nonrotating Kerr--Schild and Alternative Boyer--Lindquist coordinates, the background metric varies according to $\de \bar g_{ab} = \de s \lie_w \bar g_{ab}$, but the vector $\xi^a$ remains fixed with $\de \xi^a = 0$. In the Boyer--Lindquist coordinates, which are asymptotically rotating, $w^\vp$ picks up an explicit $\tau$-dependence, so that $\de \xi^a = \de s \lie_w \xi^a \neq 0$. The key feature is that $\hat \de \xi^a$ vanishes in each coordinate system, even in the Boyer--Lindquist coordinates in which $\de \xi^a \neq 0$, so that $H_\xi$ is integrable. By contrast, $\hat \de \bt^a$ is nonzero in each coordinate system, and $\bt$ satisfies \eqref{HIdebtnotvariation} and \eqref{Hbetanotintegrable}. The table does not list the variations of $\eta$; $\de \eta^a = \hat \de \eta^a = \de s \lie_w \eta^a = 0$ in each coordinate system, so that $H_\eta$ is integrable.

\begin{table*}
\caption{Summary of coordinate systems: spherical--polar, Kerr--Schild (KS), Alternative Boyer--Lindquist (ABL), and Boyer--Lindquist (BL). The first, second, third and fourth coordinates are, respectively, the time, radial, latitude, and azimuthal coordinates for each system. In every coordinate system, $\hat \de \xi^a = 0$, so that $H_\xi$ is integrable, whereas $\hat \de \bt^a$ has a nonzero azimuthal component. Since $H^{\bs I}_{\hat \de \bt}$ is not a total variation, $H_\bt$ is not integrable.}
\label{coordtable}
\begin{ruledtabular}
\begin{tabular}{lcccc}
Feature & Spherical--polar & Kerr--Schild & ABL & Boyer--Lindquist \\
\hline
Coordinates & $(t,y,\Th,\phi)$ & $(t,r,\tht,\phi)$ & $(\tau,r,\tht,\hat \vp)$ & $(\tau, r, \tht, \vp)$ \\
$\xi$ & $\pa_t$ & $\pa_t$ & $\pa_\tau$ & $\pa_\tau - \frac{a}{l^2} \pa_\varphi$ \\ 
$\eta$ & $\pa_\phi$ & $\pa_\phi$ & $\pa_{\hat \vp}$ & $\pa_\vp$ \\ 
$\bt$ & $\pa_t + \frac{a}{l^2} \pa_\phi$ & $\pa_t + \frac{a}{l^2} \pa_\phi$ & $\pa_\tau + \frac{a}{l^2} \pa_{\hat \vp}$ & $\pa_\tau$ \\ 
Radial and latitude $w^a$ & $0$ & Nonzero & Nonzero & Nonzero \\ 
Time $w^a$ & $0$ & $0$ & Nonzero & Nonzero \\
Azimuthal $w^a$ & $0$ & $0$ & Nonzero, $\tau$-independent & Nonzero, $\tau$-dependent \\ 
$\de \xi^a$ & $0$ & $0$ & $0$ & $- \frac{\de a}{l^2} \de^a_{\vp}$ \\
$\de \bt^a$ & $\frac{\de a}{l^2} \de^a_\phi$ & $\frac{\de a}{l^2} \de^a_\phi$ & $\frac{\de a}{l^2} \de^a_{\hat \vp}$ & $0$ \\ 
$\de s \lie_w \xi^a = \de s \lie_w \bt^a$ & $0$ & $0$ & $0$ & $-\frac{\de a}{l^2} \de^a_\vp$ \\ 
$\hat \de \xi^a = \de \xi^a - \de s \lie_w \xi^a$ & $0$ & $0$ & $0$ & $0$ \\ 
$\hat \de \bt^a = \de \bt^a - \de s \lie_w \bt^a$ & $\frac{\de a}{l^2} \de^a_\phi$ & $\frac{\de a}{l^2} \de^a_\phi$ & $\frac{\de a}{l^2} \de^a_{\hat \vp}$ & $\frac{\de a}{l^2} \de^a_\vp$
\end{tabular}
\end{ruledtabular}
\end{table*}

For the Kerr--Schild, Alternative Boyer--Lindquist, and Boyer--Lindquist coordinates, \eqref{kEHchiexpansion} (with $\chi = \xi$) and $\de \bar g_{ab} = \de s \lie_w \bar g_{ab}$ were verified directly in four dimensions using \emph{GRTensorIII} \cite{GrTensor}, as a check.  

\subsection{Spherical--Polar Kerr--Schild Coordinates} \label{sphericalpolar}

For a form of Kerr--AdS where the background metric does not change in a variation, consider spherical--polar coordinates. One possible version for four dimensions is
\begin{align}
    ds^2 &= d\bar s^2 + H (k_a dx^a)^2 \nn 
    d \bar s^2 &= -\left(1 + \f{y^2}{l^2}\right) dt^2 + \f{dy^2}{1+y^2/l^2} \nn 
    &\qquad + y^2 \left( d \Th^2 + \sin^2 \Th d \phi^2\right).
\end{align}
We can write $H$ and $k^a$, making use of the spheroidal coordinates $(r,\tht)$, as
\begin{align}
    H &= \f{2mr}{r^2+a^2 \cos^2 \tht} \label{H4D} \\ 
    k^a\pa_a &= -\f{1}{1+r^2l^{-2}} \pa_t + \left.\f{\pa y}{\pa r}\right|_{\tht} \pa_y + \left.\f{\pa \Th}{\pa r}\right|_\tht \pa_\Th - \f{a}{r^2+a^2} \pa_\phi,
\end{align}
where $r$ and $\tht$ are related to $y,\Th$ by
\begin{align}
    y \cos \Th &= r \cos \tht \nn 
    1 &= y^2 \left( \frac{ \sin^2 \Th\Xi}{r^2+a^2} + \frac{\cos^2\Th}{r^2}\right),\label{sphericalspheroidal}
\end{align}
where $\Xi = 1 - a^2/l^2$. 

To generalize to higher dimensions, take the background metric as \eqref{dbarsspherical}. $H$ is given by \eqref{Udefinition}, with coordinate transformations given by \eqref{spheroidaltransformation}. $k^a$ takes the form
\begin{align}
    k^a &= (k')^b \f{\pa x^a}{\pa (x')^b},
\end{align}
where $x^a$ are the spherical--polar coordinates, $(x')^a$ are the spheroidal Kerr--Schild coordinates from Section~\ref{geometryandconventions} and $(k')^a$ are given by \eqref{kmu}. The Killing vectors are
\begin{align}
    \xi = \pa_t, \qquad \eta_i = \pa_{\phi_i}, \qquad \bt = \pa_t + \sum_i a_i l^{-2} \pa_{\phi_i}. \label{xietc}
\end{align}
I consider higher dimensions going forward, with $D = 4$ as an important special case.

In these coordinates, $\de = \hat \de$, so that \eqref{integrabilitycondition} implies
\begin{align}
    \de H_\chi = \de H_\chi^{\bs I} - H^{\bs I}_{\de \chi}. \label{deHchi=deHchiI-HdechiI}
\end{align}
If $\de \chi^a = 0$, then $H_\chi$ is integrable and is given by $H_\chi^{\bs I}$. Conversely, if $H^{\bs I}_{\de \chi}$ is not a total variation, then $H_\chi$ is not integrable.

The variations in the Killing vectors are given by
\begin{align}
    \de \xi^a = \de \eta_i^a = 0, \qquad \de \bt^a = \sum_i \de a_i l^{-2} \de^a_{\phi_i}, \label{deltaxietc}
\end{align}
from which it follows that $H_\xi$ and $H_{\eta_i}$ are integrable, with $H_\xi = H_\xi^{\bs I} = \mc E$ and $H_{\eta_i} = H_{\eta_i}^{\bs I} = -\mc J_i$. By contrast,
\begin{align}
    H_{\de \bt}^{\bs I} &= \sum_i \de a_i l^{-2} H^{\bs I}_{\eta_i} \nn 
    &= -\sum_i \de a_i l^{-2} \mc J_i, \label{HdebtD}
\end{align}
recovering \eqref{HIdebtnotvariation} (with $\de = \hat \de$). Thus $H_\bt$ is not integrable: $\oint_S \bs k^{EH}_\bt(\de g_{ab},g_{ab}) = \de \mc F - H_{\de \bt}^{\bs I}$. These coordinates make clear that, with respect to the fixed AdS background, $\xi^a$ and $\eta_i^a$ do not change directions when the $a_i$ parameters change, but $\bt^a$ does.

\subsection{Kerr--Schild Coordinates} \label{KScoordinates}

Now consider the Kerr--Schild (KS) coordinates from Section~\ref{geometryandconventions}. Here, the background metric depends on $a_i$, so that if $\de a_i \neq 0$, $\de \bar g_{ab} \neq 0$. The vectors $\xi, \eta_i$ and $\bt$ still satisfy \eqref{xietc} and thus \eqref{deltaxietc}. I will show how to decompose a variation $\de$ into $\hat \de$ and $\de s \lie_w$ explicitly.

For definiteness, consider the four-dimensional form of (spheroidal) KS coordinates $(t,r,\tht,\phi)$ \cite{GibbonsLu}, which can be obtained from the metric in spherical--polar coordinates from the last section through the transformations \eqref{sphericalspheroidal}. The line element can be written
\begin{align}
    ds^2 &= g_{ab} dx^a dx^b = d\bar s^2 + h_{ab}dx^a dx^b,
\end{align}
where the background metric takes the form
\begin{align}
    d \bar s^2 &= \bar g_{ab} d x^a d x^b \nn 
    &=- \frac{(1+r^2l^{-2}) \Delta_\tht dt^2}{\Xi} + \frac{\rho^2 dr^2}{(1+r^2l^{-2}) (r^2+a^2)} \nn 
    &\qquad + \frac{\rho^2 d \tht^2}{\Delta_\tht} + \frac{(r^2+a^2) \sin^2 \tht d\phi^2}{\Xi}, \label{backgroundKS}
\end{align}
with
\begin{align}
    \rho^2 &= r^2 + a^2 \cos^2\tht, \qquad \Delta_\tht = 1 - \frac{a^2 \cos^2\tht}{l^2}.
\end{align}
The Kerr--Schild correction is $h_{ab} = H k_a k_b$ with $H$ given by \eqref{H4D} and $k^a$ given by
\begin{align}
    k^a \partial_a &= -\f{1}{1+r^2l^{-2}} \partial_t + \partial_r - \f{a}{r^2+a^2} \pa_\phi. \label{KS4D}
\end{align}

When $m$ and $a$ are allowed to vary, we can write $m = m^{(s)}, a = a^{(s)}$, where $s$ is a parameter in solution space. $\de g_{ab}$ is given by \eqref{deltagab} (as in \cite{HajianSheikh-Jabbari}) and similarly $\de \bar g_{ab} = \de s \left. \f{\pa \bar g_{ab}}{\pa s}\right|_{s=0}$. The background metric in these coordinates does not depend on $m$, but it does depend on $a$, so that
\begin{align}
    \de \bar g_{ab} &= \f{\pa \bar g_{ab}}{\pa a} \de a,
\end{align}
where $\de a = \de s \left. \f{d a^{(s)}}{ds}\right|_{s=0}.$ The dependence of $\bar g_{ab}$ on $a$, and thus the nonvanishing of $\de \bar g_{ab}$, results purely from the dependence of these \emph{coordinates} on $a$, relative to the spherical--polar coordinates wherein the background metric is $a$-independent. This implies that $\de \bar g_{ab}$ is given by \eqref{debargab}, where $w$ is a vector that encodes the dependence of the spheroidal KS coordinates on $a$. An expanded argument for the following appears in Appendix~\ref{KerrSchildLieDerivativeArgument}; in this subsection I show the most essential points.

To find $w^a$, proceed as follows. Let $\hat x^b = (t,y,\Th,\phi)$ be the spherical--polar coordinates, and let $(x^{(s)})^a = (t,r^{(s)},\tht^{(s)},\phi)$ be the spheroidal coordinates, written as functions of $\hat x^b$, depending on $a^{(s)}$. Define 
\begin{align}
    w^a \equiv -\left.\f{\pa}{\pa s} (x^{(s)})^a\right|_{s=0}, \label{wadefinition}
\end{align}
where the partial derivative keeps $\hat x^b$ fixed. Because $t, \phi$ are unchanged from their spherical--polar coordinate form, $w^t = w^\phi = 0$. The remaining components are
\begin{align}
    w^r &= \f{r a \sin^2 \tht (1+r^2/l^2)}{\Xi \rho^2} \left. \f{d a^{(s)}}{ds}\right|_{s=0} \nn 
    w^\tht &= \f{a \sin \tht \cos \tht (1 + r^2/l^2)}{\Xi \rho^2} \left.\f{d a^{(s)}}{ds}\right|_{s=0}.\label{wbforKS}
\end{align}
These follow by differentiating \eqref{sphericalspheroidal} implicitly with respect to $s$ at fixed $y,\Th$, and evaluating at $s = 0$. (I then suppress the ${}^{(0)}$ superscripts.)

The statement \eqref{wadefinition} implies that, for small $s$, 
\begin{align}
    (x^{(s)})^a = (x^{(0)})^a - s w^a, \label{xsx0w}
\end{align}
so that $\de s w^a$ represents the infinitesimal generator of a coordinate transformation from $(x^{(0)})^a$ to $(x^{(\de s)})^a$ coordinates. Since the background metric is $s$-independent in $\hat x^b$ coordinates, the components of $\bar g_{ab}^{(s)}$ transform only because of this change in coordinates, implying \eqref{debargab}. Note that since the components $w^a$ are independent of $t, \phi$, $\lie_w \chi = 0$ for $\chi = \xi, \bt, \eta$.

Defining $\hat \de$ by \eqref{hatdedefinition}, $\hat \de \bar g_{ab} = 0$ follows from \eqref{debargab}. The change to an arbitrary tensor resulting purely from the changing definition of the $r,\tht$ coordinates with respect to the spherical--polar coordinates is now given by $\de s \lie_w$ acting on that tensor, with $\hat \de$ giving any variation which is ``left over.'' The term $\bs k^{EH}_\chi(\de g_{ab},g_{ab})$ is given by \eqref{kEHchiexpansion}. For the Killing vectors, $\hat \de \chi^a = \de \chi^a$ since $\lie_w \chi^a = 0$, so that $H^{\bs I}_{\hat \de \chi}$ in these coordinates is equal to $H^{\bs I}_{\de \chi}$ in the spherical--polar case. This implies that the result from the spherical--polar section holds: $H_\xi$ and $H_\eta$ are integrable but $H_\bt$ is not.

The argument generalizes to the higher-dimensional Kerr--AdS in KS coordinates, as introduced in Section~\ref{geometryandconventions}. The coordinates satisfy \eqref{spheroidaltransformation}, leading to expressions for $w^a$ as given by \eqref{wadefinition}; these have $w^t = w^{\phi_i} = 0$, with $w^r, w^{\mu_i}$ given in Appendix~\ref{higherDw}. Since $\de s \lie_w \chi^a = 0$ for the Killing vectors considered, $\hat \de \chi^a = \de \chi^a$. The Killing vectors generalize the $D = 4$ case, with
\begin{align}
    \hat \de \xi^a &= \de \xi^a = 0, \qquad \hat \de \eta_i^a = \de \eta_i^a = 0 \nn 
    \hat \de \bt^a &= \de \bt^a = \sum_i \f{\de a_i}{l^2} \eta_i^a \neq 0,
\end{align}
recovering $H_\xi = H^{\bs I}_\xi = \mc E$ and $H_{\eta_i} = H^{\bs I}_{\eta_i} = - \mc J_i$, as well as \eqref{HIdebtnotvariation} and \eqref{Hbetanotintegrable} for $\bt$.

\subsection{Alternative Boyer--Lindquist Coordinates} \label{ABLCoordinates}

From the KS coordinates $(t,r,\tht,\phi)$, define coordinates $(\tau,r,\tht, \hat \vp)$. The coordinates $\tau$ and $\hat \vp$ are given by
\begin{align}
    \tau = t - \int A dr, \qquad \hat \vp = \phi - \int B dr,
\end{align}
with
\begin{align}
    A &= \frac{2mr}{(1+r^2/l^2)\Delta}, \qquad B = \frac{2 m a r}{(r^2+a^2)\Delta},
\end{align}
where $\Delta = (1+r^2/l^2)(r^2+a^2)-2mr$. These are the ``Alternative Boyer--Lindquist'' (ABL) coordinates in \cite{GibbonsLu, GibbonsLu2} (specified to $D = 4$). They are asymptotically nonrotating, and also have zero cross terms $g_{\tau r}, g_{r \hat \vp}$. These are the coordinates used by Hajian and Sheikh-Jabbari \cite{HajianSheikh-Jabbari}, up to relabeling of coordinates and a typographical error in their $g_{\varphi \varphi}$. The metric in these coordinates takes the form
\begin{align}
    ds^2 &= - \f{\Delta}{\Xi^2 \rho^2} \left[ \Delta_\tht d \tau - a \sin^2\tht d \hat \varphi\right]^2 + \f{\rho^2 dr^2}{\Delta} + \f{\rho^2 d\tht^2}{\Delta_\tht} \nn 
    &\qquad + \f{\Delta_\tht \sin^2 \tht}{\Xi^2 \rho^2} \left[ a\left(1 + \frac{r^2}{l^2}\right) d\tau - (r^2+a^2) d \hat \varphi\right]^2. \label{ABL4D}
\end{align}
The background metric can be found by taking $\bar g_{ab} = g_{ab} - H k_a k_b$, where $H$ is given by \eqref{H4D} and 
\begin{align}
    k^a\pa_a &= -\frac{r^2+a^2}{\Delta} \pa_\tau + \pa_r - \frac{a(1+r^2/l^2)}{\Delta} \pa_{\hat \vp}.
\end{align}
The Killing vectors in these coordinates are $\xi = \pa_\tau, \eta = \pa_{\hat \vp}$ and $\bt = \pa_\tau + \frac{a}{l^2} \pa_{\hat \vp}$, so that, as with the spherical--polar and KS coordinates, $\xi^a$ and $\eta^a$ have constant components, but $\bt^a$ does not. 

The metric is not regular on the horizon $r = r_+$ in these coordinates. I consider only $r > r_+$ in what follows. (The same applies to higher-dimensional ABL, and the BL coordinates in arbitrary dimension.)\footnote{Note, however, that $\oint_S \bs k^{EH}_\chi(\de g_{ab},g_{ab})$ is independent of choice of $S$ enclosing the singularity, and is still regular when $S$ is taken to the horizon.} 

Once again, we can express the coordinates $(x^{(s)})^a = (\tau^{(s)},r^{(s)},\tht^{(s)},\hat \vp^{(s)})$ in terms of the $(t,y,\Th,\phi)$ coordinates, and then define $w^a$ by \eqref{wadefinition}. These differ from the KS case in that $(x^{(s)})^a$ depend on $m^{(s)}$ as well as $a^{(s)}$. Since $r, \tht$ are exactly the Kerr--Schild $r,\tht$ of the previous section, $w^r$ and $w^\tht$ are unchanged; $w^\tau$ and $w^{\hat \vp}$ can be expressed in terms of the $A, B$ functions as
\begin{align}
    w^\tau &= \left(\frac{d m^{(s)}}{ds} \frac{\pa}{\pa m} + \frac{d a^{(s)}}{ds} \frac{\pa}{\pa a} \right)\int A dr - A w^r \nn 
    w^{\hat \vp} &= \left(\frac{d m^{(s)}}{ds} \frac{\pa}{\pa m} + \frac{d a^{(s)}}{ds} \frac{\pa}{\pa a} \right)\int B dr - B w^r,
\end{align}
where both the $\pa/\pa m$ and $\pa/\pa a$ derivatives are taken at constant $r$, and where the expressions are evaluated at $s = 0$. 

With this $w^a$, $\de \bar g_{ab}$ is again given by \eqref{debargab}, and $\hat \de$ is defined by \eqref{hatdedefinition}. While $w^\tau, w^{\hat \vp}$ are nonzero, the $w^a$ are still independent of $\tau,\hat\vp$, so that $\lie_w \chi^a = 0$ for $\chi = \xi, \eta$ and $\bt$. As a consequence, $\hat \de \chi^a = \de \chi^a$, as in the KS case.

Equation \eqref{kEHchiexpansion} then gives a precise expression for HSJ's parametric variations \cite{HajianSheikh-Jabbari}, in terms of the $\bs I$ forms and $w$. For $\xi$ and $\eta$, we recover $\oint_S \bs k^{EH}_\chi(\de g_{ab},g_{ab}) = \de \oint_S \bs I^{EH}_\chi = \de H^{\bs I}_\chi$, explaining why these $H_\chi$ are integrable and given by $H^{\bs I}_\chi$. That $H_\bt$ is not integrable again follows from \eqref{HIdebtnotvariation}. These features carry over into the higher-dimensional ABL coordinates (which can be found from the KS coordinates according to transformations given in \cite{GibbonsLu,GibbonsLu2}). 

\subsection{Boyer--Lindquist Coordinates} \label{BLCoordinates}

As a final step, consider Boyer--Lindquist (BL) coordinates, as introduced in Section~\ref{geometryandconventions}. The four-dimensional version has coordinates $(\tau, r, \tht, \vp)$, derivable from the ABL coordinates by writing
\begin{align}
    \vp = \hat \vp - \f{a}{l^2} \tau.
\end{align}
This gives the metric \cite{GibbonsPerry}
\begin{align}
    ds^2 &= - \f{\Delta}{\rho^2} \left[ d \tau - \f{a}{\Xi} \sin^2 \tht d \varphi\right]^2 + \f{\rho^2 dr^2}{\Delta} + \f{\rho^2 d \tht^2}{\Delta_\tht} \nn 
    &\qquad + \f{\Delta_\tht \sin^2 \tht}{\rho^2} \left[ a d\tau - \f{r^2+a^2}\Xi d \varphi\right]^2, \label{BL4D}
\end{align}
along with $k^a$ given by
\begin{align}
    k^a\pa_a &= -\f{r^2+a^2}{\Delta} \pa_\tau + \pa_r - \f{a \Xi}{\Delta} \pa_{\vp}.
\end{align}
The background metric is given by $\bar g_{ab} = g_{ab} - H k_a k_b$ ($H$ is from \eqref{H4D}). 

These coordinates are asymptotically rotating, in that $g_{\tau \varphi}$ does not vanish even at infinity. Here, $\eta = \pa_\vp$, and so has unvarying $\eta^a$; $\xi = \pa_\tau - \frac{a}{l^2} \pa_\vp$ and $\bt = \pa_\tau$, so that now
\begin{align}
    \de \bt^a = 0, \qquad \de \xi^a = -\frac{\de a}{l^2} \de^a_\vp \neq 0, \label{debtdexi}
\end{align}
that is, it is now $\bt^a$ that is fixed and $\xi^a$ which varies.

The vector $w^a$ has $w^\tau, w^r$ and $w^\tht$ unchanged from the ABL case; $w^\vp$ can be written in terms of the expressions for $w^{\hat \vp}$ and $w^\tau$ from the ABL section as
\begin{align}
    w^{\vp} &= w^{\hat \vp} - \frac{a}{l^2} w^\tau + \frac{\tau}{l^2} \left. \frac{d a^{(s)}}{ds}\right|_{s=0}.
\end{align}
Thus, $w^\vp$ depends on $\tau$ explicitly. Consequently, while $\lie_w \eta = 0$ as before, we now have
\begin{align}
    \lie_w \xi^a = \lie_w \bt^a &= -\frac{1}{l^2} \left. \frac{d a^{(s)}}{ds}\right|_{s=0} \de^a_\vp.
\end{align}
Using $\hat \de$ as in \eqref{hatdedefinition},
\begin{align}
    \hat \de \xi^a &= \de \xi^a - \de s \lie_w \xi^a = 0 \nn 
    \hat \de \bt^a &= \de \bt^a - \de s \lie_w \bt^a = \frac{\de a}{l^2} \eta^a,
\end{align}
that is, the expressions for $\hat \de \xi^a, \hat \de \bt^a$ from previous sections. That $\de \xi^a = \de s \lie_w \xi^a$ is no coincidence, but follows from an analogous argument to the one for \eqref{debargab}: since $\xi^a$ is fixed in the spherical--polar coordinates, the variation $\de \xi^a$ in the BL coordinates results entirely from the fact that the BL coordinates depend on $s$, relative to the spherical--polar background. (The argument appears in more expanded form in Appendix~\ref{KerrSchildLieDerivativeArgument}.) $\de \bt^a \neq \de s \lie_w \bt^a$ because $\bt^a$ has varying components in the spherical--polar coordinates. 

Thus the fact that $\de \bt^a$ vanishes does not render $H_\bt$ integrable, since $H^{\bs I}_{\hat \de \bt}$ takes on the same form as in other coordinates, nor does the fact that $\de \xi^a$ does not vanish interfere with the integrability of $H_\xi$, since $\hat \de \xi^a = 0$. We thus recover $H_\xi = H^{\bs I}_\xi$ and a non-integrable $H_\bt$, along with $H_\eta = H^{\bs I}_\eta$. This demonstrates that in an arbitrary coordinate system, $\chi^a$ having unvarying components is neither sufficient nor necessary for integrability.

In higher dimensions, the coordinate transformations between the KS and BL coordinates are given by \eqref{ttau} and \eqref{tphii}; $w^r, w^{\mu_i}$ are the same as for the KS coordinates, and $w^\tau, w^{\vp_i}$ are then, setting $A = 2m/[(1+r^2/l^2)(V-2m)]$ and $B_i = 2 m a_i/[(r^2+a_i^2)(V-2m)]$, 
\begin{align}
    w^\tau &= \f{\pa}{\pa s} \int A dr - A w^r \nn 
    w^{\vp_i} &= \frac{\tau}{l^2} \frac{d a_i^{(s)}}{ds} -\frac{a_i}{l^2} w^\tau + \frac{\pa}{\pa s} \int B_i dr - B_i w^r, 
\end{align}
where $\pa_s \int A dr$ and $\pa_s \int B_i dr$ are both taken at constant $r$, and where each term is evaluated at $s = 0$. Each $w^{\vp_i}$ picks up a term proportional to $\tau$. In these coordinates, $\bt = \pa_\tau$ and $\xi = \pa_\tau - \sum_i \frac{a_i}{l^2} \pa_{\vp_i}$, so that
\begin{align}
    \de s \lie_w \xi^a  &= \de s \lie_w \bt^a = -\sum_i \frac{\de a_i}{l^2} \de^a_{\vp_i}.
\end{align}
As in the four-dimensional case, $\de \xi^a = \de s \lie_w \xi^a$, so that $\hat \de \xi^a = 0$, and $\de \bt^a = 0$, but $\hat \de \bt^a = \de \bt^a - \de s \lie_w \bt^a \neq 0$. These coordinates also have $\de \eta_i^a = \hat \de \eta_i^a = \de s \lie_w \eta_i^a = 0$. $H_\xi$ and $H_{\eta_i}$ are therefore integrable, whereas for $\bt$, \eqref{HIdebtnotvariation} and \eqref{Hbetanotintegrable} hold.

A similar argument appears in \cite{Papadimitriou, Awad}. These authors consider five-dimensional rotating AdS black holes (charged in \cite{Awad}), in asymptotically rotating Boyer--Lindquist coordinates $(t,r,\tht, \phi,\psi)$, with rotation parameters $a, b$. They show that under a variation in $a$ and $b$, the boundary metric remains fixed, up to a conformal transformation, when a compensating infinitesimal diffeomorphism is applied. This consists of transforming to new coordinates $\phi',\psi'$ written as (in the notation of \cite{Awad}) $\phi = \phi' - g^2 t \de a, \psi = \psi' - g^2 t \de b$, where $g = 1/l$. (The latitude angle is also transformed.) The $t$-proportional term acquired by the angular coordinates in \cite{Papadimitriou,Awad} is the analogue of the $\tau$-proportional term which appears in my $w^{\varphi_i}$: specifically, under a small variation $\de s$, $\vp_i^{(\de s)} = \vp_i^{(0)} - \de s w^{\vp_i} = \vp_i^{(0)} - \frac{\de a_i}{l^2} \tau$, at large $r$, where the only term in $w^{\vp_i}$ which does not vanish for $r \to \infty$ is $\frac{\tau}{l^2} \frac{d a_i^{(s)}}{ds}$.

\subsection{Summary and Interpretation} \label{variationssummary}

One key result is that since $\xi^a$ and $\eta_i^a$ are unvarying in coordinates where the background metric $\bar g_{ab}$ is unvarying, $H_\chi$ is integrable and equal to $H_\chi^{\bs I}$ for both $\xi^a$ and $\eta_i^a$. In other coordinate systems, I compensate for the fact that $\bar g_{ab}$ is varying by decomposing a variation into $\de = \hat \de + \de s \lie_w$, where $w$ encodes the way in which the coordinates are changing, with respect to a set of coordinates where the background metric does not change. In the case where $\de \xi^a \neq 0$, as in the BL coordinates, the combination $\hat \de \xi^a = \de \xi^a - \de s \lie_w \xi^a$ is still zero. By contrast, in the coordinates where the background metric is unvarying, $\de \bt^a \neq 0$, and in other coordinate systems, the combination $\hat \de \bt^a = \de \bt^a - \de s \lie_w \bt^a \neq 0$, even if, as in the BL coordinates, $\de \bt^a = 0$. Since $H^{\bs I}_{\hat \de \bt} = - \sum_i \de a_i l^{-2} \mc J_i$ is not a total variation, $H_\bt$ is not integrable. 

Conceptually, in this interpretation, the importance of taking an asymptotically nonrotating frame in order to find integrable charges is that \emph{in coordinates where the AdS background is unchanged, the vector $\xi^a$ points in the same direction regardless of the values of rotational parameters $a_i$, whereas the direction of $\bt^a$ changes with $a_i$}.

In fact, there are \emph{no} coordinates in which both the background metric $\bar g_{ab}$ and $\bt^a$ have unvarying components when $a_i$ vary. To show this, consider the quadratic invariant $C[\chi]$ defined by
\begin{align}
    C[\chi] \equiv \overline{\chi^a \chi_a - \f{l^2}{2} \na^a \chi^b \na_a \chi_b},
\end{align}
calculated with respect to the background metric. As shown in Appendix~\ref{invariantcalc}, this takes on the values
\begin{align}
    C[\xi] = -1, C[\eta_i] = -l^2, C[\bt] = -1 - \f{\sum_i a_i^2}{l^2}.
\end{align}
This is independent of $a_i$ for $\xi$ and $\eta_i$, but depends on $a_i$ explicitly for $\bt$. Since $\de (C[\bt]) \neq 0$ for arbitrary variations $\de a_i$, and since $C[\bt]$ is constructed from $\bar g_{ab}$ and $\bt^a$, at least one of $\de \bar g_{ab}$ or $\de \bt^a$ must be nonzero.\footnote{Note that $C[\chi]$ having zero variation does not imply that $\de \chi^a = 0$ in coordinates where $\de \bar g_{ab} = 0$---consider $\chi^a = \bt^a/\sqrt{-C[\bt]}$, for which $C[\chi] = -1$, as an example. Note also that $C[\chi]$ being a constant is not a necessary condition for integrability. \label{Cchinote}} Thus $\hat \de \bt^a \neq 0$ is guaranteed for variations with $\de a_i \neq 0$. 

It is also worth noting that (in four dimensions) $l \xi$ and $\eta$ are Henneaux and Teitelboim's \cite{HenneauxTeitelboim85} vectors $U_{51}$ and $U_{23}$ (which they show are part of the set obeying the $O(3,2)$ algebra in the Lie bracket), providing them with a natural interpretation in terms of AdS that $\bt$, as a linear combination of $\xi$ and $\eta$, lacks.

Having $\hat \de \chi^a = 0$ is a sufficient but not necessary condition for integrability. The condition that $\xi^a$ is associated with an asymptotically nonrotating frame is \eqref{asymptoticallynonrotatingframecondition}; since $\lim_{r\to\infty} h_{ab} \xi^a \eta_i^b = 0$, this follows from $\bar g_{ab} \xi^a \eta_i^b = 0$, which holds everywhere. The fact that $\hat \de \xi^a = \hat \de \eta_i^a = 0$ implies that $\bar g_{ab} \xi^a \eta_i^b$ has a zero $\hat \de$-variation; this is related to, but not strictly the same statement as, the fact that $\bar g_{ab} \xi^a \eta_i^b = 0$, i.e.,~the asymptotically nonrotating condition. Choosing another vector $\chi^a = F(m,a_i) \xi^a$ for some function $F$ of the spacetime parameters would lead to an asymptotically nonrotating frame with $\hat \de \chi^a \neq 0$ and, in general, $H_{\hat \de \chi}^{\bs I}$ which is not a total variation. 

Since $\lim_{r\to\infty} h_{ab} \bt^a \eta_i^b = 0$, \eqref{asymptoticallyrotatingframecondition} follows from $\lim_{r\to\infty} \bar g_{ab} \bt^a \eta_i^b \neq 0$. The condition that $\hat \de \bt^a \neq 0$ is related to its association with an asymptotically rotating frame, since the form of $\hat \de \bt^a$ implies that $\hat \de \lim_{r\to\infty} (\bar g_{ab} \bt^a \eta_i^b) \neq 0$. (Specifically, $\hat \de (\bar g_{ab} \bt^a \eta_i^b) = \bar g_{ab} \eta_i^b \hat \de \bt^a = \sum_j \bar g_{ab} \eta_i^b \f{\de a_j}{l^2} \eta_j^a = \frac{\de a_i}{l^2} \bar g_{\phi_i\phi_i} \neq 0$, and the $\bar g_{\phi_i\phi_i}$ are nonvanishing at infinity.) So the form of $\hat \de \bt^a$ dictates that $\bar g_{ab} \bt^a \eta_i^b$ cannot vanish at infinity for arbitrary nonzero $\de a_i$. 

This still does not mean that asymptotic rotation is itself the barrier to integrability of $H_\bt$. The ATT, for example, has an integrable charge and is associated with a rotating frame. Even $\hat \de \chi^a = 0$ is possible for a vector associated with an asymptotically rotating frame. Write $\chi = \chi^t \xi + \sum_i \chi^{\phi_i} \eta_i$, where $\chi^t, \chi^{\phi_i}$ are constant with no variation, and where $\chi^t \neq 0$. Then a frame for which $\chi^a$ represents the ``time'' Killing vector could be chosen, and this would be asymptotically rotating, provided at least one of the $\chi^{\phi_i}$ is nonvanishing. Since $\hat \de \chi^a = 0$, $H_\chi$ is still integrable. Thus the condition for integrability is \emph{related to} whether the associated frame is rotating or nonrotating, but they are not the same condition.

\section{Horizon Variation Law} \label{horizonvariationlaw}

The derivation from \cite{BCH,Compere} described in Section~\ref{firstlaw} for $\oint_H \bs k^{EH}_\z(\de g_{ab},g_{ab}) = \f{\ka \de A}{8\pi}$ depends on the horizon $H$ remaining at the same location (i.e.,~constant $r$) in the unvaried and varied spacetimes. In all the coordinate systems considered above, the horizon's position changes. Can \eqref{ointHkEHzeta} still be used in these cases? In Section~\ref{variationsforkerradsinspecificcoordinatesystems}, I used infinitesimal coordinate transformations to separate out the ``pure gauge'' variation from the variation that kept the background metric $\bar g_{ab}$ fixed. In this section I apply the same reasoning to the horizon variation law argument, by separating out the variation that leaves the horizon location fixed from an additional variation due to coordinate transformation. 

Here I consider the coordinate systems wherein the horizon is defined by $r = r_+$, that is, the KS, ABL and BL coordinates. (In the spherical--polar coordinates, the horizon is located by $y = f(\Th)$ for some function $f$, and I limit my scope to the spheroidal coordinates for this section.) For definiteness, consider $D$-dimensional KS coordinates $x^a = (t,r,\mu_i,\phi_i)$, though the argument applies to ABL or BL as well. The radius $r_+$ is the largest solution to $V = 2m$, and depends on $m, a_i$. Under a variation through solution space with $m = m^{(s)}$ and $a_i = a_i^{(s)}$, $r_+$ becomes $r_+^{(s)}$. Introduce an alternate set of coordinates $(\ti x^{(s)})^a = (t, \ti r^{(s)}, \mu_i, \phi_i)$, for which
\begin{align}
    \ti r^{(s)} \equiv \frac{r_+^{(0)}}{r_+^{(s)}} r,
\end{align}
so that the horizon lies at $\ti r^{(s)} = r_+^{(0)}$. Since the horizon remains at constant $\ti r^{(s)}$ in these coordinates,
\begin{align}
    \oint_H \bs k^{EH}_\z(\de \ti g_{ab},\ti g_{ab}) = \f{\ka \de A}{8\pi},
\end{align}
from \eqref{ointHkEHzeta}. As usual, this expression is evaluated at $s = 0$, with $\de \ti g_{ab} = \de s \left.\f{\pa \ti g_{ab}^{(s)}}{\pa s}\right|_{s=0}$. Since $(\ti x^{(0)})^a = x^a$, it follows that $\ti g^{(0)}_{ab} = g^{(0)}_{ab}$, so that the expression can be rewritten
\begin{align}
    \oint_H \bs k^{EH}_\z (\de \ti g_{ab}, g_{ab}) &= \f{\ka \de A}{8\pi}. \label{kzeta}
\end{align}

Define $w^a = - \frac{\pa (\ti x^{(s)})^a}{\pa s}$ evaluated at $s = 0$ (holding $x^a$ fixed), which is given by
\begin{align}
    w^a = \frac{1}{r_+} \left.\frac{\pa r_+^{(s)}}{\pa s}\right|_{s=0} r \de^a_r,
\end{align}
where $r_+ = r_+^{(0)}$. Then by the same arguments as in Section~\ref{variationsforkerradsinspecificcoordinatesystems} and Appendix~\ref{KerrSchildLieDerivativeArgument},
\begin{align}
    \de \ti g_{ab} &= \de g_{ab} + \de s \lie_w g_{ab}.
\end{align}
Alternatively, $\de g_{ab} = \de \ti g_{ab} - \de s \lie_w g_{ab}$. Then,
\begin{align}
    &\oint_H \bs k^{EH}_\z (\de g_{ab},g_{ab}) \nn 
    &= \oint_H \bs k^{EH}_\z (\de \ti g_{ab},g_{ab}) - \de s \oint_H \bs k^{EH}_\z(\lie_w g_{ab},g_{ab}).
\end{align}
The first term gives $\ka \de A/8\pi$ by \eqref{kzeta}, and the ``pure gauge'' term gives zero, by \eqref{vanishingofintskehchiliewg}. Thus $\oint_H \bs k_\z^{EH}(\de g_{ab},g_{ab}) = \ka \de A/8\pi$ can be used despite the horizon actually being located at different coordinates in different spacetimes. This closes a gap in the argument by showing that it is not necessary to have the horizon remain at the same coordinates in the initial and perturbed spacetimes. 

In Section 6.4.1 of \cite{arxivthesis}, I extend this argument to the off-shell form of Kerr--AdS with $m \to \mu(r)$. Despite not being in vacuum for general $\mu(r)$, $\oint_H \bs k^{EH}_\z (\lie_w g_{ab},g_{ab}) = 0$ there as well, so that $\oint_H \bs k^{EH}_\z(\de g_{ab},g_{ab}) = \ka \de A/8\pi$ holds. In particular, this holds in four-dimensional Kerr--Newman--AdS, a spacetime in the $m \to \mu(r)$ class.

\section{Summary of First Law} \label{firstlawsummary}

The first law, \eqref{firstlaw2}, then follows from:
\begin{itemize}
    \item That $\oint_H \bs k^{EH}_\z (\de g_{ab},g_{ab}) = \ka \de A/8\pi$, which can be used even if the horizon lies at different coordinate values in the initial and perturbed spacetimes (by Section~\ref{horizonvariationlaw});
    \item That $\mc E = H_\xi$ and $\mc J_i = - H_{\eta_i}$ are integrable and equal to, respectively, $H_\xi^{\bs I}$ and $-H_{\eta_i}^{\bs I}$, which follows from the fact that there exist coordinates where, under a variation between Kerr--AdS spacetimes, both the background metric $\bar g_{ab}$ and the components of $\xi^a, \eta_i^a$ are unvarying;
    \item That $\z = \xi + \sum_i \Om_i \eta_i$ and $\de H_\chi$ is linear in $\chi$, so that $\de H_\xi + \sum_i \Om_i \de H_{\eta_i} = \oint_H (\bs k^{EH}_\xi(\de g_{ab},g_{ab}) + \sum_i \Om_i \bs k^{EH}_{\eta_i}(\de g_{ab},g_{ab})) = \oint_H \bs k^{EH}_\z(\de g_{ab},g_{ab})$.
\end{itemize}
The failure of the first law with $(\bt,\eta_i)$ instead of $(\xi,\eta_i)$ follows from the fact that $H_{\hat \de \bt}^{\bs I}$ is not a total variation for arbitrary $\de a_i$. That $\hat \de \bt^a \neq 0$ follows from the fact that there do not exist coordinates where both $\bt^a$ and $\bar g_{ab}$ remain fixed as $a_i$ vary.

These results generalize immediately to Kerr/Myers--Perry black holes by taking $l \to \infty$, though in this case $\xi = \bt$. For Kerr--de Sitter, with $l \to i L$ and $\de H_\chi$ defined by $\oint_S \bs k^{EH}_\chi(\de g_{ab},g_{ab})$, the arguments are nearly identical, though here the interpretation of the conserved charges is made problematic by the existence of the cosmological horizon. 

\section{Other Integrable Charges} \label{otherintegrable}

Some examples of other integrable charges are given by those associated with $\bt/\sqrt{\Xi}$ \cite{Gao,Campos24,Campos25,Campos26} (the Killing vector corresponding to the ATT in four dimensions) and $2\pi \z / \ka$ \cite{HajianSheikh-Jabbari} (in arbitrary dimension). In both these cases, $\hat \de \chi^a \neq 0$.

For $H_{\bt/\sqrt{\Xi}}$, $\bt/\sqrt{\Xi} = (\xi + (a/l^2) \eta)/\sqrt{\Xi}$. Since $\hat \de \xi^a = \hat \de \eta^a = 0$, we have
\begin{align}
    \hat \de \left( \f{\bt^a}{\sqrt{\Xi}}\right) &=  \de \left(\f{1}{\sqrt{\Xi}} \right) \xi^a +  \de \left( \f{a}{l^2 \sqrt\Xi}\right) \eta^a \nn 
    &= \frac{\de a}{l^2 \Xi^{3/2}}\left( a \xi^a + \eta^a\right),
\end{align}
so that 
\begin{align}
    H^{\bs I}_{\hat \de (\bt/\sqrt{\Xi})} &= \f{ \de a}{l^2 \Xi^{3/2}} \left( a H^{\bs I}_\xi + H^{\bs I}_\eta\right) \nn 
    &=\f{ \de a}{l^2 \Xi^{3/2}} (a \mc E - \mc J) \nn 
    &= 0.
\end{align} 
Thus from \eqref{integrabilitycondition}, $H^{\bs I}_{\hat \de (\bt/\sqrt{\Xi})} = 0$ so that we can use $H_{\bt/\sqrt{\Xi}} = H^{\bs I}_{\bt/\sqrt{\Xi}}$, recovering the ATT.

The higher-dimensional equivalent of $\chi = \bt/\sqrt{\Xi}$ appears in \cite{Campos24}, and is given by $\chi = \bt/g$, where $g = \prod_{i=1}^{n-1+\ve} \Xi_i^{1/(D-2)}$. The vanishing of $H^{\bs I}_{\hat \de (\bt/g)}$ can be shown as follows, based on a calculation shared with me by T.~de L.~Campos in private correspondence. Consider a variation which keeps the background metric fixed; write the variation as $\de = \hat \de$. $\hat \de (\bt/g)$ can be expanded as
\begin{align}
    \hat \de \left( \f{\bt}{g}\right) &= \f{1}{g} \left( \hat \de \bt - \bt \hat \de \ln g\right),
\end{align}
where 
\begin{align}
    \hat \de \ln g &= \f{1}{D-2} \sum_i \frac{\hat \de \Xi_i}{\Xi_i} = -\f{2}{(D-2) l^2} \sum_i \f{a_i \hat \de a_i}{\Xi_i}.
\end{align}
Using \eqref{HdebtD}, and $\mc J_i = \frac{2 a_i \mc F}{(D-2)\Xi_i}$ from \eqref{explicitcharges},
\begin{align}
    H_{\hat \de (\bt/g)}^{\bs I} &= \frac{1}{g} \left( H^{\bs I}_{\hat \de \bt} - H^{\bs I}_{\bt} \hat \de \ln g  \right) \nn 
    &= \frac{1}{g} \left[ -  \sum_i \f{\hat \de a_i \mc J_i}{l^2} + \mc F \left(\f{2}{(D-2) l^2} \sum_i \f{a_i \hat \de a_i}{\Xi_i} \right) \right] \nn 
    &= \frac{1}{g} \left[-\sum_i \frac{2 \hat \de a_i a_i \mc F}{(D-2)l^2 \Xi_i} + \sum_i \frac{2 \hat \de a_i a_i \mc F}{(D-2)l^2 \Xi_i} \right] \nn 
    &= 0.
\end{align}
(Campos also pointed out that the argument above allows one to solve for $g$ by the vanishing of $H^{\bs I}_{\hat \de (\bt/g)}$, determining $g$ up to a constant multiple.) It follows that $H_{\bt/g}$ is integrable and equal to $H^{\bs I}_{\bt/g} = \frac{1}{g} H^{\bs I}_\bt = \mc F / \prod_i \Xi_i^{1/(D-2)}$. Thus the ATT-associated vector is a particular case where $\hat \de \chi^a \neq 0$, but $H_{\hat \de \chi}^{\bs I} = 0$, so that $H_\chi$ is integrable and equal to $H_\chi^{\bs I}$. 

For $\chi = 2 \pi \z/\ka$, the value $H_{2\pi \z/\ka}$ found by integrating $\de H_\chi = \oint_S \bs k^{EH}_\chi(\de g_{ab},g_{ab})$ is \cite{HajianSheikh-Jabbari}
\begin{align}
    H_{2\pi \z/\ka} &= S = \f{A}{4},
\end{align}
where $S$ (not to be confused with the integration surface $S$) is the entropy and $A$ is the black hole area. (This follows directly from \eqref{ointHkEHzeta} and that $\bs k^{EH}_\chi(\de g_{ab},g_{ab})$ is linear in $\chi$.) By contrast, if we calculate $H^{\bs I}_{2 \pi \z/\ka}$, we have
\begin{align}
    H^{\bs I}_{2\pi \z/\ka} &=  \f{2\pi}{\ka} \oint_S \bs I^{EH}_\z = \f{2\pi}{\ka} \oint_S\left( - \bs K^K_\z + \overline{\bs K^K_\z} - \z \cdot \bs \tht^{EH}\right) \nn 
    &= \frac{2\pi}{\ka} \left( \mc E - \sum_i \Om_i \mc J_i\right),
\end{align}
from linearity of $H^{\bs I}_\chi$ with respect to $\chi$ and from \eqref{zetaxi}. In fact the Komar term for the full spacetime, $(2\pi/\ka)\oint_H (-\bs K^K_\z)$, itself gives $A/4$ (see, e.g.,~\cite{Poisson}), and the remaining terms are nonzero in general. Explicitly,
\begin{align}
    H^{\bs I}_{2 \pi \z/\ka} - H_{2 \pi \z/\ka} &= \frac{2 \pi}{\ka} \left( \mc E - \sum_i \Om_i \mc J_i - \frac{\ka A}{8\pi}\right).
\end{align}
Using $T = \frac{\ka}{2\pi}$ and $S = A/4$, this is
\begin{align}
    H^{\bs I}_{2\pi \z/\ka} - H_{2\pi \z/\ka} &= T^{-1} \left( \mc E - \sum_i \Om_i \mc J_i - T S\right) \nn 
    &= I_D, \label{EuclideanAction}
\end{align}
the Euclidean action for the $D$-dimensional Kerr--AdS metric, which satisfies the Quantum Statistical Relation for Kerr--AdS black holes using $\mc E$, as shown in \cite{GibbonsPerry}. (I elaborate on \eqref{EuclideanAction} in Appendix~\ref{EuclideanActionAppendix}.) The key feature here is that $H^{\bs I}_{\hat \de (2 \pi \z/\ka)}$ is nonzero, but is a total variation. Using \eqref{integrabilitycondition}, 
\begin{align}
    H^{\bs I}_{\hat \de (2 \pi \z/\ka)} &= \de H^{\bs I}_{2 \pi \z/\ka} - \de H_{2 \pi \z/\ka} \nn 
    &= \de I_D.
\end{align}
It is intriguing that the Euclidean action appears here.

Consequently, $H^{\bs I}_\chi$ is not necessarily equal to $H_\chi$ even if $H_\chi$ is integrable, but it will be provided that $H^{\bs I}_{\hat \de \chi} = 0$. The simplest instance of this is $\hat \de \chi^a = 0$, which occurs for $\chi = \xi, \eta_i$.

\subsection{First Law and Quantum Statistical Relation} \label{firstlawQSR}

I will now say a few words on the interpretation of the integrability condition and of $H_\chi^{\bs I}$ in terms of the first law and the Quantum Statistical Relation (QSR), for general Killing vectors $\chi$. The first law argument is a straightforward generalization of the argument with $\chi = \xi$, and is essentially that of Chru\'sciel et al.~\cite{Chrusciel} (there applied to four-dimensional Kerr--de Sitter). The QSR for the energy $\mc E$ is given by \cite{GibbonsPerry}
\begin{align}
    \mc E = TS + \sum_i \Om_i \mc J_i + T I_D. \label{QSR}
\end{align}

Let $\chi$ be a Killing vector such that $\z$ is in the span of $\{\chi, \eta_i\}$. (In KS coordinates, this implies that $\chi^t$ cannot be zero.) Let $\z'$ be the Killing vector proportional to $\z$ which can be written as a linear combination of $\chi$ and $\eta_i$, where the coefficient multiplying $\chi$ is 1, and let $\Om'_i$ be the constants multiplying $\eta_i$:
\begin{align}
    \z' = \chi + \sum_i \Om'_i \eta_i.
\end{align}
If $\chi$ is the ``time'' Killing vector associated with a given frame, then $\Om'_i$ are the angular velocities of the black hole in that frame. 

Let $\ka'$ be the surface gravity associated with $\z'$, in the sense that $(\z')^a \na_a (\z')^b = \ka' (\z')^b$. For a constant $c$, the surface gravity associated with $c \z$ is given by $c \ka$, so that $\z' = \f{\ka'}{\ka} \z$. If $H_\chi$ is integrable, the first law can be expressed as (recall that $\de H_\chi$ is linear in $\chi$):
\begin{align}
    \de H_\chi &= \de H_{\z'} - \sum_i \Om'_i \de H_{\eta_i} \nn 
    &= \f{\ka'}{\ka} \de H_\z + \sum_i \Om'_i \de \mc J_i \nn 
    &= \f{\ka'}{2\pi} \de H_{2 \pi \z/\ka} + \sum_i \Om'_i \de \mc J_i \nn 
    &= T' \de S + \sum_i \Om'_i \de \mc J_i,
\end{align}
using $\de H_{2 \pi \z/\ka} = \de S$ and defining $T' = \f{\ka'}{2\pi}$, the temperature associated with $\chi$. The above then gives the first law in this specific frame, with the energy given by $H_\chi$, temperature given by $T'$, and angular velocities given by $\Om'_i$. Choosing $\chi = \xi$ recovers \eqref{firstlaw0}.

If $H_\chi^{\bs I}$ is interpreted as the ``energy,'' then it satisfies this frame's QSR:
\begin{align}
    H^{\bs I}_\chi 
    &= H^{\bs I}_{\z'} - \sum_i \Om'_i H^{\bs I}_{\eta_i} \nn 
    &= \f{\ka'}{\ka} H^{\bs I}_\z + \sum_i \Om'_i \mc J_i \nn 
    &= \f{\ka'}{2\pi} H^{\bs I}_{2 \pi \z/\ka} + \sum_i \Om'_i \mc J_i \nn 
    &= T' \left( I_D + H_{2\pi \z/\ka}\right) + \sum_i \Om'_i \mc J_i \nn 
    &= T' (I_D + S) + \sum_i \Om'_i \mc J_i,
\end{align}
using $H^{\bs I}_{2\pi \z/\ka} - H_{2\pi \z/\ka} = I_D$. This matches \eqref{QSR}, with $H_\chi^{\bs I}$ as the ``energy,'' $T'$ as the temperature and $\Om'_i$ as the angular velocities. Note that the QSR associated with $\bt$ is satisfied: $\mc F = T S + \sum_i \om_i \mc J_i + T I_D$.

Both the first law and the QSR will then be satisfied by $H_\chi$ if $H_\chi = H_\chi^{\bs I}$, which corresponds to $H^{\bs I}_{\hat \de \chi} = 0$. This holds for $\chi = \xi$, as well as for the ATT Killing vector. 

\subsection{Conditions on \texorpdfstring{$H^{\bs I}_{\hat \de \chi}$}{H\^{}I\_(δ̂χ)} Vanishing or Being a Total Variation} \label{HIdechiconditions}

I will comment on solutions for $H^{\bs I}_{\hat \de \chi} = 0$ or $\de K$. In four dimensions, let $\chi = \al \xi + \la \eta$, where $\al$ and $\la$ are some quantities which depend on $m, a$ (and unvarying parameters such as $l$), but are constant with respect to the coordinates. Then $\hat \de \chi^a = \de \al \xi^a + \de \la \eta^a$, since $\hat \de \xi^a = \hat \de \eta^a = 0$. By linearity, $H^{\bs I}_\chi = \al \mc E - \la \mc J, H^{\bs I}_{\hat \de \chi} = \de \al \mc E - \de \la \mc J$. Using $\mc J = a \mc E$, this simplifies to $H^{\bs I}_\chi = \mc E ( \al - a \la), H^{\bs I}_{\hat \de \chi} = \mc E (\de \al - a \de \la)$. 

The solution to $H^{\bs I}_{\hat \de \chi} = 0$ is $\de \al = a \de \la$. Consequently $\f{\pa \al}{\pa m} = a \f{\pa \la}{\pa m}, \f{\pa \al}{\pa a} = a \f{\pa \la}{\pa a}$. This result, along with equality of second partial derivatives, implies that $\al$ and $\la$ are $m$-independent, with $\la = \la(a), \al = \int a d \la = a \la - \int \la da$ (plus an integration constant); one example is the ATT vector $\chi = \bt/\sqrt{\Xi}$, where $\al = 1/\sqrt{\Xi}, \la = a/(l^2 \sqrt{\Xi})$. (Recall from the previous subsection that $H^{\bs I}_{\hat \de \chi} = 0$ has the interpretation that $H_\chi$ satisfies both the first law and the QSR. Campos et al.~\cite{Campos26} consider the general solution for energies which satisfy the first law and QSR, with varying $\La$.)

If $H^{\bs I}_{\hat \de \chi} = \de K$ for some $K$, then, writing $\al$, $\la$, and $K$ as functions of $\mc E$ and $\mc J$,  the statement $\de K = \mc E \de \al - \mc J \de \la$ implies $\f{\pa K}{\pa \mc E} = \mc E \f{\pa \al}{\pa \mc E} - \mc J \f{\pa \la}{\pa \mc E}$ and $\f{\pa K}{\pa \mc J} = \mc E \f{\pa \al}{\pa \mc J} - \mc J \f{\pa \la}{\pa \mc J}$. Equality of second partial derivatives of $K$ implies the condition $\f{\pa \al}{\pa \mc J} = - \f{\pa \la}{\pa \mc E}$ for $H^{\bs I}_{\hat \de \chi} = \de K$. For four-dimensional Kerr--de Sitter, see Chru\'sciel et al.~\cite{Chrusciel}, Theorem 5.1, for an equivalent condition, expressed in terms of a linear combination of what is, in my notation, $\bt/\sqrt{\Xi}$ and $\eta$. 

The higher-dimensional case is analogous; here set $\chi = \al \xi + \sum_i \la_i \eta_i$, where $\al,\la_i$ depend on $m, a_i$ (and unvarying parameters like $l$) but not on the coordinates. Then $\hat \de \chi^a = \de \al \xi^a + \sum_i \de \la_i \eta_i^a$, $H^{\bs I}_\chi = \al \mc E - \sum_i \la_i \mc J_i$, $H^{\bs I}_{\hat \de \chi} = \de \al \mc E - \sum_i \de \la_i \mc J_i$. Defining $j_i \equiv \mc J_i/\mc E$, this implies 
\begin{align}
    H^{\bs I}_{\hat \de \chi} = \mc E \left( \de \al - \sum_i \de \la_i j_i\right).
\end{align}
$H^{\bs I}_{\hat \de \chi} = 0$ then implies 
\begin{align}
    \de \al = \sum_i \de \la_i j_i. \label{deCsumi}
\end{align}
If $\al$ and $\la_i$ are written as functions of the set $\{m, j_i\}$ instead of $\{m, a_i\}$, then \eqref{deCsumi} (along with equality of second partial derivatives) implies that $\al, \la_i$ are functions of the $j_k$ only (no $m$-dependence), with $\f{\pa \la_i}{\pa j_k} = \f{\pa \la_k}{\pa j_i}$ and $\f{\pa \al}{\pa j_k} = \sum_{i=1}^{n-1+\ve} j_i \f{\pa \la_i}{\pa j_k}$. The condition for $H^{\bs I}_{\hat \de \chi} = \de K$ is, writing $\al, \la_i$ as functions of $\mc E, \mc J_i$, $\f{\pa \al}{\pa \mc J_i} = - \f{\pa \la_i}{\pa \mc E}, \f{\pa \la_i}{\pa \mc J_k} = \f{\pa \la_k}{\pa \mc J_i}$; the argument proceeds along the same lines as the four-dimensional case.

\section{Conclusion} \label{conclusion}

I defined a conserved quantity $H_\chi^{\bs I}$, for Kerr--Schild spacetimes, equal under certain circumstances to the Hamiltonian $H_\chi$ associated with the Killing vector $\chi$, by adapting the BC method from \cite{BarnichCompere}, integrating through configuration space along the path $g^{(s)}_{ab} = \bar g_{ab} + s h_{ab}$ for $s \in [0,1]$. $H_\chi^{\bs I}$ is given by $\oint_S \bs I_\chi^{EH}$ over a closed $(D-2)$-surface $S$, where, for vacuum black holes, $H_\chi^{\bs I}$ is independent of any such $S$ enclosing the singularity. Defining $\bs i^{EH}_\chi$ as the inverse Hodge dual of $\bs I^{EH}_\chi$, I showed that $\na_a (\bs i_\chi^{EH})^{ab} = \f12 T^b_a \chi^a$ and that $\sqrt{-g} (\bs i_\chi^{EH})^{ab}$ is exactly equal (up to normalization) to the KBL and Abbott--Deser superpotentials, which can normally only be used to evaluate conserved charges asymptotically. 

In vacuum, \eqref{integrabilitycondition} gives a general condition for the integrability of $H_\chi$ and, if $H_\chi$ is integrable, it also identifies under what circumstances $H_\chi = H_\chi^{\bs I}$. This allows for a classification of known integrable charges: charges with $\hat \de \chi^a = 0$, such as $\chi = \xi$ and $\eta_i$, are integrable, with $H_\chi = H_\chi^{\bs I}$; charges where $\hat \de \chi^a \neq 0$ but $H^{\bs I}_{\hat \de \chi} = 0$ are also integrable with $H_\chi = H_\chi^{\bs I}$, as in the ATT Killing vector $\bt/\sqrt{\Xi}$; charges where $H^{\bs I}_{\hat \de \chi} \neq 0$ but is a total variation are integrable, with $H_\chi \neq H^{\bs I}_\chi$, as with $\chi = 2 \pi \z/\kappa$; and charges for which $H^{\bs I}_{\hat \de \chi}$ is not a total variation are not integrable, as with $H_\bt$. Interestingly, $H^{\bs I}_{\hat \de (2 \pi \z/\ka)} = \de I_D$, where $I_D$ is the Euclidean action. I showed that $H^{\bs I}_{\hat \de \chi} = 0$ corresponds to an integrable $H_\chi$ for which both the first law and the QSR hold, and gave conditions for $H^{\bs I}_{\hat \de \chi} = 0$ and for $H^{\bs I}_{\hat \de \chi} = \de K$ for some general variation. 

The integrability condition leads to the argument that the charges associated with the asymptotically nonrotating frame in \cite{GibbonsPerry} are integrable because $\xi^a, \eta_i^a$ are fixed with respect to the anti-de Sitter background. By contrast, since $C[\bt]$ depends on $a_i$ explicitly, there exist \emph{no} coordinates in which $\bt^a$ points in a consistent direction with respect to the $\bar g_{ab}$ background for nonzero $\de a_i$. $H_\bt$ is not integrable because $H_{\hat \de \bt}^{\bs I}$ is not a total variation.

I used the infinitesimal diffeomorphism/coordinate transformation argument to break down the term $\bs k^{EH}_\chi(\de g_{ab},g_{ab})$ exactly, and found an expression for $\bs k^{EH}_\chi(\lie_w g_{ab},g_{ab})$ in vacuum. I closed a gap in the horizon variation law argument by showing that the horizon need not remain at a fixed coordinate location when using the argument of \cite{BCH,Compere}.

Because $H_\chi^{\bs I}$ can be defined on an arbitrary surface enclosing the singularity, it can be evaluated on the black hole horizon. A future paper \cite{Paper2} based on work in \cite{arxivthesis} will expand on $H_\chi^{\bs I}$ and its utility in examining the Smarr relation and thermodynamic and geometric volumes (as introduced in \cite{Cvetic}) for Kerr--AdS black holes. The argument for the construction of $\bs I_\chi^{EH}$ can also be extended to include a Maxwell term in Kerr--Schild spacetimes, as was done in \cite{arxivthesis}, Section 4.6.1. 

\begin{acknowledgments}

This work is based in part on my Ph.D.~thesis \cite{Ballikthesis}, later posted along with some modifications (including the introduction of the explicit notation $H_\chi^{\bs I}$) on the arXiv as \cite{arxivthesis}. The Ph.D.~was financially supported by the Ontario Graduate Scholarship Award, the Queen Elizabeth II Graduate Scholarship in Science and Technology, the Queen's Graduate Entrance Tuition Award, the Queen's Graduate Award, and the Conference Travel Award. Elements new to this paper (relative to the thesis) include the explicit integrability condition \eqref{integrabilitycondition} and the associated classification of known charges according to $H^{\bs I}_{\hat \de \chi}$, the expression \eqref{kchiEHliewg3} for $\bs k^{EH}_\chi(\lie_w g_{ab},g_{ab})$, the $C[\chi]$ construction, the observation that $H^{\bs I}_{\hat \de (2 \pi \z/\ka)} = \de I_D$, and the first-law and QSR interpretation for $H^{\bs I}_{\hat \de \chi}$ and related conditions (Sections~\ref{firstlawQSR} and~\ref{HIdechiconditions}). 

I am grateful to Kayll Lake for his supervision and championing of my work in general, and helpful comments on this paper in particular; to Hassan ElSayed for pointing me to \cite{Awad} and for several helpful comments on a previous draft of this paper; and to Thiago de Lima Campos, who made several helpful comments on an earlier draft of this paper, pointed me to \cite{Jaraba}, supplied the calculation for the vanishing of $H^{\bs I}_{\hat \de \chi}$ for the higher-dimensional ATT case, and with whom I had useful discussions, particularly about the QSR. 

Some calculations in this work were performed using \emph{GRTensorIII} \cite{GrTensor}.
\end{acknowledgments}

\section*{Data Availability}
No data were created or analyzed in this article. 

\section*{Conflicts of Interest}
The author declares no conflicts of interest.

\section*{AI Use Disclosure}

I used Microsoft 365 Copilot Chat (institutional license; reported to be based on GPT-5) and Claude (Anthropic, Claude Opus 5.5), primarily for feedback on organization, structure, and readability of drafts I wrote. Some interpretive phrasing, including descriptions of prior work, originated in these exchanges. The tools also helped with framing of scientific claims (which results to emphasize, and how strongly to state and support claims), checked for errors, suggested caveats to arguments, and pointed out relevant literature and its connections to my results (most notably \cite{BarnichCompere2}). Claude also noted that the $a_i$-dependence of the $C[\beta]$ invariant I introduced rules out coordinates in which both $\beta^a$ and $\bar g_{ab}$ are fixed (knowing the result, I constructed the argument myself), corrected the justification for a step in Appendix~\ref{kchiliewsimp}, and suggested some of the strategy and notation for the derivation in Appendix~\ref{KerrSchildLieDerivativeArgument}. I verified all AI-suggested technical contributions independently and take full responsibility for the paper's content.

\appendix 

\section{Conventions} \label{conventions}

Notation mostly follows \cite{Wald84}. Abstract index notation is used, with Roman lowercase characters. The dimension is given by $D$. Differential forms are written in boldface, except one-forms constructed by lowering a vector (e.g.,~$v^\flat = v_a dx^a$ where $v$ is a vector). Let $\bs \om$ be a $p$-form and $V$ a vector in what follows. 

Square brackets represent antisymmetrization and parentheses represent symmetrization, e.g.,~
\begin{align}
    A_{[abc]} &= \frac{1}{3!} (A_{abc} - A_{acb} - A_{bac} + A_{bca} + A_{cab} - A_{cba}) \nn 
    A_{(abc)} &= \frac{1}{3!} ( A_{abc} + A_{acb} + A_{bac} + A_{bca} + A_{cab} + A_{cba}).
\end{align}
The wedge product of $\bs \om$ and a $q$-form $\bs \psi$ is 
\begin{align}
    (\bs \om \wedge \bs \psi)_{a_1 \ldots a_{p+q}} = \f{(p+q)!}{p!q!} \bs \om_{[a_1 \ldots a_p} \bs \psi_{a_{p+1} \ldots a_{p+q}]}.
\end{align}
A dot implies contraction, as in 
\begin{align}
    (V \cdot \bs \om)_{a_1 \ldots a_{p-1}} = V^b \bs \om_{b a_1 \ldots a_{p-1}}
\end{align}
The exterior derivative $d$ acts according to 
\begin{align}(d \bs \om)_{a_1 \ldots a_{p+1}} = (p+1) \pa_{[a_1} \bs \om_{a_2 \ldots a_{p+1}]}
\end{align}

The volume form $\bs \ep$ is the completely antisymmetric tensor with
\begin{align}
    \bs \ep_{1 \ldots D} = \sqrt{-g},
\end{align}
where $g$ is the determinant of the metric $g_{ab}$. 

The Hodge dual $*$ is defined according to
\begin{align}
    (* \bs \om)_{a_{D-p+1} \ldots a_D} &= \bs \ep_{a_1 \ldots a_D} \bs \om^{a_1 \ldots a_p},\label{staromega}
\end{align}
with inverse Hodge dual $*^{-1} * \bs \om = \bs \om$, so that
\begin{align}
    *^{-1} \bs \om &= (-1)^{p(D-p)+1} \f{1}{p! (D-p)!} * \bs \om.
\end{align}
The divergence of $\bs \om$ is given by
\begin{align}
    \textrm{div} \bs \om &= (-1)^{p-1} p^{-1} *^{-1} d * \bs \om \label{divergence}
\end{align}
with coordinate expression $(\textrm{div} \bs \om)_{a_1 \ldots a_{p-1}} = \na^b \bs \om_{b a_1 \ldots a_{p-1}}$. 

Integrations have the convention that the integral over a $p$-dimensional surface $\Si$ with coordinates $(y^1, \ldots, y^p)$ of a $p$-form $\bs \om$, whose restriction to $\Si$ is $\bs \om|_\Si = f dy^1 \wedge \ldots \wedge dy^p$, is given by
\begin{align}
    \int_\Si f dy^1 \ldots dy^p.
\end{align}

$\lie_V$ is the Lie derivative, with $(\lie_V W)^a = V^b\pa_b W^a - W^b \pa_b V^a$ for vector $W$. I use $\lie_V W^\flat$ to mean $\lie_V (W^\flat)$.

\section{Boyer--Lindquist Coordinates: Full Form} \label{BLAppendix}

The line element for $D$-dimensional Boyer--Lindquist coordinates is \cite{GibbonsLu,GibbonsLu2}
\begin{align}
    ds^2 &= -W(1+r^2l^{-2})d \tau^2 + \frac{U dr^2}{V-2m} \nn
    &\qquad + \frac{2m}{U} \left(d \tau - \sum_{i = 1}^{n-1+\ve} \frac{a_i\mu_i^2 d\varphi_i}{\Xi_i}\right)^2 + \nn
    &\qquad \sum_{i = 1}^{n} \frac{r^2+a_i^2}{\Xi_i} \left( d\mu_i^2 + \mu_i^2 (d \varphi_i - a_i l^{-2} d\tau)^2\right) \nn 
    &\qquad - \frac{1}{W(r^2+l^2)} \left( \sum_{i = 1}^{n} \frac{(r^2+a_i^2) \mu_i d \mu_i}{\Xi_i}\right)^2. \label{BLmetric1}
\end{align}

\section{Komar Difference} \label{KomarDifferenceAppendix}

The Komar difference formula \eqref{komardifference} for Killing $\chi^a$ is a special case of the one appearing in Petrov and Katz \cite{PetrovKatz}, who showed (up to different notation) that for a spacetime $g_{ab}$ with background $\bar g_{ab}$ (not necessarily of Kerr--Schild form),
\begin{align}
    &\sqrt{-g} \na^a \chi^b - \overline{\sqrt{- g} \na^a \chi^b} \nn
    &= -\sqrt{-g} h^{c[a} \bar \na_c \chi^{b]} - \sqrt{-g} g^{c[a} (\bar \na_c g^{b] d} g_{d e} \chi^e),
\end{align}
and, under certain circumstances,
\begin{align}
    \sqrt{-g}\na^a \chi^b - \overline{\sqrt{- g} \na^a \chi^b} &= \sqrt{-g}(-h^{c[a} \bar \na_c \chi^{b]} - \chi^{[a} \bar \na_c h^{b] c}).
\end{align}
Here, $\sqrt{-g} g^{ab} = \overline{\sqrt{-g} g^{ab}} - \sqrt{-g} h^{ab}$ ($h^{ab}$ is called $-l^{ab}$ in \cite{PetrovKatz}). This equality in general holds only to linear order in $h^{ab}$. It can be made exact in the Kerr--Schild case: 
   \begin{align}
       \na^a \chi^b - \overline{\na^a \chi^b} &= g^{ac} \na_c \chi^b - \overline{g^{ac} \na_c \chi^b} \nn 
       &= (\bar g^{ac} - h^{ac}) (\bar \na_c \chi^b + \Delta^b_{cd} \chi^d) - \overline{g^{ac} \na_c \chi^b} \nn 
       &= -h^{ac} \bar \na_c \chi^b + \bar g^{ac} \Delta^b_{cd} \chi^d - h^{ac} \Delta^b_{cd} \chi^d.
   \end{align}
   Since $\chi$ is Killing in both spacetimes, $\na^a \chi^b = \na^{[a}\chi^{b]}, \overline{\na^a \chi^b} = \overline{\na^{[a}\chi^{b]}}$, so that $\na^a \chi^b - \overline{\na^a \chi^b} = \na^{[a}\chi^{b]} - \overline{\na^{[a} \chi^{b]}}$. This means,
   \begin{align}
       \na^a \chi^b - \overline{\na^a \chi^b} &= - h^{c[a} \bar \na_c \chi^{b]} + \bar g^{c[a} \Delta^{b]}_{cd} \chi^d - h^{c[a} \Delta^{b]}_{cd} \chi^d.
   \end{align}
   Using \eqref{Deltaabc}, we can write
   \begin{align}
       \bar g^{c[a}\Delta^{b]}_{cd} &= \f12 \bar g^{c[a}\bar g^{b]e} (\bar \na_d h_{ec} + \bar \na_c h_{ed} - \bar \na_e h_{cd}) \nn 
       &= \f12 \left( \bar \na_d h^{[ba]} + \bar \na^{[a} h^{b]}_d - \bar \na^{[b} h^{a]}_d\right) \nn 
       &= \bar \na^{[a} h^{b]}_d.
   \end{align}
   Using \eqref{kDelta},
   \begin{align}
       h^{c[a} \Delta^{b]}_{cd} &= H k^c k^{[a}\Delta^{b]}_{cd} \nn 
       &= \f12 H k^{[a} k^{b]} k_d k^c \na_c H \nn 
       &= 0,
   \end{align}
recovering \eqref{komardifference}.

\section{Einstein Tensor Calculations} \label{EinsteinAppendix}

To show \eqref{KomarDifferenceRicci}, note first 
\begin{align}
    \bar \na_a \na^a \chi^b &= \f{1}{\sqrt{-\bar g}} \pa_a \left( \sqrt{-\bar g} \na^a \chi^b\right) \nn 
    &= \f{1}{\sqrt{-g}} \pa_a \left( \sqrt{-g} \na^a \chi^b\right) \nn 
    &= \na_a \na^a \chi^b.
\end{align}
Then use $\na_a \na^a \chi^b = -R^b_a \chi^a$ to write
\begin{align}
    \bar \na_a (\na^a \chi^b - \overline{\na^a \chi^b}) &= \na_a (\na^a \chi^b - \overline{\na^a \chi^b}) \nn 
    &= \na_a \na^a \chi^b - \overline{\na_a \na^a \chi^b} \nn
    &= - (R^b_a -\bar R^b_a) \chi^a.
\end{align}

To show \eqref{chiVEH}, write (dropping the $EH$ superscript for compactness),
\begin{align}
    &\na_a (\chi^{[a}V^{b]}) \nn 
    &= \f12 \na_a (\chi^a V^b - \chi^b V^a) \nn 
    &= \f12 \left( (\na_a \chi^a) V^b + \chi^a \na_a V^b - (\na_a \chi^b) V^a - \chi^b \na_a V^a\right).
\end{align}
$\na_a \chi^a = 0$ since $\chi^a$ is Killing. $\chi^a \na_a V^b - V^a \na_a \chi^b = \lie_\chi V^b$. Since $\chi^a$ is a Killing vector with respect to all $g^{(s)}_{ab}$, $\lie_\chi \bar g_{ab} = \lie_\chi h_{ab} = 0$, implying $\lie_\chi V^b = 0$. What remains is
\begin{align}
    \na_a (\chi^{[a} V^{b]}) &= - \f12 \chi^b \na_a V^a.
\end{align}
A similar argument implies $\bar \na_a (\chi^{[a} V^{b]}) = - \f12 \chi^b \bar \na_a V^a$. Because $\sqrt{-g} = \sqrt{-\bar g}$, $\bar \na_a V^a = \na_a V^a$, so that
\begin{align}
    \na_a (\chi^{[a} V^{b]}) = \bar \na_a (\chi^{[a} V^{b]}) &= -\f12 \chi^b  \bar \na_a V^a \nn 
    &= - \f12 \chi^b \bar \na_a \bar \na_c h^{ac}.
\end{align}

To calculate $\bar \na_a \bar \na_c h^{ac}$, use the exact expression for the Ricci tensor associated with a Kerr--Schild perturbation from \cite{Dereli},
\begin{align}
    R^a_b &= \bar R^a_b - h^a_c \bar R^c_b + \f12 \left( \bar \na_c \bar \na_b h^{ac} + \bar \na^c \bar \na^a h_{bc} - \bar \na^c \bar \na_c h^a_b\right). \label{KSRicciRelationship}
\end{align}
Taking the trace,
\begin{align}
    R = \bar R - h^a_c \bar R^c_a + \f12 \bar \na_a \bar \na_c h^{ac}.
\end{align}
$h^a_c \bar R^c_a = 0$ by \eqref{barRabkakb}, so that 
\begin{align}
    \bar \na_a \bar \na_c h^{ac} = R - \bar R,
\end{align}
recovering \eqref{chiVEH}. 

\section{Abbott--Deser Equivalence} \label{ADEquivalenceAppendix}

Here I verify the equality \eqref{ADequivalence}. In the Kerr--Schild case, $H^{ab} = h^{ab}$. I simplify \eqref{ichiADdef} as follows:
\begin{align}
    \bar \na_b K^{m a n b} \bar \chi_n &= \bar \chi_n \bar \na^{[m} h^{a]n} + \chi^{[a} \bar \na_b h^{m]b} \nn
    &= \chi^d \bar \na^{[m} h^{a]}_d + \chi^{[a} \bar \na_b h^{m] b}, \label{ADsimp1}
\end{align}
and
\begin{align}
    &-K^{m b n a} \bar \na_b \bar \chi_n \nn 
    &= -\f12 \left( \bar g^{m a} h^{n b} + \bar g^{n b} h^{m a} - \bar g^{m n} h^{a b} - \bar g^{a b} h^{m n}\right) \bar \na_b \bar \chi_n.
\end{align}
Since $\chi$ is Killing, $\bar g^{nb} \bar \na_b \bar \chi_n = h^{nb} \bar \na_b \bar \chi_n = 0$ by symmetry--antisymmetry. The remaining terms simplify to 
\begin{align}
    -K^{mbna} \bar \na_b \bar \chi_n
    &= \f12 \left( h^{a b} \bar \na_b \chi^m + h^{m n} \bar \na^a \bar \chi_n\right) \nn 
    &= \f12 \left( h^{a b} \bar \na_b \chi^m - h^{m n} \bar \na_n \chi^a\right) \nn 
    &= \f12 \left( h^{ba} \bar \na_b \chi^m - h^{bm} \bar \na_b \chi^a\right) \nn 
    &= h^{b [a} \bar \na_b \chi^{m]}. \label{ADsimp2}
\end{align}
Expressions \eqref{ADsimp1} and \eqref{ADsimp2}, along with \eqref{ichiADdef} and \eqref{iEHchi2}, verify \eqref{ADequivalence}.

\section{Vanishing of \texorpdfstring{$\sigma^{a[bc]}$ and $t^a_b$}{σ and t}} \label{DeltaAppendix1}
The values of $t^a_b$ and $\sigma^{abc}$ are \cite{KBL}
\begin{align}
        16\pi t^a_b &= g^{cd}\left[(\Delta^e_{ce} \Delta^a_{db}+\Delta^a_{cd}\Delta^e_{eb} - 2 \Delta^a_{ce}\Delta^e_{db})\right. \nn
    &\qquad \left. -\de^a_b(\Delta^f_{cd}\Delta^e_{fe} - \Delta^f_{ce} \Delta^e_{fd}) \right] \nn 
    &\qquad + g^{ae}(\Delta^d_{cd}\Delta^c_{eb} - \Delta^d_{ed}\Delta^c_{cb}) \nn 
    16\pi \sigma^{acd} &= \left( g^{ac}\bar g^{d b} + \bar g^{ad}g^{cb}-g^{ab}\bar g^{cd}\right) \Delta^e_{be} \nn 
    &\qquad - \left( g^{bc}\bar g^{de}+\bar g^{bd}g^{ce}-g^{be}\bar g^{cd}\right)\Delta^a_{be}.
\end{align}
These both vanish when the Kerr--Schild decomposition is used, as I show in this appendix.

Since $\Delta^a_{ba} = 0$ from \eqref{Deltaproperties} and $g^{bc} = \bar g^{bc}-h^{bc}$,
\begin{align}
    16\pi t^a_b &= g^{cd} \left[-2 \Delta^a_{ce} \Delta^e_{db} + \de^a_b \Delta^f_{ce} \Delta^e_{fd} \right] \nn 
    &= g^{cd} \Delta^f_{ce} \Delta^e_{d h} (-2 \delta^a_f \delta^h_b + \delta^a_b \delta^h_f) \nn
    16\pi \sigma^{a[cd]} &=   \left(h^{b[c}\bar g^{d]e} + \bar g^{b[d} h^{c]e}\right) \Delta^a_{be}. \label{tab1}
\end{align}
Using the expressions 
\begin{align}
    k^b \Delta^a_{bc} &= \f12 k^a k_c k^b \bar \na_b H \label{Deltaabckb} \\
    k_a \Delta^a_{bc} &= -\f12 k_bk_c k^a \bar \na_a H,\label{kDelta}
\end{align}
from \cite{Taub81}, $\sigma^{a[cd]}$ vanishes,
\begin{align}
    16 \pi \sigma^{a[cd]} &= H \left( k^b k^{[c}\bar g^{d]e} + \bar g^{b[d}k^{c]}k^e\right) \Delta^a_{be} \nn 
    &= H \left( k^b \bar \na_b H k^a k_e k^{[c}\bar g^{d]e} + \bar g^{b[d}k^{c]} k^e \bar \na_e H k^a k_b\right) \nn 
    &= H \left( k^b \bar \na_b H k^a k^{[c}k^{d]} + k^{[d}k^{c]} k^e \bar \na_e H k^a\right) \nn 
    &= 0.
\end{align}

By writing $\bar g_{ab} = g_{ab} - H k_a k_b$, \eqref{Deltaabc} can also be written in terms of the covariant derivatives with respect to $g_{ab}$ (by taking $g_{ab} \leftrightarrow \bar g_{ab}, H \to -H$) to give
\begin{align}
    \Delta^a_{bc} = \f12 ( \na_b h^a_c +  \na_c h^a_b -  \na^a h_{bc} - k^d \pa_d H k^a h_{bc}).
\end{align}
The vanishing of $t^a_b$ follows from the vanishing of $g^{cd} \Delta^f_{ce} \Delta^e_{dh}$, according to (noting that $\Delta^f_{ce} = \Delta^f_{(ce)})$
\begin{align}
    &g^{cd} \Delta^f_{ce} \Delta^e_{dh} \nn 
    &= \Delta^f_{ce} g^{d(c} \Delta^{e)}_{dh} \nn
    &= \f12 \Delta^f_{ce} \left( \na^{(c} h^{e)}_h + \na_h h^{ec} - \na^{(e} h_{h}^{c)} - k^p \pa_p H k^{(e} h_{h}^{c)}\right) \nn 
    &= \f12 \Delta^f_{ce} \left( \na_h h^{ce} - k^p \pa_p H h^{ce} k_h\right).
\end{align}
(I relabeled $k^{(e} h^{c)}_h = h^{ec} k_h$ on the last line.) From \eqref{Deltaabckb}, $h^{ce} \Delta^f_{ce} = 0$. The remaining term is 
\begin{align}
    \Delta^f_{ce} \na_h h^{ce} &= \Delta^f_{ce} ( 2 H k^{(c} \na_h k^{e)} + k^c k^e \na_h H) \nn 
    &=  2 H \na_h k^e k^c \Delta^f_{ce} + \Delta^f_{ce} H k^c k^e \pa_h \ln H  \nn 
    &= H (\na_h k^e) k^f k_e k^c \pa_c H +  0 \nn 
    &= 0,
\end{align}
where the third line used \eqref{Deltaabckb} and on the last line $(\na_h k^e) k_e = \f12 \na_h (k^e k_e) = 0$. Thus $t^a_b$ vanishes in the Kerr--Schild case.

\section{Proof of Equation \texorpdfstring{\eqref{vEHVEH}}{for the Variation of V}} \label{AppendixVaryingKerrSchild}

To show \eqref{vEHVEH}, I first collect some useful facts about how the variation affects various metric components, then apply it to equation \eqref{vEHdegde}.

Since $\hat \de \bar g_{ab} = 0$, any quantities derived exclusively from $\bar g_{ab}$ will have zero variation,
\begin{align}
    \hat \de \bar g^{ab} = 0, \qquad \hat \de \bar{\bs \ep}_{a_1 \ldots a_D} = 0, \qquad 
    \hat \de \bar \G^a_{bc} = 0.
\end{align}
It also follows from $\sqrt{-g} = \sqrt{-\bar g}$ that $\bs \ep = \bar {\bs \ep}$, so that
\begin{align}
    \hat \de \bs \ep_{a_1 \ldots a_D} = 0.
\end{align}
The vanishing of $\hat \de \bar \G^a_{bc}$ implies that the variation commutes with the background metric covariant derivative. This is because, on an arbitrary vector $u^a$, 
\begin{align}
    \hat \de \bar \na_a u^b &= \hat \de \left( \pa_a u^b + \bar \G^b_{a c} u^c\right) \nn 
    &= \pa_a \hat \de u^b + \bar \G^b_{ac} \hat \de u^c \nn 
    &= \bar \na_a \hat \de u^b.
\end{align}
This generalizes directly to arbitrary tensors. The variation does not commute in general with the full metric covariant derivative: $\hat \de g_{ab} \neq 0$ and so $\hat \de \G^a_{bc} \neq 0$.

The Kerr--Schild condition requires that $\bar g^{ab} k_a k_b = 0$ remain true under perturbation, so (discarding terms quadratic in the variation)
\begin{align}
    0 &= \hat \de (\bar g^{ab} k_a k_b) \nn 
    &= \bar g^{ab} \hat \de (k_a k_b)  \nn 
    &= \bar g^{ab} (k_a \hat \de k_b + k_b \hat \de k_a)  \nn 
    &= 2 k^a \hat \de k_a.
\end{align}
Thus $k^a \hat \de k_a$ is necessarily zero. We further have, since $k^a = \bar g^{ab} k_b$,
\begin{align}
    \hat \de k^a &= \hat \de(\bar g^{ab} k_b) \nn 
    &= \bar g^{ab} \hat \de k_b,
\end{align}
along with
\begin{align}
    g^{ab} \hat \de k_a &= (\bar g^{ab} - H k^a k^b) \hat \de k_a \nn 
    &= \bar g^{ab} \hat \de k_a \nn 
    &= \hat \de k^b,
\end{align}
so that $\hat \de k_a$ can be raised using either metric. They can be lowered using either metric as well, since
\begin{align}
    \bar g_{ab} \hat \de k^a &= \bar g_{ab} \bar g^{ac} \hat \de k_c \nn 
    &= \de^c_b \hat \de k_c \nn 
    &= \hat \de k_b,
\end{align}
and similarly with $g_{ab} \hat \de k^a$. 

The Kerr--Schild correction has variation
\begin{align}
    \hat \de h_{ab} &= \hat \de (H k_a k_b) \nn 
    &= k_a k_b \hat \de H + H (k_b \hat \de k_a +  k_a \hat \de k_b).
\end{align}
Since both $k_a$ and $\hat \de k_a$ can be raised and lowered using either $\bar g^{ab}$ or $g^{ab}$, so can $\hat \de h_{ab}$. Note also
\begin{align}
    \bar g^{ab} \hat \de h_{ab} = 0,
\end{align}
from $\bar g^{ab} k_a k_b = \bar g^{ab} k_a \hat \de k_b = 0$, and
\begin{align}
    g^{ab} \hat \de h_{ab} &= (\bar g^{ab} - H k^a k^b) \hat \de h_{ab}  = 0, \label{tracedeh}
\end{align}
since $k^a \hat \de h_{ab} = 0$ (from $k^a k_a = k^a \hat \de k_a = 0$). 

Equation \eqref{vEHdegde} can now be rewritten
\begin{align}
    (v^{EH})^a (\hat \de g_{de},g_{de}) &= \na_b \hat \de h^{ab}, \label{vEHdehab}
\end{align}
since $\hat \de h_{ab}$ can be raised with $g^{ab}$ and since $g^{bc} \hat \de h_{bc} = 0$ (from \eqref{tracedeh}). 

It remains to show that $\na_b \hat \de h^{ab} = \hat \de \na_b h^{ab}$:
\begin{align}
    \na_b \hat \de h^{ab} &= \bar \na_b \hat \de h^{ab} + \Delta^a_{bc} \hat \de h^{cb} + \Delta^b_{bc} \hat \de h^{ac}.
\end{align}
Equation \eqref{Deltaproperties} gives $\Delta^b_{bc} = 0$. From \eqref{Deltaabckb},
\begin{align}
    \Delta^a_{bc} \hat\de h^{cb} &= \Delta^a_{bc} ( \hat\de H k^c k^b + 2 H k^{(c} \hat\de k^{b)}) \nn 
    &= (\Delta^a_{bc} k^c) (\hat \de H k^b + 2 H \hat \de k^b) \nn 
    &= \f12 \left( k^c \bar \na_c H k^a k_b\right) \left( \hat \de H k^b + 2 H \hat \de k^b\right) \nn
    &= 0,
\end{align}
using $k_b k^b = k_b \hat \de k^b = 0$. It follows that
\begin{align}
    \na_b \hat \de h^{ab} &= \bar \na_b \hat\de h^{ab}.
\end{align}
Since $\bar \na_b$ and $\hat \de$ commute, this is
\begin{align}
    \na_b \hat \de h^{ab} &= \hat \de \bar \na_b h^{ab} \nn 
    &= \hat \de (V^{EH})^a,
\end{align}
which along with \eqref{vEHdehab} proves \eqref{vEHVEH}. 

\section{Simplifications of \texorpdfstring{$\bs k^{EH}_\chi(\lie_w g_{ab},g_{ab})$}{k(L\_w g, g)}} \label{kchiliewsimp}

To find the expression for $\bs k^{EH}_\chi(\lie_w g_{ab},g_{ab})$, define
\begin{align}
    (v_w^{EH})_a &\equiv v^{EH}_a\left( \lie_w g_{bc},g_{bc}\right).
\end{align}
Then $\bs k^{EH}_\chi(\lie_w g_{ab},g_{ab})$ can be written from \eqref{kEHchidef} and \eqref{Thetaandv} as
\begin{align}
    &\bs k^{EH}_\chi \left( \lie_w g_{ab},g_{ab}\right) \nn 
    &= -\lie_w \bs K^K_\chi + \bs K^K_{\lie_w \chi} - \f{1}{16\pi} \chi \cdot (v_w^{EH} \cdot \bs \ep), \label{kchiEHliewg1}
\end{align}
where the $\bs K^K_{\lie_w\chi}$ term appears because of the $\bs K^K_{\de \chi}$ term from \eqref{kEHchidef}. This term vanishes if $\lie_w\chi = 0$. 

Cartan's formula gives $\lie_w \bs K^K_\chi = w \cdot d \bs K^K_\chi + d (w \cdot \bs K^K_\chi)$, which can be rewritten through standard identities, including $\na_a \na^a \chi^b = - R^b_a \chi^a$, as
\begin{align}
    &(\lie_w \bs K_{\chi}^K)_{a_1 \ldots a_{D-2}} = \nn
    &\f{1}{16\pi} \left(2 R^b_e \chi^e w^c + 3 \na_e (w^{[b} \na^c \chi^{e]})\right) \bs \ep_{b c a_1 \ldots a_{D-2}}. \label{liewKKchi}
\end{align}

For $v^{EH}_w$, I proceed as follows. Using $\lie_w g_{ab} = \na_a w_b + \na_b w_a$, 
\begin{align}
    (v^{EH}_w)_a &= \na^b (\na_a w_b + \na_b w_a) - g^{b c} \na_a (\na_b w_c + \na_c w_b).
\end{align}
This can be rearranged to (see, for instance, \cite{Rossi} for a similar calculation)
\begin{align}
    (v^{EH}_w)^d &= g^{d e} g^{fh} \left(\na_f (\na_e w_h + \na_h w_e) - \na_e (\na_f w_h + \na_h w_f) \right) \nn
    &= g^{d e} g^{f h} (\na_f \na_e w_h - \na_e \na_f w_h) \nn 
    &\qquad + g^{de} g^{f h} (\na_f \na_h w_e - \na_e \na_h w_f).
\end{align}
Using the definition of the Riemann curvature tensor,
\begin{align}
    \na_f \na_e w_h - \na_e \na_f w_h &= {R^k}_{hef} w_k = R_{khef} w^k \nn
    \na_f \na_h w_e &= R_{kehf} w^k + \na_h \na_f w_e \nn
    \na_e \na_h w_f &= R_{kfhe} w^k + \na_h \na_e w_f.
\end{align}
Consequently,
\begin{align}
    (v^{EH}_w)^d &= g^{de} g^{fh} \left( R_{khef} w^k + \na_h \na_f w_e + R_{kehf} w^k \right. \nn 
    &\qquad \left.- \na_h \na_e w_f - R_{kfhe} w^k  \right) \nn
    &=2 R_k^d w^k + \na_h (\na^h w^d - \na^d w^h). \label{vwEHexp}
\end{align}

Using \eqref{liewKKchi}, \eqref{KKchidef}, and \eqref{vwEHexp}, \eqref{kchiEHliewg1} implies
\begin{align}
    &\left(\bs k^{EH}_{\chi}\left(\lie_w g_{ab},g_{ab}\right)\right)_{a_1 \ldots a_{D-2}} \nn
    &= \f{1}{16 \pi} \bs \ep_{b c a_1 \ldots a_{D-2}} \left( - 4 R^b_e (\chi^{(e}w^{c)} ) \right. \nn 
    &\qquad \left. + \left( 2 \chi^c \na_e \na^{[b} w^{e]}- 3 \na_e(w^{[b} \na^c \chi^{e]})\right) + \na^b \lie_w \chi^c \right),\label{kEHliew0}
\end{align}
or
\begin{align}
    &\bs k^{EH}_\chi(\lie_w g_{ab},g_{ab}) = \bs A + \nn 
    & \f{1}{16\pi} \left( -\chi \cdot * \mathrm{div}(d w^\flat) - \f{1}{2} * \mathrm{div}( w^\flat \wedge d \chi^\flat) + \f12 * d (\lie_w \chi)^\flat \right),\label{kchiEHliewg2}
\end{align}
where $\bs A$ is the quantity defined in \eqref{Adefinition}. 

Using \eqref{divergence} and Cartan's identity, $-\chi \cdot * \textrm{div} (d w^\flat)$ can be rewritten
\begin{align}
    -\chi \cdot * \textrm{div} (d w^\flat) &= - \chi \cdot * \left( -\f12 *^{-1} d * d w^\flat\right) \nn 
    &= \f12 \chi \cdot d * d w^\flat \nn 
    &= \f12 \lie_\chi * d w^\flat - \f12 d (\chi \cdot * d w^\flat).
\end{align}
$\mc L_\chi$ commutes with $d$ and, because $\chi$ is a Killing vector, the Hodge dual as well. Thus
\begin{align}
    \f12 \lie_\chi * d w^\flat &= \f12 * d \lie_\chi w^\flat.
\end{align}
This term cancels the $\f12 * d(\lie_w \chi)^\flat$ term in $\bs k^{EH}_\chi(\lie_w g_{ab},g_{ab})$, since $(\lie_w \chi)^\flat = - (\lie_\chi w)^\flat = -\lie_\chi w^\flat$ (the last equality because $\chi$ is Killing). 
For a vector $u$ and $p$-form $\bs \om$, it is well known that $u \cdot * \bs \om = (p+1)^{-1} * (\bs \om \wedge u^\flat)$, so that $\chi \cdot * d w^\flat = \f13 * (\chi^\flat \wedge d w^\flat)$. This recovers  \eqref{kchiEHliewg3}. 

\section{Vanishing of \texorpdfstring{$\oint_S \overline{\bs K^K_{\eta_i}}$ and $-\oint_S \eta_i \cdot \bs \tht^{EH}$}{the η Background Komar and θ Terms}} \label{etaivanishing}

This appendix uses KS coordinates throughout. 

The argument for the vanishing of $-\oint_S \eta_i \cdot \bs \tht^{EH}$ is similar to one in BC. Take the surface $S$ to have constant $t,r$. Use the directed surface element $dS_{ab}$ (as defined in, e.g.,~\cite{Poisson}) and \eqref{ichiEHdef1} to write
\begin{align} \oint_S (- \eta_i \cdot \bs \tht^{EH}) &= \f{1}{16\pi} \oint_S \eta_i^{[a} \bar \na_c h^{b] c} d S_{ab} \nn 
&= \frac{1}{8\pi} \oint_S \eta_i^{[t} \bar \na_c h^{r] c} d S_{tr} \nn 
&= 0,
\end{align}
since $\eta_i^t = \eta_i^r = 0$. That $-\oint_S \eta_i \cdot \bs \tht^{EH} = 0$ on any closed surface $S$ enclosing the singularity follows from the fact that the integral is independent of such $S$.

BC showed that for a surface $S$ to which $\eta_i$ is everywhere tangent, $\oint_S \overline{\bs K^K_{\eta_i}}$ vanishes. On a more general closed surface $S$ which encloses the (full spacetime) singularity, let $\Si$ be a hypersurface in the background spacetime, bounded by $S$ and with no internal singularities. Specifically, let $x^A$ represent the coordinates besides $t, \phi_i$, and let $\Si$ be given by $t = F(x^A,\phi_i)$, for some function $F$, which has $F(x^A,2\pi) = F(x^A,0)$. Here, $i$ is the particular index associated with $\eta_i$, so that the other $\phi_j$ are included in $x^A$. BC give
\begin{align}
    \overline{d \bs K^K_\chi} = -\frac{D-1}{8 \pi l^2} \overline{* \chi^\flat}. \label{dK}
\end{align}
Then from Gauss--Stokes, using $d \bar \Si_a$ for the directed surface element for the AdS background,
\begin{align}
    \oint_S \overline{\bs K^K_{\eta_i}} &=  \int_\Si \overline{d \bs K^K_{\eta_i}} = -\int_\Si \f{D-1}{8 \pi l^2} \overline{* \eta_i^\flat} \nn 
    &= - \f{D-1}{8\pi l^2} \int_\Si \eta_i^a d \bar \Si_a \nn 
    &= -\frac{D-1}{8\pi l^2} \int_\Si d \bar \Si_{\phi_i}.
\end{align}
Then from, e.g.,~\cite{Poisson}, $ d \bar \Si_{\phi_i} = \sqrt{-\bar g} (\pa_{\phi_i} F ) d \phi_i d^{D-2} x$, up to orientation, where $d^{D-2} x$ is the product of the coordinate differentials with $t, \phi_i$ suppressed. Since $-\bar g$ is $\phi_i$-independent, $d \bar \Si_{\phi_i} = \pa_{\phi_i} (\sqrt{-\bar g} F) d \phi_i d^{D-2} x$. Integrating over $\phi_i$ gives $\int_0^{2\pi} \pa_{\phi_i} (\sqrt{-\bar g} F) d \phi_i = \sqrt{-\bar g} (F(x^A,2\pi)-  F(x^A,0)) = 0$. Thus $\int_\Si d \bar \Si_{\phi_i} = 0$, so that $\oint_S \overline{\bs K^K_{\eta_i}} = 0$, without requiring that $\eta_i$ be tangent to $S$.  

\section{Relationship Between Infinitesimal Coordinate Transformations and the Lie Derivative} \label{diffeomorphismappendix} \label{KerrSchildLieDerivativeArgument}

In this appendix, I state explicitly how tensor components change as a result of an infinitesimal coordinate transformation. Throughout, my focus is on how the components of tensors change when they are evaluated at fixed numerical values for coordinates, rather than how the components change when evaluated at fixed geometric points. Specifically, if $x^a$ and $(x')^a$ represent two sets of coordinates and $T_{ab}$, $T'_{ab}$ represent the components of the same tensor field as expressed in these two coordinate systems, I make comparisons between $T_{ab}|_{x=X}$ and $T'_{ab}|_{x'=X}$, where $T_{ab}$ is evaluated at $x^a=X^a$ and $T'_{ab}$ is evaluated at $(x')^a = X^a$, with the values $X^a$ held fixed.
Consider a set of coordinates $x$ (omitting indices where there is no possibility of confusion), and another set of coordinates given by $\ti x = x - \de s w$, where $\de s$ is infinitesimal and $w$ is a vector field. Let ${T^{a_1 \ldots a_p}}_{b_1 \ldots b_q}|_{x=X}$ be the components of a tensor in $x$ coordinates, evaluated at $x = X$, and similarly let ${{\ti T}^{a_1 \ldots a_p}}_{\: \: \: \: \: \: \: \: \: \: \: \: \: \:  b_1 \ldots b_q}|_{\ti x = X}$ be the components of the same tensor, in  $\ti x$ coordinates, evaluated at $\ti x = X$. Define $\de {T^{a_1 \ldots a_p}}_{b_1 \ldots b_q}|_{x=X}$ to be
\begin{align}
    &\de {T^{a_1 \ldots a_p}}_{b_1 \ldots b_q}|_{x=X} \nn
    &\equiv {{\ti T}^{a_1 \ldots a_p}}_{\: \: \: \: \: \: \: \: \: \: \: \: \: \:  b_1 \ldots b_q}|_{\ti x = X} - {T^{a_1 \ldots a_p}}_{b_1 \ldots b_q}|_{x=X}.
\end{align}
This is then given by
\begin{align}
    \de {T^{a_1 \ldots a_p}}_{b_1 \ldots b_q}|_{x=X}
    &= \de s \lie_w {T^{a_1 \ldots a_p}}_{b_1 \ldots b_q}|_{x=X}.
\end{align}
This holds for tensors in general, provided that $\ti T$ and $T$ are related by a coordinate transformation. 

The argument is similar to those in \cite{Poisson,Wald84,Yano}; I take the passive (coordinate transformation) approach. For definiteness, I consider specific cases: the background metric $\bar g_{ab}$ and the vector $\xi$ as used in Section~\ref{variationsforkerradsinspecificcoordinatesystems}, for which $\de \bar g_{ab} = \de s \lie_w \bar g_{ab}$ and $\de \xi^a = \de s \lie_w \xi^a$. The general case follows along the same lines, with different Jacobian terms for different ranks of tensors.

Let $\hat x$ represent spherical--polar coordinates. The spheroidal coordinates $x^{(s)}$ are $s$-dependent functions of $\hat x$. The background metric is independent of $s$ in $\hat x$ coordinates; write its components in $\hat x$ coordinates as $\hat{\bar g}_{ab}$. The components of the background metric in $x^{(s)}$ coordinates evaluated at a point $x^{(s)} = X$, $\bar g^{(s)}_{ab}|_{X}$, can be written as, via coordinate transformation,
\begin{align}
    \bar g_{ab}^{(s)}|_{X} = \left.\left[\hat{\bar g}_{cd} \f{\pa \hat x^c}{\pa (x^{(s)})^a} \f{\pa \hat x^d}{\pa (x^{(s)})^b}\right]\right|_{x^{(s)}=X}.
\end{align}
I show the evaluation at $x^{(s)} = X$ explicitly on the right-hand side. It is convenient to rewrite $\hat{\bar g}_{cd}$ in terms of $\bar g^{(0)}_{ef}$, the metric in $x^{(0)}$ coordinates, giving $\hat {\bar g}_{cd} = \bar g^{(0)}_{ef} \f{\pa (x^{(0)})^e}{\pa \hat x^c} \f{\pa (x^{(0)})^f}{\pa \hat x^d}$. Substituting this gives
\begin{align}
    \bar g^{(s)}_{ab} |_X &= \left. \left[ \bar g^{(0)}_{ef} \f{\pa (x^{(0)})^e}{\pa \hat x^c} \f{\pa (x^{(0)})^f}{\pa \hat x^d}\f{\pa \hat x^c}{\pa (x^{(s)})^a} \f{\pa \hat x^d}{\pa (x^{(s)})^b}\right]\right|_{x^{(s)}=X} \nn 
    &= \left. \left[ \bar g^{(0)}_{ef} \f{\pa (x^{(0)})^e}{\pa (x^{(s)})^a} \f{\pa (x^{(0)})^f}{\pa (x^{(s)})^b}\right]\right|_{x^{(s)}=X}.
\end{align}
The explicit $\hat x$-dependence has been removed, and $\bar g^{(s)}_{ab}$ is now written in terms of $\bar g^{(0)}_{ab}$, the background metric in $x^{(0)}$ coordinates. (This argument applies to the background metric but not the full metric, because the full metric has $s$-dependence even in the spherical--polar background, via $h_{ab}$, and so $g^{(s)}_{ab}$ and $g^{(0)}_{ab}$ cannot be related in general by a coordinate transformation.) The right-hand side represents a coordinate transformation from the metric as expressed in $x^{(0)}$ coordinates, combined with the statement that the evaluation is at the point given by $x^{(s)} = X$, which in general is not the same as $x^{(0)} = X$.

Let $x^{(s)} = \Phi^{(s)}(x^{(0)})$, with $x^{(0)} = (\Phi^{(s)})^{-1} (x^{(s)})$. (This gives $\Phi^{(0)} = (\Phi^{(0)})^{-1} = \textrm{Id}$.) Then,
\begin{align}
    \bar g^{(s)}_{ab} |_X &= \left. \left[ \bar g^{(0)}_{ef} \f{\pa [(\Phi^{(s)})^{-1}]^e}{\pa (x^{(s)})^a} \f{\pa [(\Phi^{(s)})^{-1}]^f}{\pa (x^{(s)})^b}\right]\right|_{x^{(s)}=X}.
\end{align}
From \eqref{wadefinition} and \eqref{xsx0w}, $(\Phi^{(s)})^{-1}(x^{(s)}) = x^{(s)} + s w$ for small $s$, so that, retaining only zeroth- and first-order terms,
\begin{align}
    \f{\pa [(\Phi^{(s)})^{-1}]^e}{\pa (x^{(s)})^a} &= \de^e_a + s \f{\pa w^e}{\pa x^a} + \ldots,
\end{align}
where the distinction between $\pa w^e/\pa (x^{(s)})^a$ and $\pa w^e/\pa (x^{(0)})^a$ is first order in $s$, and so can be neglected; as a result, I write simply $\pa w^e/\pa x^a$. To first order in $s$,
\begin{align}
    \bar g^{(s)}_{ab}|_X &= \left.\left[ \bar g^{(0)}_{ef} \left( \de^e_a + s\f{\pa w^e}{\pa x^a}\right) \left( \de^f_b + s\f{\pa w^f}{\pa x^b}\right) \right]\right|_{x^{(s)}=X} \nn 
    &= \left.\left[ \bar g^{(0)}_{ab} + s \left( \bar g^{(0)}_{eb} \f{\pa w^e}{\pa x^a} + \bar g^{(0)}_{af} \f{\pa w^f}{\pa x^b}\right) \right]\right|_{x^{(s)}=X}.
\end{align}
The first term gives
\begin{align}
    \bar g^{(0)}_{ab}|_{x^{(s)}=X} &= \bar g^{(0)}_{ab}|_{x^{(0)} = (\Phi^{(s)})^{-1}(X)} \nn 
    &= \bar g^{(0)}_{ab}|_{x^{(0)} = X + s w} \nn 
    &=\left( \bar g^{(0)}_{ab} + s w^c \left.\f{\pa \bar g^{(0)}_{ab}}{\pa (x^{(0)})^c}\right)\right|_{x^{(0)}=X},
\end{align}
plus terms of order $s^2$, giving
\begin{align}
    \bar g^{(s)}_{ab}|_X &=  
     \bar g^{(0)}_{ab} + s \left(w^c \f{\pa \bar g^{(0)}_{ab}}{\pa (x^{(0)})^c} + \bar g^{(0)}_{eb} \f{\pa w^e}{\pa x^a} + \bar g^{(0)}_{af} \f{\pa w^f}{\pa x^b}\right),
\end{align}
plus terms of order $s^2$ or higher, all evaluated at $x^{(0)} = X$. This gives simply
\begin{align}
    \bar g^{(s)}_{ab}|_X = \bar g^{(0)}_{ab} + s \lie_w \bar g^{(0)}_{ab},
\end{align}
evaluated at $x^{(0)} = X$, so that
\begin{align}
    \left.\f{\pa}{\pa s} \left(\left.\bar g^{(s)}_{ab}\right|_{x^{(s)}=X}\right)\right|_{s=0} = \left.\lie_w \bar g^{(0)}_{ab}\right|_{x^{(0)}=X},
\end{align}
or
\begin{align}
    \de \bar g_{ab} = \de s \lie_w \bar g_{ab},
\end{align}
as required.

The argument for $\de \xi^a$ in Section~\ref{BLCoordinates} is similar, since $\xi^a$ has unvarying components in the spherical--polar $\hat x^a$ coordinates. Here,
\begin{align}
    (\xi^{(s)})^a|_{X} &= \left.\f{\pa (x^{(s)})^a}{\pa (x^{(0)})^b} (\xi^{(0)})^b\right|_{x^{(s)} = X} \nn 
    &= \left. \f{\pa (\Phi^{(s)})^a}{\pa (x^{(0)})^b} (\xi^{(0)})^b \right|_{x^{(s)}=X}.
\end{align}
In this case, $\pa (\Phi^{(s)})^a/\pa (x^{(0)})^b = \de^a_b-s \pa w^a/\pa x^b$, so that
\begin{align}
    (\xi^{(s)})^a|_X &= \left.\left( \left(\de^a_b - s \f{\pa w^a}{\pa x^b}\right) (\xi^{(0)})^b\right)\right|_{x^{(s)}=X} \nn 
    &= (\xi^{(0)})^a + s \left( w^b \f{\pa (\xi^{(0)})^a}{\pa (x^{(0)})^b} - \f{\pa w^a}{\pa x^b} (\xi^{(0)})^b\right),
\end{align}
plus terms of order $s^2$, all evaluated at $x^{(0)}=X$. Using $\de = \de s \f{\pa}{\pa s}$ evaluated at $s = 0$ gives $\de \xi^a = \de s \lie_w \xi^a$.

\section{Calculation of \texorpdfstring{$C[\chi]$}{C[χ]}} \label{invariantcalc}

Throughout this appendix, I work in AdS only; for readability, I drop the bars/overlines. Use the spherical--polar coordinates \eqref{dbarsspherical} for AdS. Let $\hat \mu_n^2 = 1 - \sum_{i=1}^{n-1} \hat \mu_i^2$, taking $n \geq 2$. Then
\begin{align}
    \hat \mu_n d \hat \mu_n = - \sum_{i=1}^{n-1} \hat \mu_i d \hat \mu_i,
\end{align}
with $\hat \mu_n$ interpreted as a function of the $\hat \mu_i$. 

After applying the constraint, the line element for AdS takes the form
\begin{align}
    ds^2 &= -\left(1 + \f{y^2}{l^2}\right) dt^2 + \f{dy^2}{1+l^{-2}y^2} + \nn &
    \qquad y^2 \left[\sum_{i=1}^{n-1+\ve} \hat \mu_i^2 d \phi_i^2 + \sum_{i=1}^{n-1} d \hat \mu_i^2  + \left( \sum_{i=1}^{n-1} \f{\hat \mu_i d \hat \mu_i}{\hat \mu_n}\right)^2\right].
\end{align}
The inverse metric has components $g^{tt} = (g_{tt})^{-1}, g^{yy} = (g_{yy})^{-1}, g^{\phi_i\phi_i} = (g_{\phi_i\phi_i})^{-1}$. Since $g_{\hat \mu_i \hat \mu_j} = y^2\left(\de_{ij} + \hat\mu_i \hat \mu_j/\hat \mu_n^2\right)$ (with Kronecker delta $\de_{ij}$) by the Sherman--Morrison formula \cite{Harville}, 
$g^{\hat \mu_i \hat \mu_j} = y^{-2} (\de_{ij} - \hat \mu_i \hat \mu_j)$. All other components of $g^{ab}$ are zero.

Since $\xi^a = \de^a_t$, $\xi_a = g_{tt} \de_a^t$ and
\begin{align}
    \xi^a \xi_a &= g_{tt} = -\left(1 + \f{y^2}{l^2}\right).
\end{align}
The only nonvanishing components of $\na_a \xi_b = \pa_{[a}\xi_{b]}$ are
\begin{align}
    \na_t \xi_y &= - \na_y \xi_t = \f{y}{l^2},
\end{align}
so that, contracting with the metric, 
\begin{align}
    \na^a \xi^b \na_a \xi_b &= 2 g^{tt} g^{yy} (\na_t \xi_y)^2 \nn 
    &= -\f{2 y^2}{l^4}.
\end{align}
Consequently,
\begin{align}
    C[\xi] = -1.
\end{align}

For $\eta_i$, $\eta_i^a (\eta_i)_a = y^2 \hat \mu_i^2$. When $i \neq n$, $\na_a(\eta_i)_b = \pa_{[a} (\eta_i)_{b]}$ has nonvanishing components 
\begin{align}
    \na_y (\eta_i)_{\phi_i} &= -\na_{\phi_i} (\eta_i)_y = y \hat \mu_i^2 \nn 
    \na_{\hat \mu_i} (\eta_i)_{\phi_i} &= -\na_{\phi_i} (\eta_i)_{\hat \mu_i} = y^2 \hat \mu_i,
\end{align}
so that
\begin{align}
    &\na^a \eta_i^b \na_a (\eta_i)_b \nn
    &= 2 \na^y \eta_i^{\phi_i} \na_y (\eta_i)_{\phi_i} + 2 \na^{\hat \mu_i} \eta_i^{\phi_i} \na_{\hat \mu_i} (\eta_i)_{\phi_i} \nn 
    &= 2 \left[g^{yy} g^{ \phi_i \phi_i} (\na_y (\eta_i)_{\phi_i})^2 + g^{\hat \mu_i \hat \mu_i} g^{\phi_i \phi_i} (\na_{\hat \mu_i} (\eta_i)_{\phi_i})^2\right] \nn 
    &= 2 \left(1 + \f{y^2 \hat \mu_i^2}{l^2}\right),
\end{align}
giving
\begin{align}
    C[\eta_i] = -l^2. \label{invariantforetai}
\end{align}
In odd dimensions, $i = n$ must also be considered; the result \eqref{invariantforetai} is the same as for the $i \neq n$ case. This can be seen most easily by using the constraint to eliminate one of the other coordinates, say $\hat \mu_1$, and so then write the metric in terms of $(t,y,\hat \mu_j, \phi_i)$ coordinates where $j$ goes from 2 to $n$.

Let $i \neq j$. Since $g_{\phi_i \phi_j} = g_{t\phi_i} = 0$, it follows that 
\begin{align} \xi^a (\eta_i)_a = \eta_i^a (\eta_j)_a = \na^a \xi^b \na_a (\eta_i)_b = \na^a \eta_i^b \na_a (\eta_j)_b = 0.
\end{align}
Consequently, for $\chi^a = \chi^t \xi^a + \sum_i \chi^{\phi_i} \eta_i^a$, $C[\chi]$ takes the form
\begin{align}
    C[\chi] &= -(\chi^t)^2 - l^2 \sum_i (\chi^{\phi_i})^2.
\end{align}
For $\bt$, this is
\begin{align}
    C[\bt] &= -1 - \f{\sum_i a_i^2}{l^2}.
\end{align}

\section{Higher-dimensional \texorpdfstring{$w^a$}{w} Values} \label{higherDw}

For Kerr--Schild coordinates in arbitrary dimension, 
\begin{align}
    w^r &= \f{r}{F} \sum_{i=1}^{n-1+\ve} \f{\mu_i^2 a_i}{\Xi_i (r^2+a_i^2)} \left.\f{d a_i^{(s)}}{ds}\right|_{s=0} \nn 
    w^{\mu_i} &= \f{(1+r^2/l^2) \mu_i a_i}{(r^2+a_i^2)\Xi_i} \left.\f{d a_i^{(s)}}{ds}\right|_{s=0} - \f{\mu_i r}{r^2+a_i^2} w^r,
\end{align}
with $F$ given by \eqref{GibbonsXiWF}. 

\section{Analysis of \texorpdfstring{$H^{\bs I}_{2 \pi \z/\ka} - H_{2 \pi \z/\ka} = I_D$}{H\^{}I − H = I\_D}} \label{EuclideanActionAppendix}

GPP \cite{GibbonsPerry} calculate $I_D$ as follows. They take the metric for Kerr--AdS, in BL coordinates, and the metric for a reference AdS spacetime, found by setting $m = 0$ in the Kerr--AdS metric and then matching the two metrics at a large radius $r = R$. They then take the difference of volume integrals associated with the two spacetimes. Explicitly,
\begin{align}
    I_D = \lim_{R\to \infty} (Y - Y_0),
\end{align}
where 
\begin{align}
    Y &= \frac{(D-1)}{8 \pi l^2 T} \int_{r_+}^R dr \int d^{D-2}x \sqrt{-g} \nn 
    Y_0 &= \frac{(D-1) }{8\pi l^2 T_0} \int_{r_0}^R dr \int d^{D-2} x \sqrt{-\bar g}.
\end{align}
Here, $d^{D-2}x$ represents the integration over the direction cosines and azimuthal angles, $g_{ab}$ and $\bar g_{ab}$ are the metrics for Kerr--AdS and AdS respectively, and $T = \ka/(2\pi)$. The value $r_0$ corresponds (roughly) to the vanishing of the spherical--polar radius $y=0$ for AdS, and to the location of the singularity in Kerr--AdS \cite{Cvetic}; it is zero in even dimensions, and imaginary in odd dimensions (so that $r^2$ is taken to have $r_0^2 < 0$ as its lower limit). GPP use $\bt = 1/T$ but I keep it as $1/T$ throughout this appendix to avoid confusion with my vector $\bt$; $1/T$ is also the period of the Euclidean time coordinate for Kerr--AdS. $1/T_0$ is the period for the Euclidean time coordinate for the AdS background, which is rescaled in order to match the two metrics at $r = R$. For large $R$, it is given by
\begin{align}
    T_0^{-1} = T^{-1} \left( 1 - \f{m l^2}{R^{D-1}}\right).
\end{align}

Since $\sqrt{-g} = \sqrt{-\bar g}$ for Kerr--AdS and AdS in these coordinates, the volume integrals can be calculated in the AdS background. Rearranging,
\begin{align}
    I_D = \f{(D-1)}{8\pi l^2 T} &\left[ \lim_{R\to\infty} \f{ml^2}{R^{D-1}}\int_{r_0}^R dr \int d^{D-2} x \sqrt{-\bar g}\right. \nn 
    &\qquad \left.- \int_{r_0}^{r_+} dr \int d^{D-2}x \sqrt{-\bar g} \right].
\end{align}
These integrals can be written in terms of the vector volume \cite{Ballik}, in the following way. The vector volume $\mathcal V_{\chi,\mc R}$ associated with a vector $\chi$ and a region $\mathcal R$ is defined as
\begin{align}
    \mathcal V_{\chi,\mc R} \equiv \int_\Si \chi^a d \Si_a = \int_\Si * \chi^\flat,
\end{align}
where $\Si$ is a hypersurface which spans $\mc R$ and $d \Si_a$ is the directed surface element. (See \cite{Ballik} for details.) Let $\mc R(r')$ be the region $r_0^2 < r^2 < (r')^2$. In AdS, this corresponds to the region below $r^2 = (r')^2$, excepting $r = r_0$ (which is measure zero); in Kerr--AdS, this corresponds to the region extending from $r = r'$ to, but not including, the singularity. In particular, let $\mc B = \mc R(r_+)$, which corresponds to the region between the event horizon and the singularity in Kerr--AdS (and the interior of $r = r_+$ for AdS). In the AdS background, take the hypersurface $\Si(r')$ spanning $\mc R(r')$ to be $\tau = \textrm{const.}, r_0^2 < r^2 < (r')^2$. The volume is given by
\begin{align}
    \mc V_{\chi,\mc R(r')} &= \int_{\Si(r')} \overline{\chi^a d \Si_a} \nn 
    &= \int_{r_0}^{r'} dr \int d^{D-2} x \chi^\tau \sqrt{-\bar g},
\end{align}
where since $g = \bar g$, the result is the same for Kerr--AdS or AdS. Noting that $\f{2\pi}{\ka} \z^\tau = \f{2\pi}{\ka}$, $I_D$ can be written
\begin{align}
    I_D &= \f{D-1}{8\pi l^2} \left[ \lim_{R\to\infty} \f{ml^2}{R^{D-1}} \mathcal V_{2\pi \z/\ka, \mathcal R(R)} - \mathcal V_{2 \pi \z/\ka, \mathcal B}\right].
\end{align}
Evaluating the limit gives, for the first term,
\begin{align}
    I_D &= \f{m \mc A_{D-2}}{8 \pi T \prod_j \Xi_j} - \f{D-1}{8\pi l^2} \mathcal V_{2\pi \z/\ka, \mathcal B}.
\end{align}
$\mathcal V_{2\pi \z/\ka,\mathcal B}$ appeared, absent the $2\pi$ factor, as the ``null generator volume'' in \cite{Ballik}, and represents the rate of growth of the $D$-volume of the (Kerr--AdS) black hole region along the integral curves of $2\pi \z/\ka$. 

Comparing to $H^{\bs I}_{2 \pi \z/\ka}-H_{2 \pi \z/\ka}$ and using that $H_{2\pi \z/\ka} = -\oint_H \bs K^K_{2\pi \z/\ka}$, I note,
\begin{align}
    H^{\bs I}_{2 \pi \z/\ka}-H_{2 \pi \z/\ka} &= \oint_H \overline{\bs K^K_{2\pi \z/\ka}} - \oint_H \f{2\pi}{\ka} \z \cdot \bs \tht^{EH}.
\end{align}

The AdS background Komar integral can be evaluated as follows. For a Killing vector $\chi$, $\overline{d \bs K^K_\chi}$ is given by \eqref{dK}. Letting $H$ correspond, in AdS, to $r= r_+$ with constant-$\tau$, we can say that $\pa \Si(r_+)$ is given by $H$, plus the boundary at $r = r_0$, which I will call $S_0$, so that, by the Gauss--Stokes theorem,
\begin{align}
    \oint_H \overline{\bs K^K_\chi} = \int_{\Si(r_+)} {\overline{d \bs K^K_\chi}} + \oint_{S_0} \overline{\bs K^K_\chi}.
\end{align}
The $S_0$ integral vanishes, as I show in Sections 4.5.1 and 5.5 of \cite{arxivthesis}, up to a slightly different definition of $r_0$ from GPP. (The vanishing of the integral essentially follows from the fact that the interior of $S_0$ is measure zero.) Consequently,
\begin{align}
    \oint_H \overline{\bs K^K_\chi} &= \int_{\Si(r_+)} \overline{d \bs K^K_\chi} \nn 
    &= -\f{D-1}{8\pi l^2} \int_{\Si(r_+)} \overline{* \chi^\flat} \nn 
    &= - \f{D-1}{8\pi l^2} \mathcal V_{\chi,\mathcal B}.
\end{align}
Thus the background Komar integral gives the term $-\f{D-1}{8\pi l^2} \mathcal V_{2\pi \z/\ka,\mc B}$. The integral of $2 \pi \ka^{-1} \z \cdot \bs \tht^{EH}$ gives the remaining term, as I verify in Section 5.4.1~of \cite{arxivthesis}. Thus the two terms comprising the Euclidean action correspond to the two terms in $H^{\bs I}_{2\pi \z/\ka} - H_{2 \pi \z/\ka}$, with the background-Komar term giving the ``subtracted black hole volume'' term and the $- \oint_H \f{2\pi}{\ka} \z \cdot \bs \tht^{EH}$ giving the ``matching at $R \to \infty$'' term.


\begin{thebibliography}{200} 

\bibitem{AbbottDeser} L.~F.~Abbott and S.~Deser, Nucl.~Phys.~B \textbf{195} 76--96 (1982).


\bibitem{AshtekarMagnon}
A.~Ashtekar and A.~Magnon, Class.~Quant.~Grav.~\textbf{1} L39 (1984).

\bibitem{AshtekarDas} A.~Ashtekar and S.~Das, Class.~Quant.~Grav.~\textbf{17} L17 (2000), [\href{https://arxiv.org/abs/hep-th/9911230}{arXiv:hep-th/9911230}].

\bibitem{AshtekarPawlowski} A.~Ashtekar, T.~Pawlowski and C.~Van Den Broeck, Class.~Quant.~Grav.~\textbf{24} 625 (2007), [\href{https://arxiv.org/abs/gr-qc/0611049}{arXiv:gr-qc/0611049}].

\bibitem{Awad} A.~Awad and H.~ElSayed, Eur.~Phys.~J.~C \textbf{83} 187 (2023), [\href{https://arxiv.org/abs/2209.09031}{arXiv:2209.09031}].


\bibitem{Ballik} W.~Ballik and K.~Lake, Phys.~Rev.~D {\bf88} 104038 (2013), [\href{https://arxiv.org/abs/1310.1935}{arXiv:1310.1935}].

\bibitem{Ballikthesis} W.~Ballik, \emph{The Role of the Volume in Black Hole Thermodynamics}, Ph.D.~thesis, Queen's University (2025). 

\bibitem{arxivthesis} W.~Ballik, ``The Role of the Volume in Black Hole Thermodynamics'' (2026), [\href{https://arxiv.org/abs/2606.30507}{arXiv:2606.30507}].

\bibitem{Paper2} W.~Ballik, in preparation.

\bibitem{BCH} J.~M.~Bardeen, B.~Carter  and S.~W.~Hawking, Comm.~Math.~Phys.~\textbf{31} 161 (1973).

\bibitem{BarnichCompere} G.~Barnich and G.~Comp\`ere, Phys.~Rev.~D \textbf{71} 044016 (2005), Erratum: Phys.~Rev.~D \textbf{73} 029904 (2006), [\href{https://arxiv.org/abs/gr-qc/0412029}{arXiv:gr-qc/0412029}].

\bibitem{BarnichCompere2} G.~Barnich and G.~Comp\`ere, J.~Math.~Phys.~\textbf{49} 042901 (2008), [\href{https://arxiv.org/abs/0708.2378v2}{arXiv:0708.2378}].

\bibitem{Blagojevic:2020edq}
M.~Blagojevi{\'c} and B.~Cvetkovi{\'c}, Phys.~Rev.~D \textbf{101} 084023 (2020),
[\href{https://arxiv.org/abs/2002.05029v1}{arXiv:2002.05029}].


\bibitem{CaldarelliCognola} M.~M.~Caldarelli, G.~Cognola and D.~Klemm, Class. Quant.~Grav.~\textbf{17} 399--420 (2000), [\href{https://arxiv.org/abs/hep-th/9908022}{arXiv:hep-th/9908022}].


\bibitem{Campos24} T.~de L.~Campos, M.~C.~Baldiotti, C.~Molina,  Phys.~Rev.~D \textbf{110} 024049 (2024), [\href{https://arxiv.org/abs/2407.09610v1}{arXiv:2407.09610}].

\bibitem{Campos25} T.~de L.~Campos, M.~C.~Baldiotti, C.~Molina, Universe \textbf{11} 215 (2025), [\href{https://arxiv.org/abs/2507.03751v1}{arXiv:2507.03751}].

\bibitem{Campos26} T.~de L.~Campos, M.~C.~Baldiotti, C.~Molina, ``Quantum-statistical constraints on Kerr-anti-de Sitter thermodynamics'' (2026), [\href{https://arxiv.org/abs/2605.16536}{arXiv:2605.16536}].


\bibitem{Chrusciel} P.~T.~Chru\'sciel, J.~Jezierski and J.~Kijowski, Phys.~Rev.~D \textbf{92} 084030 (2015), [\href{https://arxiv.org/abs/1507.03868v2}{arXiv:1507.03868}]. 


\bibitem{Compere} G.~Comp\`ere, ``An introduction to the mechanics of black holes'' (2006), [\href{https://arxiv.org/abs/gr-qc/0611129}{arXiv:gr-qc/0611129}].

\bibitem{CompereMao} G.~Comp\`ere, P.~Mao, A.~Seraj, M.~M.~Sheikh-Jabbari, JHEP \textbf{1601} 080
(2016), [\href{https://arxiv.org/abs/1511.06079v2}{arXiv:1511.06079}].

\bibitem{Cvetic} M.~Cveti\v{c}, G.~W.~Gibbons, D.~Kubiz\v{n}\'ak, and C.~N.~Pope, Phys.~Rev.~D \textbf{84} 024037 (2011), [\href{https://arxiv.org/abs/1012.2888}{arXiv:1012.2888}].

\bibitem{Dereli} T.~Dereli and M.~G\"urses, Phys.~Lett.~B \textbf{171} 209 (1986).

\bibitem{DeruelleKatz05} N.~Deruelle and J.~Katz, Class.~Quant.~Grav.~\textbf{22} 421 (2005), [\href{https://arxiv.org/abs/gr-qc/0410135}{arXiv:gr-qc/0410135}].

\bibitem{DeserKanikTekin} S.~Deser, I.~Kanik and B.~Tekin, Class.~Quant.~Grav.~\textbf{22} 3383 (2005), [\href{https://arxiv.org/abs/gr-qc/0506057v2}{arXiv:gr-qc/0506057}].

\bibitem{DolanKastor} B.~Dolan, D.~Kastor, D.~Kubiz\v{n}\'ak, R.~B.~Mann and J.~Traschen, Phys.~Rev.~D \textbf{87} 104017 (2013), [\href{https://arxiv.org/abs/1301.5926}{arXiv:1301.5926}].

\bibitem{Gao} Y.~Gao, Z.~Di, S.~Gao, Phys.~Scripta \textbf{99} 095022 (2024), [\href{https://arxiv.org/abs/2304.10290}{arXiv:2304.10290}].



\bibitem{GaoWald} S.~Gao and R.~M.~Wald, Phys.~Rev.~D \textbf{64} 084020 (2001), [\href{https://arxiv.org/abs/gr-qc/0106071}{arXiv:gr-qc/0106071}]. 

\bibitem{GibbonsLu} G.~W.~Gibbons, H.~L\"u, D.N.~Page, C.N.~Pope, Phys.~Rev.~Lett.~\textbf{93} 171102 (2004), [\href{https://arxiv.org/abs/hep-th/0409155}{arXiv:hep-th/0409155}].

\bibitem{GibbonsLu2} G.~W.~Gibbons, H.~L\"u, D.N.~Page, C.N.~Pope, 
J.~Geom.~Phys.~\textbf{53} 49--73 (2005), [\href{https://arxiv.org/abs/hep-th/0404008v3}{arXiv:hep-th/0404008}].

\bibitem{GibbonsPerry} G.~W.~Gibbons, M.~J.~Perry and C.~N.~Pope, Class.~Quant.~Grav.~\textbf{22} 1503--1526 (2005), [\href{https://arxiv.org/abs/hep-th/0408217}{arXiv:hep-th/0408217}].


\bibitem{GrTensor} \emph{GRTensor} by P.~Musgrave, D.~Pollney and K.~Lake is a package which runs within Maple. \emph{GRTensorIII} (most recent version 2023) was used for this paper. The \emph{GRTensorIII} software and documentation is distributed freely on the World-Wide-Web from the address \url{https://github.com/grtensor/grtensor}. 


\bibitem{HajianSheikh-Jabbari} K.~Hajian and M.~M.~Sheikh-Jabbari, Phys.~Rev.~D \textbf{93} 044074 (2016), [\href{https://arxiv.org/abs/1512.05584v2}{arXiv:1512.05584}].


\bibitem{Harville} D.~A.~Harville,~\emph{Matrix Algebra From a Statistician's Perspective} (Springer-Verlag, 1997).


\bibitem{HenneauxTeitelboim85} M.~Henneaux and C.~Teitelboim, Commun.~Math.~Phys.~\textbf{98} 391--424 (1985).


\bibitem{Hollands} S.~Hollands, A.~Ishibashi and D.~Marolf, Class.~Quant.~Grav.~\textbf{22} 2881 (2005), [\href{https://arxiv.org/abs/hep-th/0503045}{arXiv:hep-th/0503045}].


\bibitem{IyerWald94} V.~Iyer and R.~M.~Wald, Phys.~Rev.~D \textbf{50} 846--64 (1994), [\href{https://arxiv.org/abs/gr-qc/9403028}{arXiv:gr-qc/9403028}].

\bibitem{IyerWald95} V.~Iyer and R.~M.~Wald, Phys.~Rev.~D \textbf{52} 4430 (1995), [\href{https://arxiv.org/abs/gr-qc/9503052}{arXiv:gr-qc/9503052}].

\bibitem{Jaraba} M.~A.~Jaraba, T.~de L.~Campos, M.~C.~Baldiotti, ``Quasi-local Hamiltonian for generalized Kerr--Schild black holes in the Iyer--Wald formalism'' (2026), [\href{https://arxiv.org/abs/2608.16534v1}{arXiv:2608.16534}]. 

\bibitem{Jing:2017jxw}
Y.~D.~Jing and J.~J.~Peng, Chin.~Phys.~B \textbf{26} 100401 (2017), [\href{https://arxiv.org/abs/1707.01605v1}{arXiv:1707.01605}].



\bibitem{Katz85} J.~Katz, Class.~Quant.~Grav.~{\bf 2} 423 (1985).

\bibitem{KBL} J.~Katz, J.~Bi\v{c}\'ak and D.~Lynden-Bell, Phys.~Rev.~D \textbf{55} 5759 (1997), [\href{https://arxiv.org/abs/gr-qc/0504041}{arXiv:gr-qc/0504041}].

\bibitem{MyersPerry} R.~C.~Myers and M.~J.~Perry, Ann.~Phys.~\textbf{172} 304 (1986).

\bibitem{Papadimitriou} I.~Papadimitriou and K.~Skenderis, JHEP \textbf{0508} 004 (2005), [\href{https://arxiv.org/abs/hep-th/0505190}{arXiv:hep-th/0505190}].

\bibitem{PetrovKatz} A.~N.~Petrov and J.~Katz, Proc.~R.~Soc.~Lond.~A \textbf{458} 319--337 (2002), [\href{https://arxiv.org/abs/gr-qc/9911025}{arXiv:gr-qc/9911025}].

\bibitem{Poisson} E.~Poisson, \emph{A Relativist's Toolkit: The Mathematics of Black-Hole Mechanics} (Cambridge University Press, Cambridge, 2004).

\bibitem{Rossi} L.~Rossi, ``The First Law of Black Hole Mechanics'' (2020), [\href{https://arxiv.org/abs/2012.04593}{arXiv:2012.04593}].

\bibitem{Taub81} A.~H.~Taub, Ann.~Phys.~\textbf{134} 326--372 (1981). 

\bibitem{Wald84} R.~M.~Wald, \emph{General Relativity} (The University of Chicago Press, Chicago, 1984).

\bibitem{Wald90} R.~M.~Wald, J.~Math.~Phys.~\textbf{31} 2378--2384 (1990).

\bibitem{Wald93} R.~M.~Wald, Phys.~Rev.~D \textbf{48} 3427--3431 (1993), [\href{https://arxiv.org/abs/gr-qc/9307038}{arXiv:gr-qc/9307038}].

\bibitem{WaldZoupas} R.~M.~Wald and A.~Zoupas, Phys.~Rev.~D \textbf{61} 084027 (2000), [\href{https://arxiv.org/abs/gr-qc/9911095}{arXiv:gr-qc/9911095}].

\bibitem{Yano} K.~Yano, \emph{The Theory of Lie Derivatives and Its Applications} (Courier Dover Publications, Mineola, New York, 2020; originally published North-Holland Publishing Company, Amsterdam, 1957).

\end{thebibliography}
\end{document}